\documentclass[final,5p,times,authoryear]{elsarticle}

\usepackage[T1]{fontenc}
\usepackage{amsmath,amssymb}
\usepackage{graphicx,adjustbox}
\usepackage{booktabs}
\usepackage{array}
\usepackage{multirow}
\usepackage{algorithm}
\usepackage{algorithmic}
\usepackage{xurl}
\usepackage{xcolor}
\graphicspath{{figures/}}

\newcommand{\tabnote}[1]{\par\vspace{3pt}\begin{minipage}{\linewidth}\footnotesize\raggedright #1\end{minipage}}
\newcommand{\umm}{UM-CP-E}
\newcommand{\umcm}{UM-CP-CE}
\DeclareMathOperator*{\argmin}{arg\,min}
\newtheorem{theorem}{Theorem}
\newtheorem{proposition}{Proposition}
\newtheorem{corollary}{Corollary}

\biboptions{sort}
\journal{ISPRS Journal of Photogrammetry and Remote Sensing}

\begin{document}

\begin{frontmatter}

\title{Diagnosing Classification Uncertainty of Hyperspectral Land-Cover Maps
with Conformal Prediction and Spectral Unmixing}

\author[a]{Lina Jarboui\corref{cor1}}
\ead{lina.jarboui@univ-grenoble-alpes.fr}
\cortext[cor1]{Corresponding author}
\author[b]{Daniele Picone}
\ead{daniele.picone@cea.fr}

\affiliation[a]{organization={Univ. Grenoble Alpes, CNRS, Grenoble INP-UGA, VetAgro Sup, TIMC, UMR 5525},
            postcode={38000},
            city={Grenoble},
            country={France}}
\affiliation[b]{organization={Univ. Grenoble Alpes, CEA, Leti},
            postcode={F-38000},
            city={Grenoble},
            country={France}}

\begin{abstract}

Land-cover maps derived from remote sensing observations describe the spatial distribution of surface categories, but overall classification accuracy provides little information about the reliability of individual pixel predictions. Standard conformal prediction provides marginal coverage, but coverage can be substantially lower for mixed pixels and rare classes in hyperspectral scenes. Prediction sets alone provide limited insight into the conditions associated with classification uncertainty. In this paper, we propose a new framework that employs spectral unmixing to enhance both the calibration and the diagnosis of classification uncertainty. Abundance entropy defines the calibration groups and, when enough labels are available, class membership refines them. Under random sampling of labeled pixels, we establish group-conditional coverage guarantees without requiring spatial independence. We adapt finite-population conformal inference to these groups and derive a bound on the joint probability of classification error and absence of a warning. A pixel is labeled reliable when its prediction set contains only the mapped class, and flagged for review otherwise. Each flagged pixel then receives a diagnostic category, obtained by relating classification difficulty to abundance entropy, to pixel brightness, and to ensemble disagreement. Experiments on four hyperspectral scenes, with and without auxiliary LiDAR features, show that entropy-informed calibration improves coverage balance with limited increases in prediction-set size, and that class-entropy calibration further improves coverage of rare classes when sufficient calibration labels are available. The diagnosis maps concentrate most classification errors within a minority of evaluated pixels. By complementing overall accuracy with calibrated prediction sets and diagnostic information, the framework provides a basis for pixel-level reliability assessment and targeted map validation in hyperspectral remote sensing.

\end{abstract}


\end{frontmatter}

\section{Introduction}
\label{sec:intro}

Land-cover maps are used throughout remote sensing, but their utility depends on more than overall classification accuracy. Conventional quality assessment relies primarily on confusion-matrix metrics \citep{foody2002status,olofsson2014good,mcroberts2018effects}, which do not reveal where errors occur or which conditions are associated with them. Maps with comparable accuracy may therefore require different validation strategies. Pixel-level uncertainty information can complement these metrics by directing field validation and supporting downstream analyses \citep{khatami2017mapping}.

In hyperspectral images, finite spatial resolution can produce observations containing contributions from several surface materials \citep{fisher1997pixel,cracknell1998synergy}. Variations in illumination and reflectance also introduce within-class spectral variability \citep{borsoi2021spectral,zhang2020recurrent,somers2011endmember,tits2012hyperspectral}. Limited class separability and imbalanced training data add statistical sources of classification difficulty \citep{foody2002status,douzas2019imbalanced}. These physical and statistical factors motivate a reliability assessment that accounts for both pixel composition and class membership.

Such an assessment has two distinct objectives: detecting doubtful class assignments and characterizing the conditions associated with their uncertainty. The first identifies pixels that warrant investigation, and the second helps determine what to investigate.

\textit{Conformal prediction} addresses the detection objective by constructing sets of candidate classes from the outputs of a trained classifier \citep{vovk2005algorithmic,angelopoulos2023conformal}. Calibration on labeled samples ensures that the true class of a randomly sampled test pixel belongs to its prediction set with at least a prescribed probability under appropriate exchangeability assumptions.

Existing approaches improve coverage across classes or exploit spatial context, and recent work examines the interpretation of conformal uncertainty (Section~\ref{sec:previous}). In land-cover mapping, larger conformal prediction sets have been observed at object boundaries, where mixed pixels are common \citep{singh2024uncertainty}. This observation motivates the use of estimated spectral composition to account for coverage heterogeneity in hyperspectral maps. Candidate classes alone, however, provide limited information about the physical or statistical conditions associated with classification difficulty.

\begin{figure*}[!t]
\centering
\includegraphics[width=\textwidth]{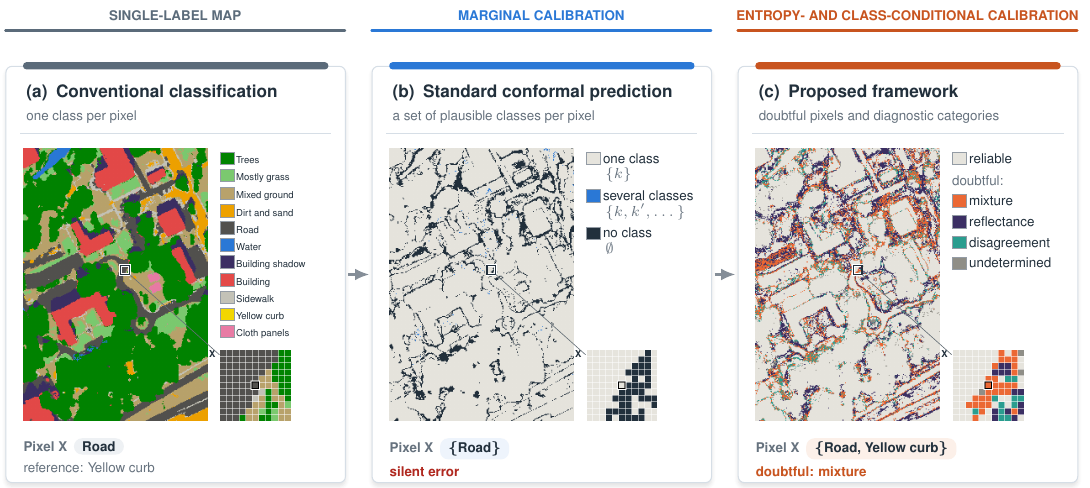}
\caption{From land-cover classification to its diagnosis on MUUFL Gulfport (random forest on abundance and LiDAR features, 90\% target coverage, one random split). (a) Conventional classification assigns one class per pixel. The overall accuracy of 92.5\% summarizes the whole map but does not locate the errors. (b) Standard conformal prediction assigns each pixel a set of classes: one class $\{k\}$, several classes $\{k,k',\dots\}$, or no class $\emptyset$. Since the map is more accurate than the target, most sets contain one class or none, and sets with several classes cover only 0.2\% of the pixels, about 130 pixels that are scattered over the scene and barely discernible at this scale. Coverage is 90\% on average but 83\% for the most mixed tenth of the pixels and 2\% for the rare class yellow curb (means over 30 splits, Section~\ref{sec:cond}). (c) The proposed framework targets 90\% coverage within entropy groups and within classes, flags pixels whose set differs from the mapped class alone, and assigns each flagged pixel a diagnostic category. Pixel X, mapped as road but labeled as yellow curb, is a silent error in (b) and is flagged in (c) with the set $\{$Road, Yellow curb$\}$ and the mixture category. A small square marks pixel X on each map, and the insets magnify its $11\times11$ neighborhood.}
\label{fig:teaser}
\end{figure*}

We address both objectives using \textit{spectral unmixing}, which represents observed spectra through reference signatures (endmembers) and their fractional abundances \citep{keshava2002spectral,bioucas2012hyperspectral}. The estimated composition serves two purposes: abundance entropy informs conformal calibration, and it then helps interpret uncertainty after calibration, together with the brightness of the observed spectrum. We call these two the physical descriptors, as opposed to the disagreement of a classifier ensemble. A pixel is flagged as doubtful unless its prediction set contains only the mapped class. For flagged pixels, the diagnosis examines variations in classification difficulty along abundance entropy and brightness, complemented by ensemble disagreement. Fig.~\ref{fig:teaser} illustrates how the resulting diagnosis map adds information to conventional classification and standard conformal prediction. Error-ranking scores order pixels by their risk of misclassification. The proposed framework goes further: the number of flagged pixels follows from a target coverage with a group-conditional guarantee, each flagged pixel carries the calibrated set of classes that remain plausible for it, which may list several candidates or none, and each receives a diagnostic category that points to what should be checked.

Because land-cover reference labels identify errors but not their causes, we assess diagnostic information through three complementary experiments: descriptor randomization, spatial degradation using finer-resolution labels, and controlled radiometric perturbations. Each provides a specific reference condition against which the descriptors can be evaluated.

We evaluate the framework with conventional and deep learning classifiers \citep{paoletti2019deep} on four hyperspectral--LiDAR scenes, where spectral and geometric information are complementary \citep{gomezchova2015multimodal,kuras2021hyperspectral,rehman2025deep,wang2015fusion,jin2022fusion}. The calibration and diagnosis use class probabilities and pixel descriptors and do not inherently require a particular classifier architecture or LiDAR measurements.

The main contributions of this paper are as follows.
\begin{enumerate}
    \item \emph{Unmixing-informed conformal calibration.} We introduce entropy and class--entropy calibration to account for variations in coverage with estimated pixel composition and class membership (Section~\ref{sec:umcp}). Building on finite-population conformal inference, we adapt group-conditional coverage to these calibration groups and derive from it the bound on the joint probability of classification error and absence of a warning under specified sampling designs (Section~\ref{sec:guarantee}). A fallback rule pools the classes that have too few calibration labels, which keeps the prediction sets compact where class-wise calibration alone would make them uninformative (Section~\ref{sec:fallback}). We report it as an extension and evaluate it separately, so that the main results stay comparable with class-wise calibration as it is usually applied.
    \item \emph{Physically informed uncertainty diagnosis.} We exploit the estimated pixel composition a second time, using continuous difficulty curves along abundance entropy, complemented by a brightness descriptor and by ensemble disagreement, to characterize the uncertainty of doubtful classifications (Section~\ref{sec:diag}). Abundance entropy is the component that the unmixing contributes, and we show that the brightness component is equally well computed from the observed spectrum.
    \item \emph{Validation of diagnostic information.} We develop complementary experiments to assess the informativeness of abundance entropy, its association with multi-class composition, and the response of brightness and ensemble disagreement to controlled radiometric perturbations (Section~\ref{sec:valdesign}).
\end{enumerate}

At 90\% target coverage and with the fused abundance and LiDAR features, entropy-informed calibration reduces the entropy coverage gap by a factor of two to three on three scenes, with mean prediction sets approximately 2\% larger or less. On MUUFL Gulfport, combining class--entropy calibration with spatial-aware conformal prediction retains its small entropy gap while increasing the mean coverage of the worst-covered class from 23.1\% to 84.7\%. The diagnostic maps flag 9\% to 28\% of the test pixels and capture 56\% to 82\% of the classification errors (Table~\ref{tab:diag}). The calibration gains are also observed using hyperspectral features alone, while the addition of LiDAR primarily improves classification accuracy. At the same number of flagged pixels, the diagnosis maps capture more errors than ensemble-based indicators on all four scenes and have the lowest worst-class silent-error rate on MUUFL Gulfport and Houston 2013, while maximum class probability and a learned error model capture more errors on three scenes (Table~\ref{tab:compare}). The two families of outputs are thus complementary. In Houston 2018, with darkening represented in training, brightness distinguishes darkened doubtful pixels with an area under the receiver operating characteristic curve of 0.93, compared with 0.50 for ensemble disagreement. The ordering of the two descriptors reverses on MUUFL Gulfport, where darkened and unperturbed regions have similar error rates, so the validation delineates the conditions under which each descriptor is informative rather than establishing one of them as the more reliable. These results illustrate the complementary roles of calibration and diagnosis, with the physical interpretation assessed separately through the validation experiments.

Section~\ref{sec:previous} reviews related work. Sections~\ref{sec:method} and~\ref{sec:valdesign} present the framework, its guarantees, and the diagnosis validation protocol. Sections~\ref{sec:setup} and~\ref{sec:results} describe the experiments and results, followed by their implications and limitations in Section~\ref{sec:discussion} and the conclusion in Section~\ref{sec:conclusion}.

\section{Related Work}
\label{sec:previous}

We review approaches to land-cover map reliability, conformal calibration, and physically informed uncertainty assessment, followed by the literature on hyperspectral--LiDAR classification.

\subsection{Reliability Assessment of Land-Cover Maps}
\label{sec:rw_reliability}
The assessment of land-cover map reliability encompasses the estimation of classification accuracy and the characterization of its spatial variability. Design-based accuracy assessment has long provided the statistical foundation for evaluating land-cover products. Probability samples of reference data are used to estimate overall, user's and producer's accuracies and land-cover class areas, together with their associated confidence intervals \citep{foody2002status,olofsson2014good,stehman2019key,mcroberts2018effects}.

The development of spatially resolved reliability assessment has followed two complementary strategies, based on reference observations and on the predictive information provided by trained classifiers, respectively. In the first family, geographically weighted models have been introduced to estimate local classification accuracy from reference samples \citep{comber2012spatial}. Subsequent approaches have combined reference observations with auxiliary variables to predict classification accuracy at the pixel level \citep{khatami2017mapping}.

The second family characterizes predictive uncertainty using quantities such as class membership probabilities, random forest votes, and measures derived from their entropy \citep{loosvelt2012random,roodposhti2019uncertainty}. With the development of deep learning, uncertainty estimation has also been investigated through Bayesian neural networks, Monte Carlo dropout, deep ensembles, and evidential learning \citep{gal2016dropout,lakshminarayanan2017simple,sensoy2018evidential,gawlikowski2023survey}.

\subsection{Conformal Prediction for Land-Cover Classification}
\label{sec:rw_cp}
Conformal prediction provides a set-valued alternative to conventional single-label classification. While probability calibration relates classifier confidence to empirical frequencies of correct predictions \citep{guo2017calibration}, conformal prediction constructs sets of candidate classes with a prescribed minimum probability of containing the true class under exchangeability \citep{vovk2005algorithmic,angelopoulos2023conformal}. The development of split conformal prediction has made this framework particularly convenient for trained classifiers through the use of a separate calibration set \citep{lei2018distribution}. Subsequent work has investigated the construction of compact prediction sets and their adaptation to variations in classification difficulty through different nonconformity scores \citep{sadinle2019least,romano2020classification,angelopoulos2021uncertainty}.

In parallel with these developments, Mondrian conformal prediction and its class-conditional variants have introduced coverage guarantees within predefined groups of observations or classes \citep{vovk2005algorithmic,vovk2013conditional}. The theoretical scope of distribution-free conditional coverage guarantees has been characterized in \citep{barber2021limits}. More recent approaches have investigated class clustering to pool calibration samples across classes with similar score distributions \citep{ding2023class}, and extended conditional coverage to collections of overlapping groups and covariate shifts \citep{gibbs2025conformal}. Localized conformal prediction replaces the discrete partition by a weighting of the calibration samples around the test sample \citep{guan2023localized}, which achieves a comparable aim through a continuous rather than a grouped construction.

The spatial setting has motivated research on sampling strategies for evaluating remote sensing classifiers \citep{liang2017sampling} and on the transferability of spatial prediction models \citep{meyer2021predicting}. Within conformal prediction, weighted calibration has been investigated under covariate shift and more general departures from exchangeability \citep{tibshirani2019conformal,barber2023conformal}, while local conformal methods have been developed for spatial prediction \citep{mao2024valid}.

In remote sensing, \citet{valle2023quantifying} introduced conformal prediction for pixel-level uncertainty assessment of land-use and land-cover products, and subsequently developed a class-conditional approach for constructing local uncertainty maps from existing products and reference observations \citep{valle2024local}. \citet{singh2024uncertainty} demonstrated pixel-level conformal uncertainty quantification in several Earth observation applications, including Dynamic World land-cover mapping and canopy height estimation. Conformal prediction has also been investigated for scene classification \citep{koller2024assessing} and semantic segmentation \citep{mossina2024conformal}. Beyond classification, \citet{kuronen2025uncertainty} applied it to forest attribute maps from airborne laser scanning, and examined how the resulting intervals adapt to forest strata, an approach that parallels the grouping of pixels by a descriptor pursued here. For hyperspectral image classification, \citet{liu2025spatial} developed spatial-aware conformal prediction (SACP), exploiting neighborhood information in the nonconformity scores to improve prediction-set efficiency.

\subsection{Physically Informed Uncertainty Assessment}
\label{sec:rw_physical}
The interpretation of classification uncertainty has been investigated from both statistical and physical perspectives. In machine learning, the distinction between aleatoric and epistemic uncertainty relates predictive uncertainty to the inherent variability or ambiguity of the observations and to the limited knowledge of the model, respectively \citep{kendall2017uncertainties,hullermeier2021aleatoric}. Explainable artificial intelligence has provided complementary approaches based on feature attribution \citep{hohl2024opening}, with recent developments using SHapley Additive exPlanations (SHAP) to interpret conformal predictions and predictive uncertainty \citep{johansson2025explaining,cheng2026uncertainty}. The interpretation of conformal uncertainty has also been investigated through the analysis of prediction outcomes and conformal $p$-value margins across input features \citep{caparrini2026explaining}, and through the relationship between conformal uncertainty and aleatoric and epistemic uncertainty in local climate zone classification, using multiple independent expert annotations to represent label ambiguity \citep{schweden2026assessing}.

In remote sensing, investigations of the mixed-pixel problem \citep{fisher1997pixel,cracknell1998synergy} have motivated soft and fuzzy classification approaches that account for subpixel land-cover composition \citep{foody1996approaches}. Other studies have examined classification difficulties associated with illumination variability and shadows \citep{zhang2020recurrent}, as well as the statistical effects of class imbalance \citep{douzas2019imbalanced}.

Spectral unmixing has provided physically interpretable representations of subpixel material composition \citep{keshava2002spectral,bioucas2012hyperspectral}, with developments accounting for nonlinear mixing \citep{heylen2014review} and spectral variability \citep{drumetz2016blind,borsoi2021spectral,somers2011endmember,tits2012hyperspectral}. Unmixing-based representations have been exploited for hyperspectral classification through feature extraction and decision fusion \citep{dopido2012quantitative,andrejchenko2019decision}, while LiDAR information has been used to guide the spatial regularization of abundance estimation \citep{uezato2018hyperspectral}.

\subsection{Hyperspectral--LiDAR Land-Cover Classification}
\label{sec:rw_fusion}
Hyperspectral imaging (HSI) samples narrow spectral bands to discriminate surface materials, while LiDAR provides complementary geometric information such as elevation and vegetation structure \citep{gomezchova2015multimodal,kuras2021hyperspectral}. Hyperspectral classification has evolved from pixelwise spectral classifiers to spectral--spatial representations \citep{paoletti2019deep}, including unmixing-based features \citep{dopido2012quantitative}, and more recently to transformer and state-space architectures \citep{ahmad2025comprehensive,li2024mambahsi}. Joint classification of the two modalities has been studied since early forest applications \citep{dalponte2008fusion}, through morphological profiles, graph-based and multiple-feature learning, sparse and low-rank representations, coupled convolutional and transformer architectures, and evidential treatments of modality-specific uncertainty \citep{wang2015fusion,jin2022fusion,liao2015generalized,khodadadzadeh2015fusion,rasti2017fusion,ghamisi2017hyperspectral,hang2020classification,hong2021more,roy2023multimodal,rehman2025deep,liu2024classification}. This line of work produced the annotated HSI--LiDAR scenes used here, among them the urban benchmarks of the IEEE GRSS Data Fusion Contests \citep{debes2014hyperspectral}. The present framework takes the classifier as given, whichever modalities it uses, and Section~\ref{S-sec:hsionly} of the Supplement reports it without the LiDAR.

\section{Proposed Framework}
\label{sec:method}

\begin{figure*}[!t]
\centering
\includegraphics[width=\textwidth]{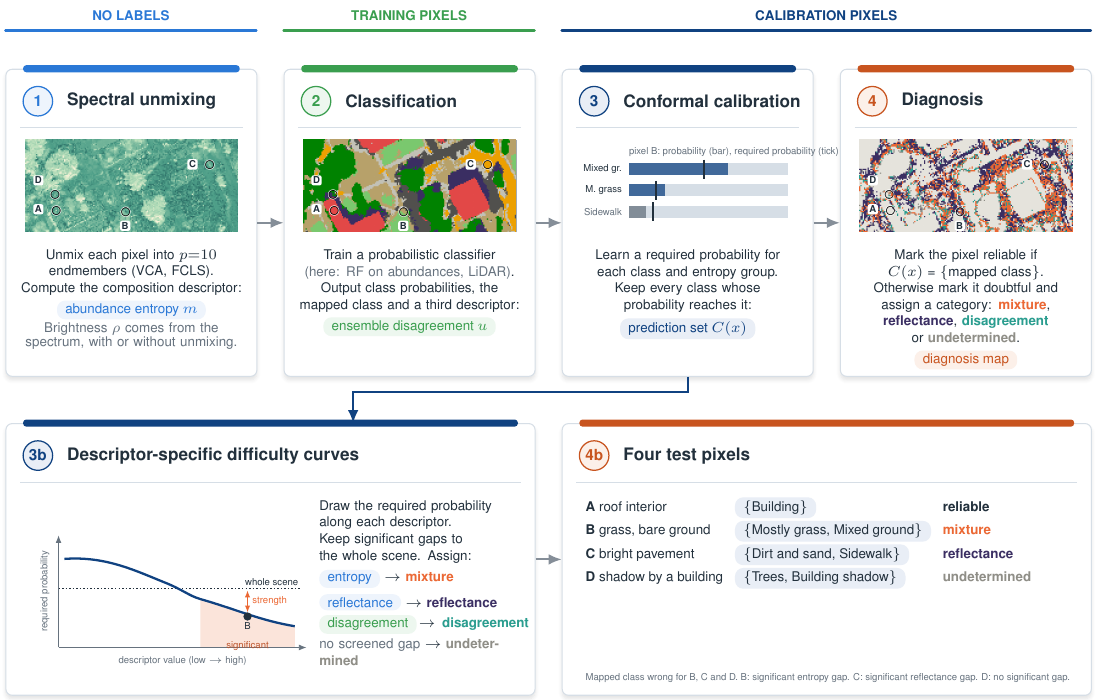}
\caption{Framework on MUUFL Gulfport (one random split). Spectral unmixing provides abundance entropy $m$. Pixel brightness $\rho$ is read from the spectrum, with or without unmixing. The classifier provides class probabilities and mapped classes, and an auxiliary ensemble provides disagreement $u$. Calibration determines the required probability $\tau_{k,g}$ for each class and entropy group. A pixel is reliable only if its prediction set contains the mapped class alone. Difficulty curves compare the required probability at each descriptor value with the pooled value $\tau_{\mathrm{all}}$, and their screened gaps determine the diagnostic category of doubtful pixels. Fig.~\ref{fig:levels} illustrates these descriptor-specific differences. B, C and D illustrate the mixture, reflectance and undetermined categories. Each is misclassified, with the reference class in its prediction set.}
\label{fig:framework}
\end{figure*}

\subsection{Problem Statement}
\label{sec:problem}
Let $\Omega=\{1,\ldots,N\}$ denote the set of pixel indices of a hyperspectral image with $B$ spectral bands, and let $\mathbf{r}_i\in\mathbb{R}^{B}$ denote the observed reflectance spectrum of pixel $i\in\Omega$. Additional co-registered observations, such as LiDAR measurements, may also be available. Let $\mathcal{K}=\{1,\ldots,K\}$ denote the set of land-cover classes and $\mathcal{L}\subseteq\Omega$ the set of labeled pixels, with reference class $y_i\in\mathcal{K}$ for each $i\in\mathcal{L}$. We partition $\mathcal{L}$ into disjoint training, calibration, and test subsets, $\mathcal{L}_{\mathrm{tr}}$, $\mathcal{L}_{\mathrm{cal}}$, and $\mathcal{L}_{\mathrm{te}}$, respectively.

We consider a probabilistic classifier trained using $\mathcal{L}_{\mathrm{tr}}$. Given the input representation $x_i$ associated with pixel $i$, it returns a vector of class probabilities. For example, $x_i=\mathbf{r}_i$ in a pixel-wise hyperspectral classifier, and with co-registered LiDAR features $\boldsymbol{\ell}_i$, one may use $x_i=(\mathbf{r}_i^\top,\boldsymbol{\ell}_i^\top)^\top$. More generally, $x_i$ denotes the pixel and its associated input information, including spatial context when used by the classifier. The probability vector is
\begin{equation}
\hat{\boldsymbol{\pi}}(x_i) =
\big(\hat{\pi}_1(x_i),\ldots,\hat{\pi}_K(x_i)\big)
\in\Delta_K,
\label{eq:classprob}
\end{equation}
where, for any positive integer $b$, $\Delta_b=\{\mathbf{v}\in\mathbb{R}^b:\mathbf{v}\geq0,\ \mathbf{1}_b^\top\mathbf{v}=1\}$ denotes the probability simplex in $\mathbb{R}^b$. The corresponding land-cover map is defined by
\begin{equation}
\hat{y}_i=\arg\max_{k\in\mathcal{K}}\hat{\pi}_k(x_i),
\qquad i\in\Omega,
\label{eq:mappedclass}
\end{equation}
with a fixed rule for resolving ties. The proposed framework leaves this map unchanged and does not require a particular classifier architecture.

Given the observations, the classifier outputs, the training and calibration labels, and a target coverage level $1-\alpha$, with $\alpha\in(0,1)$, our objective is to construct two complementary outputs:
\begin{itemize}
    \item A \emph{prediction-set map} $\{C_i\}_{i\in\Omega}$, where $C_i=C(x_i)\subseteq\mathcal{K}$ is the prediction set of pixel $i$. The sets are designed to achieve the target coverage within predefined calibration groups while limiting their cardinality.
    \item A \emph{diagnosis map} $\{D_i\}_{i\in\Omega}$, where $D_i\in\mathcal{D}=\{0,1,2,3,4\}$ is the diagnostic category of pixel $i$. Category $0$ denotes a reliable classification, and the remaining categories characterize doubtful classifications through associations with interpretable pixel descriptors.
\end{itemize}
In particular, the two outputs are related by
\begin{equation}
D_i=0\quad\Longleftrightarrow\quad C_i=\{\hat{y}_i\}.
\label{eq:doubtful}
\end{equation}
A reliable classification is one whose prediction set contains the mapped class alone, which is a statement about the calibrated set rather than about the correctness of that pixel. The coverage objective concerns the prediction sets, whereas the diagnostic categories describe statistical associations with classification difficulty. Test labels are reserved for evaluation and are not used to construct either output.

As illustrated in Fig.~\ref{fig:framework}, the framework comprises three steps: spectral unmixing for the estimation of pixel descriptors (Section~\ref{sec:unmix}), unmixing-informed conformal calibration for the construction of prediction sets and identification of doubtful classifications (Section~\ref{sec:umcp}), and uncertainty diagnosis (Section~\ref{sec:diag}). The sampling assumptions and theoretical coverage guarantees are specified in Section~\ref{sec:guarantee}.

\subsection{Step 1: Spectral Unmixing}
\label{sec:unmix}
Under the linear mixing model \citep{keshava2002spectral,bioucas2012hyperspectral}, the observed spectrum of pixel $i$ is represented as
\begin{equation}
\mathbf{r}_i=\mathbf{E}\mathbf{a}_i+\boldsymbol{\varepsilon}_i,
\qquad \mathbf{a}_i\in\Delta_p,
\label{eq:lmm}
\end{equation}
where $\mathbf{E}=[\mathbf{e}_1,\ldots,\mathbf{e}_p]\in\mathbb{R}^{B\times p}$ contains the $p\geq2$ endmember spectra, $\mathbf{a}_i$ is the abundance vector, and $\boldsymbol{\varepsilon}_i$ accounts for noise and model mismatch. The endmembers are estimated from the image by vertex component analysis (VCA) \citep{nascimento2005vertex}. Given the estimated endmembers, the abundances are obtained by fully constrained least squares (FCLS) \citep{heinz2001fully}:
\begin{equation}
\hat{\mathbf{a}}_i = \argmin_{\mathbf{a}\in\Delta_p} \; \| \mathbf{r}_i - \mathbf{E}\mathbf{a} \|_2^2 .
\label{eq:fcls}
\end{equation}
The reconstructed spectrum is $\hat{\mathbf{r}}_i=\mathbf{E}\hat{\mathbf{a}}_i$. Neither endmember estimation nor abundance estimation requires reference labels.

For a vector $\mathbf v\in\Delta_b$, we define the Shannon entropy
\begin{equation}
H(\mathbf v)=-\sum_{j=1}^{b}v_j\log v_j,
\label{eq:shannon}
\end{equation}
with the convention $0\log 0=0$.

We use two physical descriptors. The first, derived from the estimated pixel composition, is the normalized \emph{abundance entropy},
\begin{equation}
m_i=\frac{H(\hat{\mathbf a}_i)}{\log p}\in[0,1].
\label{eq:entropy}
\end{equation}
It characterizes the diversity and relative balance of the endmember contributions, attaining $0$ for an abundance vector concentrated on a single endmember and $1$ for uniform abundances. High abundance entropy may reflect subpixel mixing or spectral variability represented through multiple endmembers. We therefore interpret it as a descriptor of compositional complexity rather than a direct measurement of subpixel mixing (Section~\ref{sec:controls}).

The second descriptor is the \emph{brightness},
\begin{equation}
\rho_i = \frac{1}{B}\mathbf{1}_B^\top\hat{\mathbf{r}}_i
       = \sum_{j=1}^{p} \hat{a}_{ij}\,\bar{e}_j ,
\label{eq:rho}
\end{equation}
where $\bar{e}_j=B^{-1}\mathbf{1}_B^\top\mathbf{e}_j$ is the mean reflectance of endmember $j$. It characterizes the overall reflectance level of the pixel, without distinguishing illumination effects from intrinsic material reflectance. The reconstructed and observed band means are strongly associated on the four scenes, with rank correlations of $0.998$ or above, and provide comparable diagnostic information (Section~\ref{sec:valid}). This descriptor is therefore a brightness descriptor, available with or without an unmixing step, and we keep the reconstructed form only for continuity with \eqref{eq:lmm}. Abundance entropy is the descriptor that the unmixing contributes, and it has no counterpart computable from the observed spectrum alone. Both descriptors are computed for all $i\in\Omega$. In the following, we write $m(x_i)=m_i$ and $\rho(x_i)=\rho_i$. Abundance entropy informs the conformal calibration, while both descriptors are used in the uncertainty diagnosis, together with an ensemble disagreement descriptor defined in Section~\ref{sec:diag}.

\subsection{Step 2: Conformal Calibration and Detection}
\label{sec:umcp}
The two unmixing-informed conformal prediction (UM-CP) variants use Mondrian calibration \citep{vovk2005algorithmic,vovk2013conditional}: \umm{} groups pixels by entropy, and \umcm{} groups them by class and entropy.

\subsubsection{Calibration threshold}
For a pixel $x$ and a class $k$, we use the nonconformity score of \citep{sadinle2019least}
\begin{equation}
s(x,k)=1-\hat{\pi}_k(x).
\label{eq:nonconformity}
\end{equation}
The score lies in $[0,1]$, so a threshold of $1$ or $+\infty$ admits any candidate class associated with that calibration group. An infinite threshold occurs when the group has too few calibration pixels, whereas a finite threshold of $1$ can result from zero true-class probabilities. Section~\ref{sec:fallback} addresses these degeneracies.
Given a subset $\mathcal{A}\subseteq\mathcal{L}_{\mathrm{cal}}$ with $n=|\mathcal{A}|$, let $s_{(1)}\leq\cdots\leq s_{(n)}$ be the ordered values of $s(x_i,y_i)$ for $i\in\mathcal{A}$, and let $j=\lceil(n+1)(1-\alpha)\rceil$. The split conformal threshold \citep{vovk2005algorithmic,lei2018distribution} is
\begin{equation}
\hat q(\mathcal{A})=
\begin{cases}
s_{(j)}, & j\leq n,\\
+\infty, & j>n .
\end{cases}
\label{eq:quantile}
\end{equation}
For standard conformal prediction, $\mathcal{A}=\mathcal{L}_{\mathrm{cal}}$. The two proposed variants differ in the choice of $\mathcal{A}$.

Let $S_1,\ldots,S_n$ denote the true-class scores of the calibration pixels in uniformly random order, and $S_{n+1}$ the score of a test pixel. Exchangeability means that their joint distribution is invariant under permutations:
\begin{equation}
(S_1,\ldots,S_{n+1})\overset{\mathrm{d}}{=}
(S_{\sigma(1)},\ldots,S_{\sigma(n+1)})
\label{eq:exchangeability}
\end{equation}
for every permutation $\sigma$ of $\{1,\ldots,n+1\}$.

\subsubsection{Entropy-group calibration (\umm)}
Let $g(x)$ denote the group of pixel $x$, defined by quantile boundaries of abundance entropy over the whole image, targeting $G$ groups. These boundaries are computed from the abundances alone, which makes them available for every pixel to be mapped, including the test pixels, and keeps the assumptions of Section~\ref{sec:guarantee} intact. Repeated boundaries are retained only once. For each group $g$, define
\begin{equation}
\begin{aligned}
\mathcal{A}_g&=\{i\in\mathcal{L}_{\mathrm{cal}}:g(x_i)=g\},\\
\hat q_g&=\hat q(\mathcal{A}_g).
\end{aligned}
\end{equation}
The prediction set is
\begin{equation}
C_{\mathrm{E}}(x)=\{k\in\mathcal K:s(x,k)\leq\hat q_{g(x)}\}.
\end{equation}

\subsubsection{Class--entropy calibration (\umcm)}
For class $k$, let $\mathcal{T}_k=\{i\in\mathcal{L}_{\mathrm{tr}}:y_i=k\}$ and estimate its calibration count by
\begin{equation}
n_k=|\mathcal T_k|\frac{|\mathcal L_{\mathrm{cal}}|}{|\mathcal L_{\mathrm{tr}}|}.
\end{equation}
The target number of groups for class $k$ is
\begin{equation}
G_k=\min\left(G_{\max},\max\left(1,
\left\lfloor\frac{n_k}{n_{\min}}\right\rfloor\right)\right).
\end{equation}
Here $G_{\max}$ and $n_{\min}$ control the granularity of the partition. Let $g_k(x)$ be the group of $x$ defined by the corresponding quantiles of abundance entropy among $\mathcal T_k$. A single group is used if $G_k=1$ or $|\mathcal T_k|<G_k$, and repeated boundaries are retained only once. For each class and group, define
\begin{equation}
\begin{split}
\mathcal{A}_{k,g}&=\{i\in\mathcal{L}_{\mathrm{cal}}:
y_i=k,\ g_k(x_i)=g\},\\
\hat q_{k,g}&=\hat q(\mathcal{A}_{k,g}).
\end{split}
\end{equation}
The prediction set is
\begin{equation}
C_{\mathrm{CE}}(x)=\{k\in\mathcal K:s(x,k)\leq\hat q_{k,g_k(x)}\}.
\label{eq:setce}
\end{equation}
The group $g_k(x)$ is evaluated for each candidate class $k$, without requiring the reference class of $x$.

\subsubsection{Fallback for classes that cannot be calibrated}
\label{sec:fallback}
A class whose estimated calibration count $n_k$ is very small is exposed to a degenerate threshold, infinite or equal to the maximum possible LAC score of $1$, in which case the class enters every prediction set. The sets then become uninformative while the nominal coverage is still attained. A small $n_k$ makes this outcome likely rather than certain, and the rule below acts on the risk rather than on its realization, which is what keeps the taxonomy independent of the calibration draw. We therefore pool such classes. Let
\begin{equation}
\mathcal{K}_{\mathrm{own}}=\{k\in\mathcal K: n_k\geq n_{\mathrm{cls}}\},\qquad
\mathcal{K}_{\star}=\mathcal K\setminus\mathcal{K}_{\mathrm{own}},
\end{equation}
and define the calibration group of a pixel--class pair as
\begin{equation}
\kappa(x,k)=
\begin{cases}
(k,g_k(x)), & k\in\mathcal{K}_{\mathrm{own}},\\
(\star,g_\star(x)), & k\in\mathcal{K}_\star ,
\end{cases}
\label{eq:fallback}
\end{equation}
where $g_\star$ uses the entropy quantiles of the pooled classes and the number of groups follows the same rule applied to $\sum_{k\in\mathcal K_\star}n_k$. Every pixel--class pair belongs to exactly one group, so \eqref{eq:fallback} is a Mondrian taxonomy and Theorem~\ref{prop:main} applies unchanged. Coverage is then guaranteed jointly for the pooled classes rather than separately for each of them, which is the trade-off for reducing the risk of degenerate thresholds. Concretely, a test pixel whose reference class belongs to $\mathcal K_\star$ is covered with probability at least $1-\alpha$ within its pooled group, and nothing is claimed for any single class of that group, whose coverage may fall below the target while the group attains it. The classes of $\mathcal K_{\mathrm{own}}$ keep their own guarantee. The membership test uses $n_k$, which depends on the training labels and the sampling fractions but not on the calibration--test allocation, so the taxonomy is fixed before that allocation, as the theorem requires. A rule based on the realized calibration counts or on the fitted thresholds would not satisfy this condition. We set $n_{\mathrm{cls}}=5/\alpha$, about five times the minimum number of calibration pixels below which a threshold cannot be finite.

\subsubsection{Prediction sets and doubtful classifications}
In the following, $\hat q(x,k)=\hat q_{\kappa(x,k)}$ denotes the threshold applicable to class $k$ at pixel $x$. For a calibration group $c$, let $\hat q_c=\hat q(\{i\in\mathcal L_{\mathrm{cal}}:\kappa(x_i,y_i)=c\})$. This notation covers entropy groups, class--entropy groups and the optional pooled groups of \eqref{eq:fallback}. With the score above, membership in the prediction set can equivalently be written as
\begin{equation}
\begin{aligned}
\tau(x,k)&=1-\hat q(x,k),\\
C(x)&=\{k\in\mathcal K:\hat\pi_k(x)\geq \tau(x,k)\}.
\end{aligned}
\label{eq:required}
\end{equation}
We refer to $\tau(x,k)$ as the \emph{required probability}. An infinite score threshold corresponds to $\tau(x,k)=-\infty$ and imposes no restriction. By \eqref{eq:doubtful}, the flag of pixel $i$ is
\begin{equation}
F_i=\mathbf{1}\{C(x_i)\neq\{\hat y_i\}\}.
\label{eq:flag}
\end{equation}
An empty set, a singleton different from the mapped class, or a set containing multiple classes flags a doubtful pixel ($F_i=1$). Otherwise, the pixel is termed reliable ($F_i=0$).

\subsection{Step 3: Diagnosis of Doubtful Classifications}
\label{sec:diag}
This step assigns a diagnostic category to each doubtful pixel using descriptor-specific difficulty curves.

\subsubsection{Diagnostic descriptors}
The diagnosis uses abundance entropy $m$ and brightness $\rho$ from \eqref{eq:entropy} and \eqref{eq:rho}, and an auxiliary ensemble of $T$ classifiers trained on $\mathcal L_{\mathrm{tr}}$. Let $\mathbf p_t(x)$ be the probability vector of member $t$ and $\bar{\mathbf p}(x)=T^{-1}\sum_{t=1}^T\mathbf p_t(x)$. Ensemble disagreement is
\begin{equation}
u(x)=H(\bar{\mathbf p}(x))-\frac{1}{T}\sum_{t=1}^T H(\mathbf p_t(x)),
\label{eq:epistemic}
\end{equation}
where $H$ is defined in \eqref{eq:shannon}. This is the mutual information between a uniformly sampled ensemble member and a class sampled from its predictive distribution at $x$ \citep{hullermeier2021aleatoric}.

\subsubsection{Difficulty curves}
For each descriptor $d\in\{m,\rho,u\}$, sort the calibration pixels by $d(x_i)$ and select $J$ sliding windows $\mathcal W_{d,j}$ of consecutive pixels, centered at equally spaced positions in this ordering. Let $z_{d,j}$ be the descriptor value at the center of window $j$. Define
\begin{equation}
\begin{aligned}
\tau_{\mathrm{all}}&=1-\hat q(\mathcal L_{\mathrm{cal}}),\\
\tau_{d,j}&=1-\hat q(\mathcal W_{d,j}).
\end{aligned}
\end{equation}
Assuming sufficient calibration samples for finite thresholds, we construct the curve $\tau_d(z)$ by linear interpolation of $(z_{d,j},\tau_{d,j})$, with constant extrapolation at the endpoints. The diagnostic strength is
\begin{equation}
\delta_d(x)=\tau_{\mathrm{all}}-\tau_d(d(x)).
\label{eq:strength}
\end{equation}
A positive strength indicates a lower required probability than for the pooled calibration set, i.e., a lower quantile of the true-class probabilities. We use this as an operational measure of score-based difficulty, which need not imply a higher classification error rate.

To assess the stability of this difference, draw $M$ bootstrap samples $\mathcal W^{*(b)}_{d,j}$ with replacement within each window. Define
\begin{equation}
\begin{aligned}
L_{d,j}&=\tau_{\mathrm{all}}-\operatorname{Quantile}_{1-\beta}
\big(\{\tau_{d,j}^{*(b)}\}_{b=1}^{M}\big),\\
\tau_{d,j}^{*(b)}&=1-\hat q(\mathcal W^{*(b)}_{d,j}).
\end{aligned}
\end{equation}
The quantile here is the empirical bootstrap percentile, and \eqref{eq:quantile} is applied to the multiset of resampled scores. Interpolating the $L_{d,j}$ as above gives $L_d(z)$. The indicator
\begin{equation}
I_d(x)=\mathbf{1}\{L_d(d(x))>0\}
\label{eq:screen}
\end{equation}
defines a pointwise bootstrap screen (termed significance below). It treats $\tau_{\mathrm{all}}$ as fixed and does not account for spatial dependence or multiple comparisons across overlapping windows, so it is descriptive rather than a formal test of significance. Section~\ref{sec:protocol} specifies the parameters.

\subsubsection{Diagnostic categories}
Let $d_i^\star$ maximize $\delta_d(x_i)$ among the descriptors $d\in\{m,\rho\}$ with $I_d(x_i)=1$, when this set is nonempty, breaking ties in favor of $m$. Then
\begin{equation}
D_i=\begin{cases}
0, & F_i=0,\\
1, & F_i=1,\ d_i^\star=m,\\
2, & F_i=1,\ d_i^\star=\rho,\\
3, & F_i=1,\ d_i^\star\text{ undefined},\ I_u(x_i)=1,\\
4, & \text{otherwise}.
\end{cases}
\end{equation}
The map labels categories $0$--$4$ as reliable, mixture, reflectance, disagreement and undetermined, after the component that meets the bootstrap rule. Mixture and reflectance indicate that the abundance-entropy or the reflectance component meets it, the larger strength deciding when both do. The category name reflectance refers to the component built on the brightness descriptor $\rho$ of \eqref{eq:rho}, the mean reflectance of the pixel. Disagreement indicates that only the ensemble-disagreement component meets it, and undetermined that none of the three components does. These are operational labels, and no category identifies a cause of an individual error. Algorithm~\ref{alg:diag} summarizes the procedure.
The physical descriptors take precedence over ensemble disagreement because each of them points to a specific check on the observation, such as finer-resolution imagery or the radiometric preprocessing, whereas disagreement reports the behavior of the classifier and indicates no such check. Both physical descriptors satisfy the diagnostic rule for 19\% of the doubtful pixels on MUUFL Gulfport, 8\% on Houston 2018 and 3\% on Trento and Houston 2013. In these cases the category follows the larger diagnostic strength of \eqref{eq:strength}, and a tie between the two strengths is resolved in favor of $m$ by convention.

\begin{algorithm}[t]
\caption{Diagnosis Map}
\label{alg:diag}
\begin{algorithmic}[1]
\REQUIRE HSI (and auxiliary rasters such as LiDAR), training and calibration pixels, target coverage $1-\alpha$
\STATE Unmix the HSI (VCA, FCLS) and compute $m$ and $\rho$ for every pixel
\STATE Train the probabilistic classifier and auxiliary ensemble on the training subset, then compute class probabilities, the mapped classes, and $u$ \eqref{eq:epistemic}
\STATE Calibrate the thresholds \eqref{eq:quantile} by entropy group (\umm{}) or by class and entropy group (\umcm{}), depending on the available calibration pixels, optionally pooling the classes that have too few of them \eqref{eq:fallback}, and build the prediction set of every pixel
\STATE Compute flags $F_i$ using \eqref{eq:flag}
\STATE Compute the required probability \eqref{eq:required} of the scene and its difficulty curves along $m$, $\rho$, and $u$, and the strengths \eqref{eq:strength} and their significance \eqref{eq:screen}
\STATE Assign diagnostic categories $D_i$ from the diagnostic strengths and significance indicators
\RETURN prediction-set map $\{C_i\}_{i\in\Omega}$ and diagnosis map $\{D_i\}_{i\in\Omega}$
\end{algorithmic}
\end{algorithm}

\subsection{Theoretical Guarantees and Implications}
\label{sec:guarantee}
Under exchangeability of the calibration and test scores \eqref{eq:exchangeability}, standard conformal prediction guarantees marginal coverage:
\begin{equation}
\mathbb P\big(y_t\in C(x_t)\big)\geq 1-\alpha,
\label{eq:marginalcoverage}
\end{equation}
for a randomly sampled test pixel $t$. Mondrian calibration extends this guarantee to predefined entropy or class--entropy groups. Moreover, a classification error that is not flagged necessarily constitutes a coverage failure.

Formally, we adopt a design-based finite-population perspective \citep{wieczorek2023design}. Define the calibration group of a pixel--class pair by
\begin{equation}
\kappa(x,k)=
\begin{cases}
g(x), & \text{\umm},\\
(k,g_k(x)), & \text{\umcm}.
\end{cases}
\end{equation}
For the optional class-pooling extension, $\kappa$ is instead given by \eqref{eq:fallback}. The preceding definitions of the prediction set and group-specific thresholds apply to all three taxonomies.
Let $n_c$ denote the number of calibration pixels in calibration group $c$.

\begin{theorem}
\label{prop:main}
Fix the image, the labeled population $\mathcal L$ and the training set $\mathcal L_{\mathrm{tr}}$. Conditional on the image, training set and any independent auxiliary randomness, assume that the scores and group boundaries are fixed before the calibration--test allocation. Draw $\mathcal L_{\mathrm{cal}}$ uniformly among subsets of fixed size of $\mathcal L\setminus\mathcal L_{\mathrm{tr}}$, and the test pixel $t$ uniformly from the remaining pixels. For any event $A_{c,h}=\{\kappa(x_t,y_t)=c,\ n_c=h\}$ of positive probability,
\begin{equation}
\mathbb P(y_t\in C(x_t)\mid A_{c,h})\geq 1-\alpha .
\label{eq:guarantee}
\end{equation}
For class-wise calibration and \umcm{} without class pooling, this bound also holds under uniform calibration sampling with fixed sample sizes within each reference class, independently across classes, with the test pixel drawn uniformly from the remainder. Under the pooled taxonomy of \eqref{eq:fallback}, the bound is stated for the uniform design above, the pooled group mixing reference classes whose sample sizes that design does not fix separately.
\end{theorem}

A classification error that is not flagged means that the mapped class is the only member of the prediction set and differs from the reference class, so the prediction set misses the reference class. The silent-error bound therefore follows from \eqref{eq:guarantee} alone.

\begin{corollary}
\label{cor:silent}
Under the assumptions of Theorem~\ref{prop:main}, for any of its taxonomies, the pooled one of \eqref{eq:fallback} included,
\begin{equation}
\mathbb P(\hat y_t\neq y_t,\ F_t=0\mid A_{c,h})\leq \alpha .
\label{eq:silentbound}
\end{equation}
\end{corollary}

The Supplement proves the result (Section~\ref{S-app:proof}). The statement holds for any taxonomy fixed before the calibration--test allocation, which covers the entropy groups, the class--entropy groups and the pooled groups of Section~\ref{sec:fallback}, each with the scope of its own groups. It concerns random calibration and test draws within the labeled population, not individual pixels or diagnostic categories. Extension to the entire image requires an appropriate reference-label sampling design, and spatially disjoint calibration and test sets need not satisfy the assumptions. Equation~\eqref{eq:silentbound} bounds the joint probability of error and no warning, not the error rate among reliable pixels.

\section{Validation of the Diagnosis}
\label{sec:valdesign}
\begin{figure*}[!t]
\centering
\begin{minipage}[t]{0.325\textwidth}
\centering
\includegraphics[width=\linewidth]{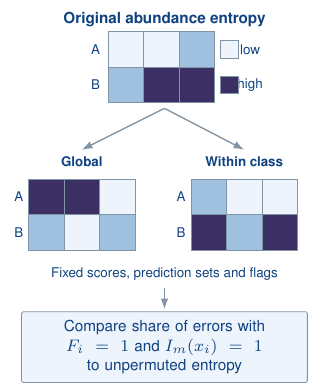}\par
\small(a) Entropy permutation
\end{minipage}\hfill
\begin{minipage}[t]{0.325\textwidth}
\centering
\includegraphics[width=\linewidth]{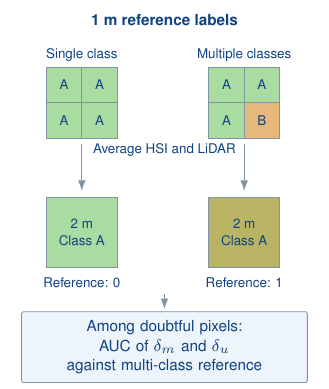}\par
\small(b) Spatial degradation
\end{minipage}\hfill
\begin{minipage}[t]{0.325\textwidth}
\centering
\includegraphics[width=\linewidth]{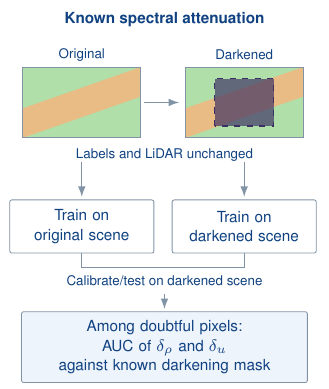}\par
\small(c) Controlled darkening
\end{minipage}
\caption{Diagnostic validation designs. (a) Global or within-mapped-class entropy permutation (A and B) preserves the prediction sets and flags. (b) Aggregating fine-resolution observations defines a coarse single-class/multi-class reference from original labels. (c) Spectral attenuation is applied to selected regions, with or without representation in training. In (b) and (c), the area under the receiver operating characteristic curve (AUC) evaluates the continuous diagnostic strengths against the binary reference among doubtful evaluation pixels.}
\label{fig:validation_design}
\end{figure*}

Reference land-cover labels establish whether a class assignment is correct, but not why it is incorrect. Unlike prediction-set coverage and error detection, the relevance of the diagnostic categories therefore cannot be assessed directly against these labels. We propose three complementary validation designs (Fig.~\ref{fig:validation_design}) to investigate whether the diagnostic descriptors convey information about the conditions associated with classification difficulty.

The first design tests the informativeness of abundance entropy against randomized versions of the same descriptor. The other two provide references for specific conditions: multi-class composition at a coarser spatial resolution and a known decrease in spectral reflectance. These references allow us to assess the continuous diagnostic strengths defined in \eqref{eq:strength}, without requiring ground-truth explanations for individual classification errors.

\subsection{Randomized-descriptor validation}
\label{sec:val_null}
Inspired by the use of randomized baselines for evaluating feature attribution methods \citep{hooker2019benchmark}, we test whether the entropy-related diagnostic information depends on the association between abundance entropy and individual pixels. The classifier, calibration scores, prediction sets and flags are kept fixed. We randomly permute abundance entropy across the labeled pixels and recompute its difficulty curve and significance indicator. A second permutation is restricted to pixels with the same mapped class, preserving the class-specific distribution of entropy while disrupting its association with individual pixels within each class.

For each permutation, we measure the proportion of all test errors for which the pixel is doubtful and the abundance-entropy component is significant, and compare it with the proportion obtained from the original entropy values. A decrease under global permutation indicates that the descriptor contributes information beyond the curve-based procedure. A decrease under within-class permutation indicates information beyond mapped-class membership. We also report the fraction of permutations meeting or exceeding the original proportion, as a descriptive comparison rather than a formal permutation-test significance level.

The comparison is conditional on the original classifier and flags, which themselves depend on abundance entropy in our experiments. It therefore assesses the descriptor's association with classification difficulty within the fixed detection pipeline, rather than establishing independent added diagnostic value.

\subsection{Spatial-degradation validation}
\label{sec:val_spatial}
Following the use of fine-resolution data to construct abundance reference maps at coarser resolutions \citep{williams2017application}, we aggregate the hyperspectral and, when available, auxiliary observations over non-overlapping spatial blocks. We rerun the classification and diagnosis on the degraded scene. For blocks with a reference label at every fine-resolution pixel, we define a coarse reference indicating whether the block covers a single land-cover class or several classes.

Blocks with a unique most frequent reference class can provide coarse classification labels for training and calibration. For diagnosis evaluation, we consider fully labeled blocks not used for training or calibration, including blocks without a unique most frequent class. The binary single-class/multi-class reference is not an input to the diagnosis. Among doubtful evaluation pixels, we compare the abundance-entropy and ensemble-disagreement strengths with this reference using the area under the receiver operating characteristic curve (AUC). This assesses whether the strengths rank multi-class pixels above single-class pixels. The reference concerns semantic land-cover composition, not the physical abundances of individual materials.

\subsection{Controlled radiometric validation}
\label{sec:val_dark}
Inspired by controlled input perturbations for evaluating predictive uncertainty under dataset shift \citep{ovadia2019can}, we darken selected spatial regions by multiplying their spectra by a constant factor below one. The land-cover reference labels and auxiliary geometric observations remain unchanged. The intervention therefore modifies the spectral measurements without changing the underlying scene composition.

We consider two training conditions: classifiers trained on the darkened scene, where the radiometric perturbation can be represented in the training data, and classifiers trained on the original scene, where this perturbation is absent. In both cases, calibration and evaluation use the darkened scene. The known darkening mask serves as the binary reference: among doubtful test pixels, we evaluate the AUC of the reflectance and ensemble-disagreement strengths against this mask. We also compare classification error rates in darkened and other test pixels to assess whether the intervention is associated with increased difficulty.

Together, these tests assess the relevance and complementarity of the descriptors under controlled conditions. The comparison with other uncertainty indicators at a matched flagged-pixel budget is a separate evaluation of error detection (Section~\ref{sec:compare}).


\section{Experimental Setup}
\label{sec:setup}

\subsection{Data}
\label{sec:data}
The framework is evaluated on hyperspectral--LiDAR land-cover classification. Four public scenes with co-registered HSI and LiDAR data are considered (Table~\ref{tab:data}). \emph{MUUFL Gulfport} covers a university campus at a ground sampling distance of 1~m, with 64 bands between 405 and 1005~nm \citep{gader2013muufl}. Its 11 classes \citep{du2017technical} are highly imbalanced, ranging from 23\,246 labeled pixels for trees to 183 for yellow curb. \emph{Trento} covers a rural area at 1~m with six classes \citep{rasti2017fusion}. \emph{Houston 2013} covers a campus and its surroundings at 2.5~m with 15 balanced classes \citep{debes2014hyperspectral}. Its labeled pixels form sparse polygons that cover 2.3\% of the image. \emph{Houston 2018}, from the 2018 IEEE GRSS Data Fusion Contest~\citep{xu2019advanced}, has a resolution of 1~m and 20 classes. To keep the computational cost comparable across scenes, we use a random subset of 60\,000 of its 504\,856 labeled pixels, drawn once. This subset preserves the class imbalance of the scene, and three of its classes contain fewer than 100 pixels (Table~\ref{S-tab:h18} of the Supplement). The cost is driven by the convolutional network, whose training and inference on this scene take about a quarter of an hour per split. The subset therefore keeps the main comparison at a cost comparable to the other scenes, and Section~\ref{S-sec:fullh18} of the Supplement reports both classifiers on all labeled pixels.

\begin{table}[t]
\centering
\caption{Scenes Used in the Experiments}
\label{tab:data}
\setlength{\tabcolsep}{3pt}
\footnotesize
\begin{tabular}{lcccc}
\toprule
 & MUUFL & Trento & Houston 2013 & Houston 2018 \\
\midrule
Size (pixels) & $325 \times 220$ & $166 \times 600$ & $349 \times 1905$ & $601 \times 2384$ \\
Spectral bands & 64 & 63 & 144 & 50 \\
LiDAR rasters & 4 & 2 & 1 & 1 \\
Classes & 11 & 6 & 15 & 20 \\
Labeled pixels & 53\,687 & 30\,214 & 15\,029 & 60\,000 \\
Smallest class & 183 & 479 & 325 & 23 \\
Largest class & 23\,246 & 10\,501 & 1\,268 & 26\,514 \\
\bottomrule
\end{tabular}
\end{table}

\subsection{Protocol}
\label{sec:protocol}
\emph{Sampling.} The labeled pixels are randomly split into 5\% for training, 10\% for calibration, and 85\% for testing. This setting represents a map produced and calibrated with labels collected over the mapped area, as assumed in Section~\ref{sec:guarantee}. The calibration share exceeds the training share because group-conditional calibration distributes its pixels over the calibration groups, each of which needs enough samples for a finite threshold, whereas the training share reflects the small number of reference labels usually available when the map is produced. Results are averaged over 30 random splits on the first three scenes, and over 10 splits on Houston 2018 and for the deep network. For computational reasons, some auxiliary analyses use the first splits only: 20 for the accuracy table and the comparison with other indicators, 10 (5 on Houston 2018) for the degradation and darkening experiments, and 5 for the curves of Fig.~\ref{fig:levels}. Because neighboring pixels are similar, random sampling provides no information on the behavior of the map in another area \citep{liang2017sampling}. Each image is therefore also divided into blocks of $25 \times 25$ pixels, and two block-based schemes are considered. In the first, the training blocks are disjoint from those that supply the calibration and test pixels. In the second, the training, calibration, and test pixels all come from disjoint blocks (Section~\ref{sec:spatial}).

\emph{Parameters.} We fix $p=10$ endmembers before experimentation. Among ten VCA runs, we retain the solution with the smallest reconstruction error on up to 5,000 randomly selected pixels. For larger images, VCA uses a random subset of 200,000 pixels. We select $G=8$, $G_{\max}=4$, and $n_{\min}=100$ on ten development splits of MUUFL Gulfport, excluded from the reported splits, and apply them unchanged elsewhere. The development splits use seeds 100 to 109 from the same labeled population. Overlap of the fixed labeled population between development and evaluation splits does not by itself invalidate the guarantee, because the selected parameters then depend only on this population and on allocations drawn independently of the evaluation allocations. To rule out any influence of the reported splits on this selection, we repeated the MUUFL Gulfport experiment on 30 new splits (seeds 200 to 229) with the parameters frozen, and obtained comparable coverage balance and set sizes (see the Supplement). Unless specified otherwise, $1-\alpha=0.90$. For the difficulty curves, we use nominal width $w=\max(60,\lfloor n_{\mathrm{cal}}/30\rfloor)$ with $n_{\mathrm{cal}}=|\mathcal L_{\mathrm{cal}}|$, $2\lfloor w/2\rfloor$ consecutive samples per window, $J=50$ centers, $M=100$ bootstrap resamples and $\beta=0.05$. We also assess sensitivity to $M=1000$.

\emph{Classification.}\label{sec:fusion} For the conventional classifiers, each pixel is represented by a fused feature vector. The hyperspectral features comprise the estimated abundances, abundance entropy, maximum abundance, and reconstruction error, together with their means over a $5\times5$ window, yielding $2p+6$ features. LiDAR features describe the local geometry through height above ground, roughness, slope, and a morphological profile of height (see the Supplement). The fused features are used to train a random forest (RF) \citep{breiman2001random} with 300 trees or a support vector machine (SVM) with a Gaussian kernel \citep{cortes1995support,platt1999probabilistic}, whose hyperparameters are selected by cross-validation on each training set. To compute ensemble disagreement, we train a separate RF on the same training pixels and features, with 300 trees and a minimum of 10 training pixels per leaf. Regularizing the auxiliary RF avoids the nearly pure leaves of fully grown trees, which would make the within-member entropy small. All reported diagnosis experiments use RF as the primary classifier.

\emph{Calibration variants.} We use \umcm{} for diagnosis except on the Houston 2018 subset, where some classes have too few calibration samples and we use \umm{}. The score threshold in \eqref{eq:quantile} is finite only for $n\geq\lceil1/\alpha\rceil-1$. UM-CP modifies the calibration and is compatible with adaptive prediction sets (APS), regularized adaptive prediction sets (RAPS) \citep{romano2020classification,angelopoulos2021uncertainty}, and SACP \citep{liu2025spatial}. Diagnosis uses the score in \eqref{eq:nonconformity}.

\emph{Compared methods.} We compare abundance--LiDAR features (ABU+LID) with spectra--LiDAR features (HSI+LID), and also train a two-branch convolutional neural network (CNN) on $9\times9$ HSI and LiDAR patches \citep{hang2020classification}. The calibration baselines are least ambiguous set-valued classification (LAC) \citep{sadinle2019least}, class-wise calibration \citep{ding2023class}, APS, RAPS, and SACP following the aggregation rule of the authors' public implementation.

\emph{Diagnosis validation.} We use 20 permutations of each type per split. Spatial degradation averages the observations over $2\times2$ blocks of 1~m pixels, followed by classification and diagnosis with \umm{}. For darkening, spectra in randomly selected $25\times25$ blocks (approximately 15\% of the scene) are multiplied by 0.3. Endmembers from the original scene are retained, and abundances are re-estimated by FCLS. The primary classifier and auxiliary ensemble are trained according to each intervention condition.

\emph{Evaluation criteria.} We assess error detection through the share of doubtful test pixels, the share of errors they contain, and error rates among flagged and reliable pixels. Prediction sets are evaluated by mean size and coverage balance. We compute the mean absolute deviation from target coverage across ten equally sized test entropy groups (\emph{entropy gap}) and across classes (\emph{class gap}), as well as the least-covered group and class. The evaluation groups differ from the calibration groups, although both use the same descriptor. The Supplement reports additional metrics.

\section{Results}
\label{sec:results}

The results examine error detection, diagnostic relevance, and prediction-set coverage and efficiency. Unless otherwise stated, the classifier is the RF on ABU+LID, the target coverage is 90\%, and the prediction sets are those of \umcm{} (\umm{} on Houston 2018, owing to its rare classes).

\subsection{Calibration Without Auxiliary Data}
\label{sec:nolidar}
The calibration and the diagnosis read class probabilities and pixel descriptors, so neither requires the LiDAR. We therefore begin with hyperspectral features alone, using the abundance features of Section~\ref{sec:setup} without any LiDAR raster (Table~\ref{tab:nolidar}). Entropy-informed calibration reduces the entropy coverage gap on all four scenes, from 0.0375 to 0.0144 on MUUFL Gulfport, from 0.0596 to 0.0126 on Trento, from 0.0279 to 0.0214 on Houston 2013 and from 0.0186 to 0.0092 on the Houston 2018 subset. Class--entropy calibration raises the worst-class coverage to between 0.833 and 0.876, within 0.012 of the fused setting on every scene. The method therefore applies to hyperspectral maps produced without auxiliary geometric data.

Adding the LiDAR rasters improves the classifier rather than the calibration. The overall accuracy rises on every scene, by 2.8 points on MUUFL Gulfport, 1.7 on Trento, 6.8 on Houston 2013 and 7.7 on Houston 2018, and the prediction sets are smaller in these experiments. After entropy-informed calibration, coverage balance and worst-class coverage remain similar with and without LiDAR. The remaining experiments therefore use the fused features, which give the most accurate maps, and the LiDAR enters this article only through the classifier. Section~\ref{S-sec:hsionly} of the Supplement adds the spectral features taken alone, with the same conclusion.

\begin{table}[t]
\centering
\caption{Calibration With and Without LiDAR}
\label{tab:nolidar}
\footnotesize
\setlength{\tabcolsep}{3pt}
\begin{tabular}{llcccc}
\toprule
 & & & \multicolumn{2}{c}{Entropy gap} & \umcm{} \\
\cmidrule(lr){4-5}
Scene & Features & OA & Standard & \umm{} & Worst \\
\midrule
\multirow{2}{*}{MUUFL}
 & HSI only & 0.896 & 0.0375 & \textbf{0.0144} & 0.859 \\
 & + LiDAR  & 0.924 & 0.0435 & \textbf{0.0138} & 0.854 \\
\midrule
\multirow{2}{*}{Trento}
 & HSI only & 0.977 & 0.0596 & \textbf{0.0126} & 0.876 \\
 & + LiDAR  & 0.994 & 0.0327 & \textbf{0.0131} & 0.873 \\
\midrule
\multirow{2}{*}{H. 2013}
 & HSI only & 0.898 & 0.0279 & \textbf{0.0214} & 0.833 \\
 & + LiDAR  & 0.966 & 0.0238 & \textbf{0.0205} & 0.839 \\
\midrule
\multirow{2}{*}{H. 2018}
 & HSI only & 0.779 & 0.0186 & \textbf{0.0092} & 0.846 \\
 & + LiDAR  & 0.856 & 0.0255 & \textbf{0.0096} & 0.858 \\
\bottomrule
\end{tabular}
\tabnote{RF, 90\% target coverage, means over 30 random splits and over 10 on Houston 2018 (H.). HSI only: abundance features, no LiDAR raster. OA: overall accuracy. Entropy gap: mean absolute deviation from the target across the entropy groups, under standard and under \umm{} calibration. Worst: coverage of the least covered class under \umcm{}.}
\end{table}

\begin{table*}[t]
\centering
\caption{Diagnosis Maps at 90\% Target Coverage}
\label{tab:diag}
\footnotesize
\setlength{\tabcolsep}{3pt}
\begin{tabular}{lccccccccc}
\toprule
 & \multicolumn{2}{c}{Doubtful pixels} & \multicolumn{3}{c}{Error rate} & \multicolumn{4}{c}{Diagnostic category (pixels / errors)} \\
\cmidrule(lr){2-3}\cmidrule(lr){4-6}\cmidrule(lr){7-10}
Scene & Share & Errors contained & Map & Reliable & Doubtful & Mixture & Reflectance & Disagreement & Undetermined \\
\midrule
MUUFL Gulfport (27 splits) & 19.6 & 75.9 & 7.6 & 2.3 & 29.5 & 5.8 / 25 & 8.2 / 32 & 3.2 / 14 & 2.4 / 5 \\
MUUFL Gulfport (30 splits) & 27.6 & 78.3 & 7.6 & 2.9 & 27.3 & 8.1 / 26 & 10.1 / 32 & 3.4 / 14 & 6.1 / 6 \\
Trento & 9.2 & 82.3 & 0.6 & 0.1 & 5.6 & 1.2 / 27 & 1.7 / 17 & 4.5 / 30 & 1.8 / 9 \\
Houston 2013 & 9.6 & 68.1 & 3.4 & 1.2 & 24.5 & 1.1 / 7 & 1.3 / 9 & 4.7 / 32 & 2.5 / 19 \\
Houston 2018 & 19.8 & 56.4 & 14.4 & 7.8 & 41.2 & 6.8 / 19 & 3.0 / 9 & 4.6 / 16 & 5.3 / 13 \\
\bottomrule
\end{tabular}
\tabnote{RF on ABU+LID, \umcm{} sets (\umm{} sets on Houston 2018). Means over the test pixels of 30 random splits (10 on Houston 2018), in percent. Each category gives the share of test pixels / share of map errors. The first MUUFL Gulfport row excludes three splits in which a rare class enters every prediction set (Section~\ref{sec:where}).}
\end{table*}

\subsection{Spatial Distribution of Doubtful Pixels}
\label{sec:where}
\begin{figure*}[!t]
\centering
\includegraphics[width=\textwidth]{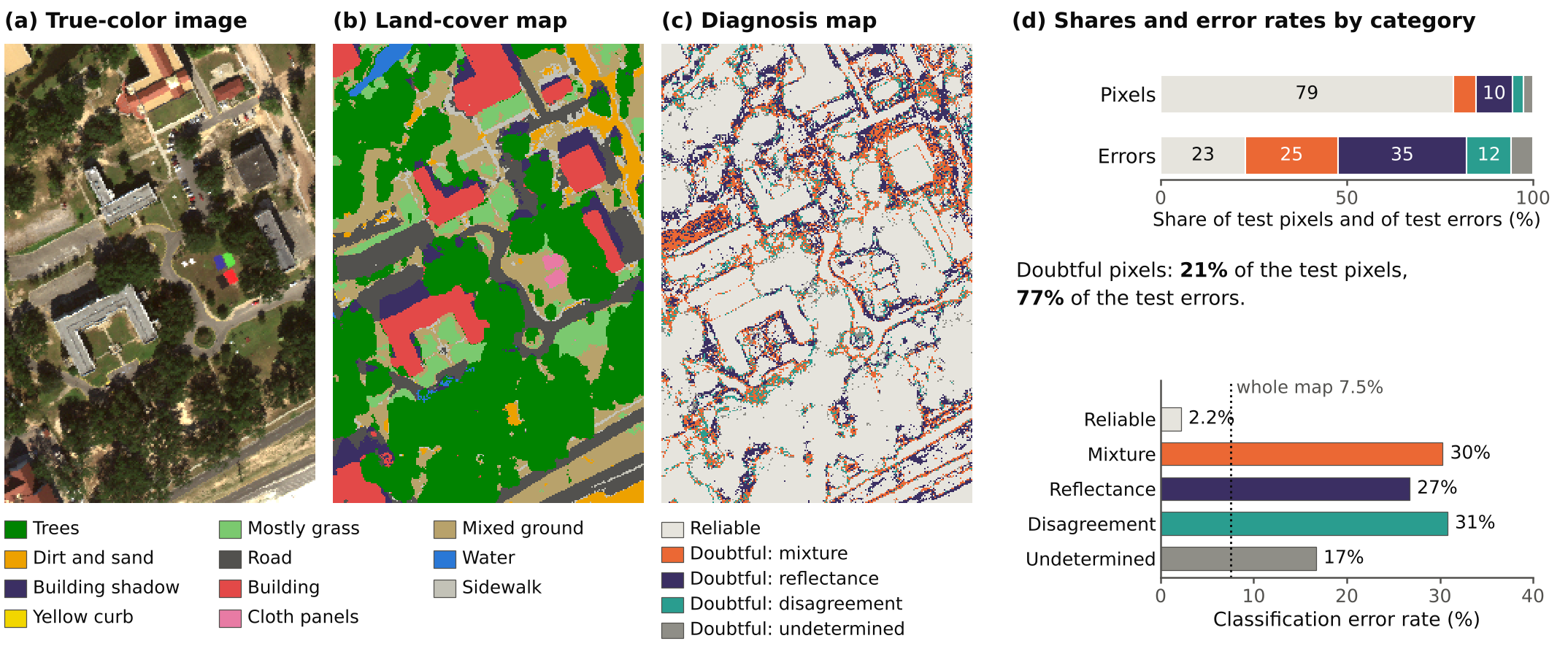}
\caption{Diagnosis map on MUUFL Gulfport (RF on abundance and LiDAR features, 90\% target coverage, one random split). (a) True-color composite. (b) Land-cover map. (c) Diagnosis map, with operational categories defined in Section~\ref{sec:diag}. A pixel is reliable only when its mapped class is the sole candidate. (d) Shares of evaluated pixels and errors by category (top), and corresponding classification error rates (bottom). Table~\ref{tab:diag} reports the means over splits.}
\label{fig:hero}
\end{figure*}

Fig.~\ref{fig:hero} illustrates one diagnosis map and Table~\ref{tab:diag} summarizes the four scenes. Doubtful pixels constitute 9\% to 28\% of the test pixels but contain 56\% to 82\% of the errors. Reliable pixels have substantially lower error rates than the map as a whole. On MUUFL Gulfport, for example, the reliable-pixel error rate is 2.9\%, compared with 7.6\% overall.

\begin{figure}[t]
\centering
\includegraphics[width=\columnwidth]{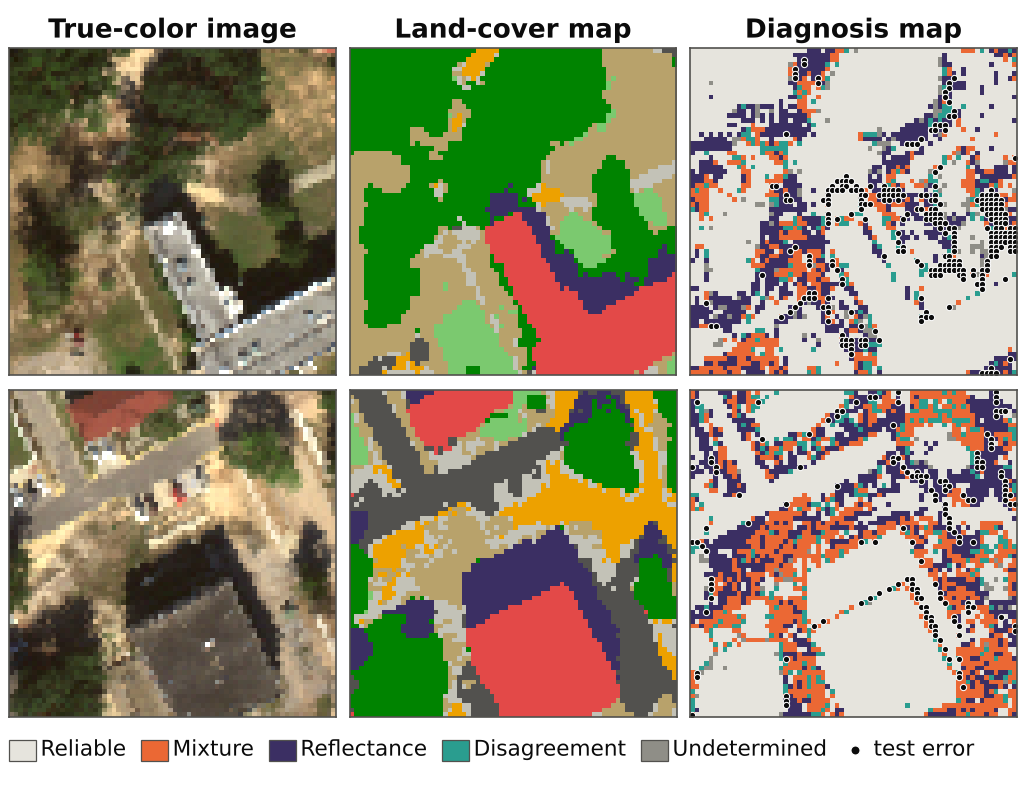}
\caption{Two close-ups ($70 \times 70$ pixels each) of the maps in Fig.~\ref{fig:hero}. Doubtful pixels follow the outlines of buildings, tree crowns, shadows, and roads. Dots mark misclassified test pixels. Most of them fall on doubtful pixels, but not all. In the first close-up, a compact patch of mixed ground mapped as grass is only partly flagged as doubtful.}
\label{fig:zoom}
\end{figure}

Doubtful pixels follow roof edges, tree crowns and their shadows, and road borders, whereas homogeneous interiors tend to be reliable. In the illustrated split, 57\% of doubtful test pixels are adjacent to a mapped class boundary, compared with 7\% of reliable ones. These spatial patterns are especially useful for map assessment: regions with comparable global accuracy can require different validation strategies if their uncertainty is concentrated near object interfaces or extends across homogeneous areas. The close-ups in Fig.~\ref{fig:zoom} also reveal missed errors. Among the misclassified doubtful pixels of this split, 63\% have the reference class in their prediction set, providing alternative labels for inspection.

\emph{Unstable splits.} On three MUUFL Gulfport splits, yellow curb has either too few calibration samples (six) or enough zero true-class probabilities to make its required probability zero. In either case, the class enters every prediction set and all pixels are flagged. The map is then visibly uninformative. Excluding these splits gives 19.6\% doubtful pixels containing 75.9\% of the errors, and Table~\ref{tab:diag} retains both estimates. The fallback of Section~\ref{sec:fallback} prevents this degeneracy in all 30 splits (Table~\ref{tab:fallback}).

\subsection{Diagnostic Characterization of Doubtful Pixels}
\label{sec:why}

Increasing the number of bootstrap resamples from 100 to 1000 preserves the diagnostic category of 92\% to 96\% of doubtful pixels across scenes, and the mean share of errors assigned to each category changes by less than 1.5 percentage points. We retain 100 resamples for computational reasons.

\begin{figure*}[!t]
\centering
\includegraphics[width=\textwidth]{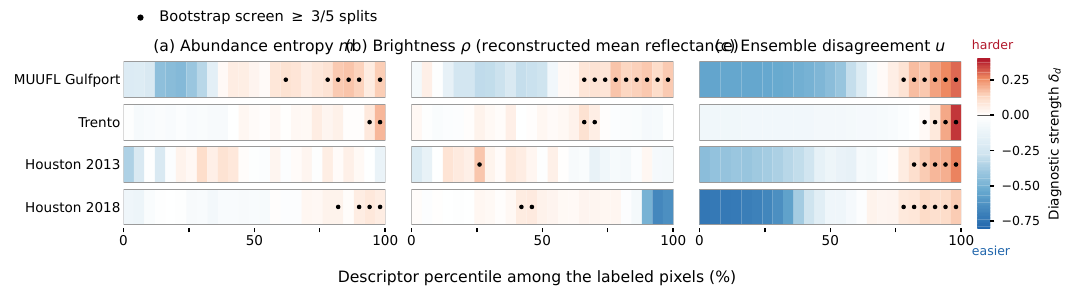}
\caption{Diagnostic strength $\delta_d$ from \eqref{eq:strength} along (a) abundance entropy, (b) brightness, and (c) ensemble disagreement, for the four scenes (RF on ABU+LID, 90\% target coverage, means over the first five splits). Each cell corresponds to one of 25 descriptor percentiles among labeled pixels, whereas the difficulty curves are estimated from calibration pixels. Red cells indicate lower required probabilities than pooled calibration (higher score-based difficulty), blue cells higher ones, and white corresponds to zero. The color scale is common to the three panels. Black dots mark percentiles satisfying the bootstrap screen \eqref{eq:screen} in at least three of the five splits.}
\label{fig:levels}
\end{figure*}

\emph{Descriptor-specific difficulty.} Fig.~\ref{fig:levels} maps the descriptor-specific difficulty relative to pooled calibration across scenes. On MUUFL Gulfport, the entropy strength increases at high percentiles and satisfies the bootstrap screen above approximately the 60th percentile at several locations. Screened entropy strengths are confined to the upper tail on Trento and Houston 2018 and are absent on Houston 2013. The reflectance strength is positive and screened at higher reflectances on MUUFL Gulfport, including bright surfaces such as sidewalks and curbs, but at intermediate reflectances on Houston 2018. High ensemble disagreement is associated with increased score-based difficulty on all four scenes. The absolute required-probability curves are provided in Supplementary Fig.~\ref{S-fig:levels_absolute}.

\emph{Distribution of errors across diagnostic categories.} The physical categories contain 57\% of the errors on MUUFL Gulfport (27 splits) and 44\% on Trento, but only 16\% on Houston 2013, where the disagreement category is more prominent (32\%). The latter scene has sparse reference polygons drawn within relatively homogeneous objects, consistent with the weak association with entropy. Houston 2018 exhibits a more even distribution across categories. These exclusive map categories conceal overlapping associations: on MUUFL Gulfport, 55\% of doubtful pixels have multiple significant components. The mixture and disagreement categories are also more concentrated at mapped class boundaries than the undetermined category in the illustrated split.

\begin{figure}[t]
\centering
\includegraphics[width=\columnwidth]{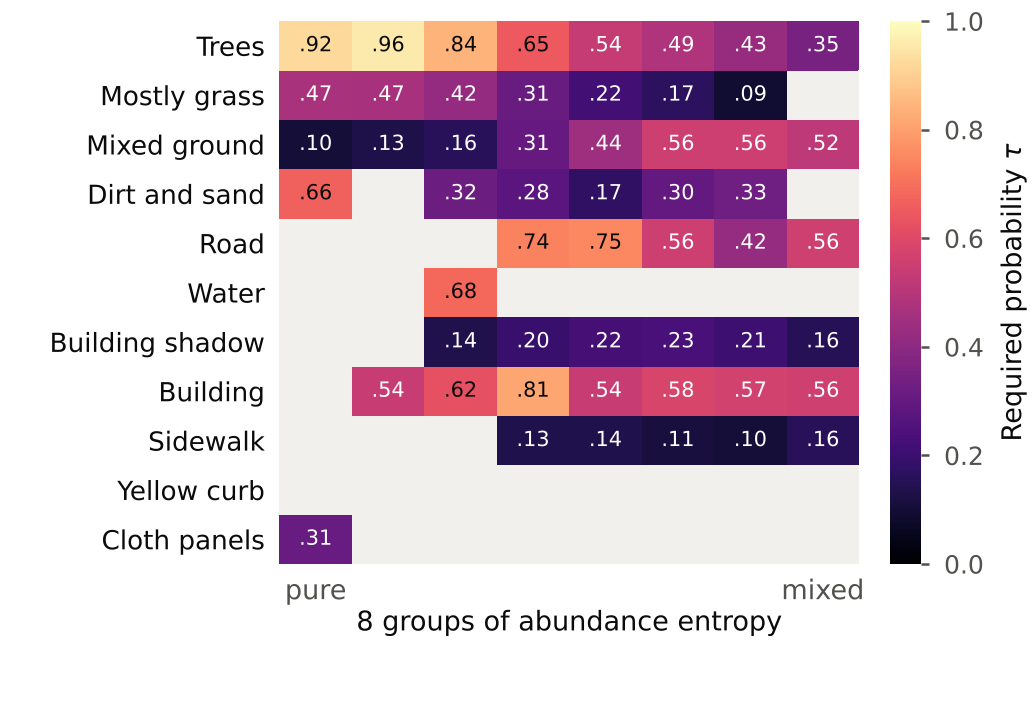}
\caption{Required probability by reference class and abundance entropy on MUUFL Gulfport (mean over 30 splits). Columns show the eight entropy groups, from low to high entropy. Dark cells indicate lower required probabilities, and cells with fewer than 20 calibration samples are blank.}
\label{fig:classes}
\end{figure}

\emph{Fragile classes.} Fig.~\ref{fig:classes} shows that the required probability for trees decreases with estimated compositional complexity, whereas sidewalk and building shadow have low required probabilities across the observed entropy range. The contrast illustrates why a diagnosis based solely on entropy would miss some class-specific difficulties. Low reflectance alone also does not explain the pattern for building shadow, since the darkest pixels as a whole do not have unusually low required probabilities. Yellow curb has fewer than 20 calibration pixels in every group, highlighting the scarcity of evidence for its reliability.

\subsection{Diagnostic Validation Results}
\label{sec:valid}

Table~\ref{tab:validation} reports the three validation experiments introduced in Section~\ref{sec:valdesign}.

\begin{table*}[t]
\centering
\caption{Validation of the Diagnosis}
\label{tab:validation}
\scriptsize
\setlength{\tabcolsep}{2.5pt}
\begin{tabular}{llcccc}
\toprule
Test & Quantity & MUUFL Gulfport & Trento & Houston 2013 & Houston 2018 \\
\midrule
Global null model & True / permuted, \% (fraction) & 34 / 4 (0.00) & 28 / 3 (0.00) & 8 / 3 (0.14) & 20 / 2 (0.00) \\
Class-conditional null model & True / permuted, \% (fraction) & 34 / 17 (0.01) & 28 / 20 (0.13) & 8 / 5 (0.28) & 20 / 12 (0.04) \\
\midrule
Spatial degradation (2~m) & AUC entropy / disagreement & 0.59 (0.05) / 0.63 (0.03) & \multicolumn{2}{c}{not applicable$^\dagger$} & 0.42 (0.03) / 0.44 (0.04) \\
\midrule
Darkening, seen in training & Error rate, darkened / other (\%) & 8.7 (0.8) / 7.6 (0.3) & 1.3 (0.6) / 0.7 (0.1) & -- & 24.2 (1.5) / 15.1 (0.4) \\
 & AUC reflectance / disagreement & 0.38 (0.11) / 0.71 (0.06) & 0.81 (0.10) / 0.57 (0.06) & -- & 0.93 (0.02) / 0.50 (0.03) \\
Darkening, unseen in training & Error rate, darkened / other (\%) & 37.9 (1.2) / 7.6 (0.3) & 19.9 (6.3) / 0.9 (0.1) & -- & 50.7 (1.3) / 14.7 (0.4) \\
 & AUC reflectance / disagreement & 0.84 (0.04) / 0.82 (0.04) & 1.00 (0.00) / 0.92 (0.03) & -- & 0.92 (0.01) / 0.71 (0.01) \\
\bottomrule
\multicolumn{6}{l}{$^\dagger$Trento: no $2 \times 2$ block covers several labeled classes. Houston 2013: 2.5~m data and sparse polygons.}
\end{tabular}
\tabnote{RF on ABU+LID, 90\% target coverage. Null models: share of map errors whose entropy component is significant, with the true entropy and averaged over 20 permutations per split, and mean proportion of permutations that meet or exceed the observed value (27 splits on MUUFL Gulfport, 30 on Trento and Houston 2013, 10 on Houston 2018). Degradation and darkening: area under the ROC curve (AUC) of each component strength for separating multi-class or darkened pixels from the other doubtful pixels (0.5: chance), mean (standard deviation) over 10 splits (5 on Houston 2018).}
\end{table*}

\emph{Randomized descriptors.} Globally permuting entropy reduces the share of errors with a significant entropy component on every scene (from 34\% to 4\% on MUUFL Gulfport). Permuting within mapped classes also reduces this share, particularly on MUUFL Gulfport and Houston 2018, where the mean fractions of permutations reaching the observed value are 0.01 and 0.04. This supports a pixel-level association beyond mapped-class membership on these two scenes, conditional on the fixed classifier and flags. The evidence is weaker on Trento and Houston 2013.

\emph{Spatial degradation.} On MUUFL Gulfport, the abundance-entropy and ensemble-disagreement strengths discriminate multi-class from single-class doubtful pixels only modestly (AUC $0.59\pm0.05$ and $0.63\pm0.03$). On Houston 2018, both rank multi-class pixels below the others (0.42 and 0.44). Multi-class blocks are rare (4.5\% and 1.8\%, respectively), and the protocol is not applicable to the other two scenes. The implications of these results for physical interpretation are discussed in Section~\ref{sec:limits}.

\emph{Controlled darkening.} Without darkened training samples, error rates increase substantially in darkened regions, and both strengths distinguish darkened doubtful pixels. When darkening is represented in training, reflectance remains informative on Houston 2018 and Trento (AUC 0.93 and 0.81), where errors are still more frequent in darkened regions, while ensemble disagreement approaches chance. On MUUFL Gulfport, error rates are similar in both regions and the pattern reverses (reflectance 0.38, disagreement 0.71). With fixed endmembers, the reflectance descriptor responds through changes in the estimated abundances. The two training conditions help interpret the complementary information: ensemble disagreement can respond when the classifier has not encountered the perturbed observations, whereas reflectance may remain informative when radiometric variability is represented in training but classification difficulty persists. These complementary responses vary across scenes (Section~\ref{sec:limits}).

\emph{Reconstructed or observed reflectance.} The reflectance descriptor $\rho$ of \eqref{eq:rho} comes from the unmixing, and its direct counterpart that needs none is the mean of the observed spectrum over the bands. The two are almost perfectly associated on the labeled pixels, with Spearman correlations of 0.998 to 1.000 across the four scenes, and they assign the same significance to 86\% to 93\% of the doubtful pixels. Neither dominates under controlled darkening with the darkening represented in training: the reconstructed descriptor reaches an AUC of $0.814\pm0.096$ on Trento against $0.722\pm0.075$ for the observed one, the observed descriptor reaches $0.967\pm0.011$ on Houston 2018 against $0.929\pm0.015$, and the two are comparable on MUUFL Gulfport ($0.377$ and $0.370$). Each figure uses the splits of the corresponding darkening experiment of Table~\ref{tab:validation}, so the value for $\rho$ reproduces the one reported there. The reflectance component therefore does not depend on the unmixing and can be computed from the observed spectrum alone, which makes this part of the diagnosis available without an unmixing step. The contribution specific to the unmixing is the abundance entropy, which has no label-free observed counterpart and which the calibration also uses.

\subsection{Conditional Coverage for Mixed Pixels and Rare Classes}
\label{sec:cond}

\begin{figure*}[!t]
\centering
\includegraphics[width=0.96\textwidth]{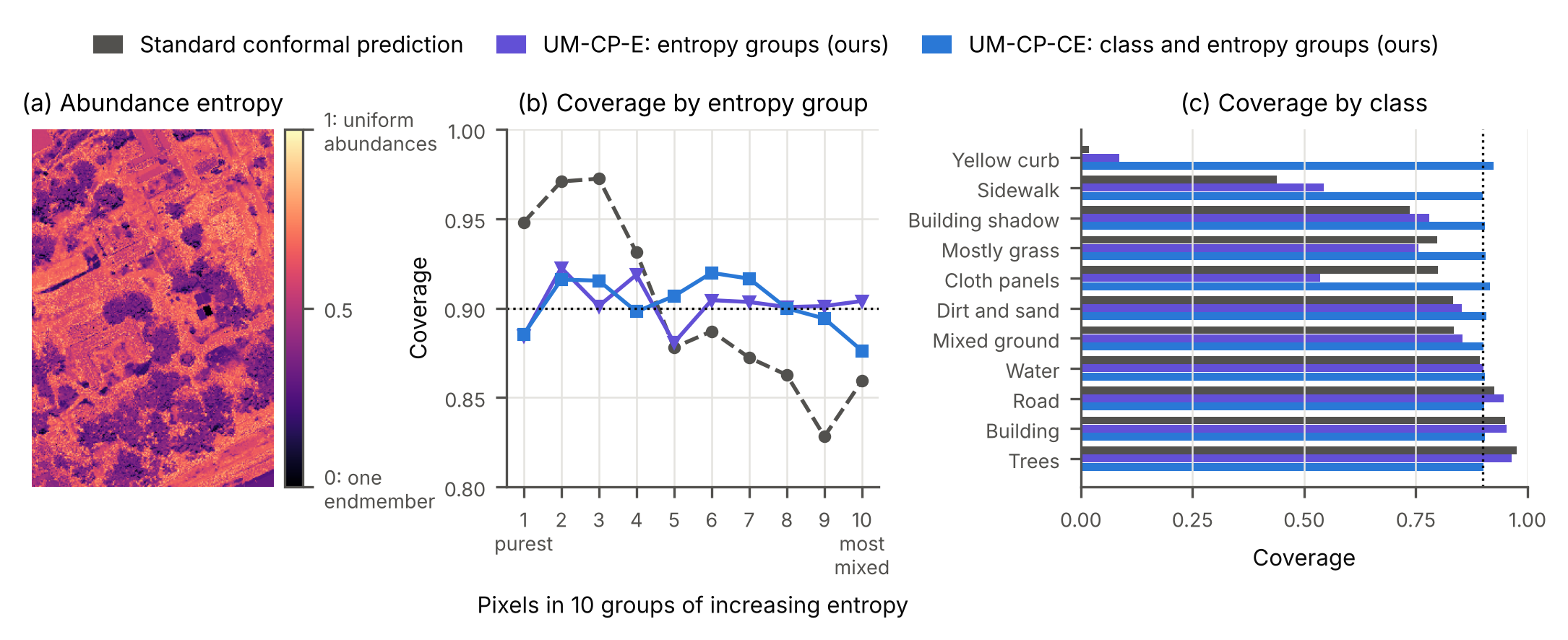}
\caption{Composition-aware calibration on MUUFL Gulfport (RF on ABU+LID, 90\% target coverage, means over 30 splits). (a) Abundance entropy. (b) Coverage in ten groups of increasing test-pixel entropy. (c) Coverage by class. Marginal calibration can under-cover high-entropy pixels and rare classes. \umm{} addresses entropy-related coverage heterogeneity, and \umcm{} additionally calibrates by class.}
\label{fig:intro}
\end{figure*}

Fig.~\ref{fig:intro} and Table~\ref{tab:conformal} compare calibration strategies on MUUFL Gulfport. Although marginal coverage is close to 0.90 for all predictors, standard conformal prediction over-covers low-entropy pixels and under-covers the highest-entropy pixels (0.83). Coverage also varies sharply across classes, from 0.98 for trees to 0.02 for yellow curb.

\begin{table*}[t]
\centering
\caption{Conformal Predictors on MUUFL Gulfport}
\label{tab:conformal}
\footnotesize
\setlength{\tabcolsep}{3pt}
\begin{tabular}{llcccccccc}
\toprule
Score & Calibration & Coverage & Mean size & Median size & Entropy gap & Worst group & Class gap & Worst class & Block gap \\
\midrule
LAC & Marginal & 0.901 & 0.955 & 0.954 & 0.043 & 0.828 & 0.183 & 0.018 & 0.066 \\
APS & Marginal & 0.901 & 1.313 & 1.312 & 0.017 & 0.867 & 0.047 & 0.626 & 0.025 \\
RAPS & Marginal & 0.899 & 1.269 & 1.270 & 0.017 & 0.868 & 0.050 & 0.582 & 0.025 \\
SACP & Marginal & 0.901 & 1.061 & 1.061 & 0.009 & 0.883 & 0.094 & 0.231 & 0.033 \\
LAC & Class & 0.902 & 1.150 & 1.051 & 0.037 & 0.822 & 0.022 & 0.856 & 0.052 \\
APS & Class & 0.901 & 1.434 & 1.340 & 0.015 & 0.873 & 0.022 & 0.850 & 0.023 \\
\midrule
LAC & \umm{} (ours) & 0.902 & 0.972 & 0.973 & 0.014 & 0.874 & 0.189 & 0.085 & 0.060 \\
LAC & \umcm{} (ours) & 0.903 & 1.179 & 1.083 & 0.015 & 0.872 & 0.023 & 0.854 & 0.047 \\
APS & \umcm{} (ours) & 0.903 & 1.459 & 1.365 & 0.009 & 0.886 & 0.022 & 0.851 & 0.020 \\
SACP & \umcm{} (ours) & 0.903 & 1.226 & 1.160 & 0.009 & 0.887 & 0.023 & 0.847 & 0.027 \\
\bottomrule
\end{tabular}
\tabnote{RF on ABU+LID, 90\% target coverage, means over 30 splits of per-split metrics. Gaps are mean absolute deviations from 0.90. Lower is better for sizes and gaps.}
\end{table*}

\emph{Coverage and efficiency.} \umm{} reduces the entropy gap from 0.043 to 0.014 with only a 1.8\% increase in mean set size, but does not protect rare classes. Class-wise calibration alone substantially improves rare-class coverage but leaves the entropy gap almost unchanged. The two results show that class membership and estimated compositional complexity describe complementary dimensions of coverage heterogeneity. \umcm{} addresses both, with a mean size of 1.18, smaller than that of marginal APS (1.31). SACP modifies the score using spatial context and attains a small entropy gap (0.009), but its mean per-split worst-class coverage is only 0.231. Combining it with \umcm{} preserves this gap while raising worst-class coverage to 0.847, illustrating the complementarity of spatial scores and composition-informed calibration.

\begin{table}[t]
\centering
\caption{Prediction Sets on the Four Scenes}
\label{tab:scenes}
\setlength{\tabcolsep}{2.4pt}
\footnotesize
\begin{tabular}{llcccccc}
\toprule
 & & \multicolumn{3}{c}{Random forest} & \multicolumn{3}{c}{CNN} \\
\cmidrule(lr){3-5}\cmidrule(lr){6-8}
Scene & Sets & Size & Ent. & Worst & Size & Ent. & Worst \\
\midrule
\multirow{3}{*}{MUUFL}
 & Standard & 0.955 & 0.043 & 0.018 & 0.932 & 0.041 & 0.000 \\
 & \umm{} & 0.972 & 0.014 & 0.085 & 0.945 & 0.013 & 0.011 \\
 & \umcm{} & 1.179 & 0.015 & 0.854 & 1.291 & 0.012 & 0.840 \\
\midrule
\multirow{3}{*}{Trento}
 & Standard & 0.902 & 0.033 & 0.132 & 0.903 & 0.034 & 0.498 \\
 & \umm{} & 0.904 & 0.013 & 0.178 & 0.903 & 0.014 & 0.534 \\
 & \umcm{} & 0.908 & 0.013 & 0.873 & 0.906 & 0.012 & 0.881 \\
\midrule
\multirow{3}{*}{Houston 2013}
 & Standard & 0.914 & 0.024 & 0.488 & 0.903 & 0.025 & 0.676 \\
 & \umm{} & 0.918 & 0.021 & 0.501 & 0.909 & 0.018 & 0.683 \\
 & \umcm{} & 0.927 & 0.024 & 0.839 & 0.909 & 0.020 & 0.847 \\
\midrule
\multirow{3}{*}{Houston 2018}
 & Standard & 1.148 & 0.025 & 0.018 & 0.974 & 0.023 & 0.000 \\
 & \umm{} & 1.167 & 0.010 & 0.008 & 0.984 & 0.011 & 0.004 \\
 & \umcm{}$^\dagger$ & 5.247 & 0.012 & 0.858 & 4.223 & 0.011 & 0.835 \\
\bottomrule
\multicolumn{8}{l}{$^\dagger$Three or four classes cannot be calibrated and enter every set.}
\end{tabular}
\tabnote{RF on ABU+LID and two-branch CNN, 90\% target coverage. Size: mean number of classes in the set. Ent.: entropy gap. Worst: coverage of the least covered class. Means over 30 splits for the RF on the first three scenes, and over 10 splits for the RF on Houston 2018 and for the CNN.}
\end{table}

\begin{figure*}[!t]
\centering
\includegraphics[width=\textwidth]{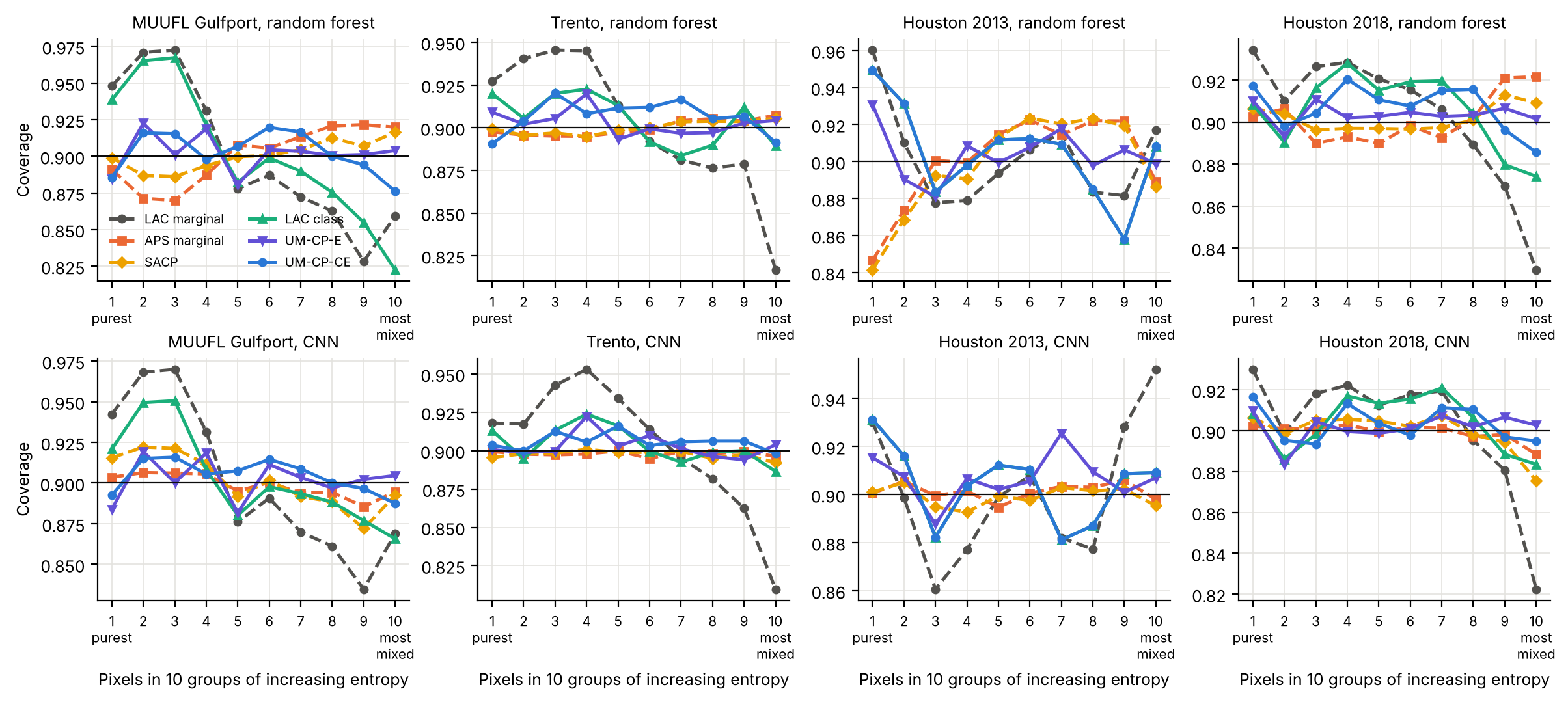}
\caption{Coverage in ten groups of test pixels of increasing abundance entropy on the four scenes at 90\% target coverage, for the RF on ABU+LID (top) and the two-branch CNN (bottom). LAC marginal denotes standard conformal prediction and LAC class the class-wise calibration alone. Means over 30 splits for the RF on the first three scenes and over 10 splits otherwise. The vertical scales differ between panels.}
\label{fig:scenes}
\end{figure*}

\emph{Generalization across scenes and classifiers.} Table~\ref{tab:scenes} and Fig.~\ref{fig:scenes} show that \umm{} improves coverage balance for both RF and CNN, with parameters fixed from MUUFL Gulfport. The entropy gap decreases by a factor of two to three on three scenes at a set-size cost of at most 2\%. All eight within-scene 95\% paired-difference intervals exclude zero (Table~\ref{S-tab:paired} of the Supplement), although the improvement on Houston 2013 is small (0.003--0.007), consistent with its flat difficulty curve. Higher classification accuracy does not prevent class-specific under-coverage: the CNN's standard sets have a mean per-split worst-class coverage of zero on MUUFL Gulfport and Houston 2018.

\begin{figure}[t]
\centering
\includegraphics[width=\columnwidth]{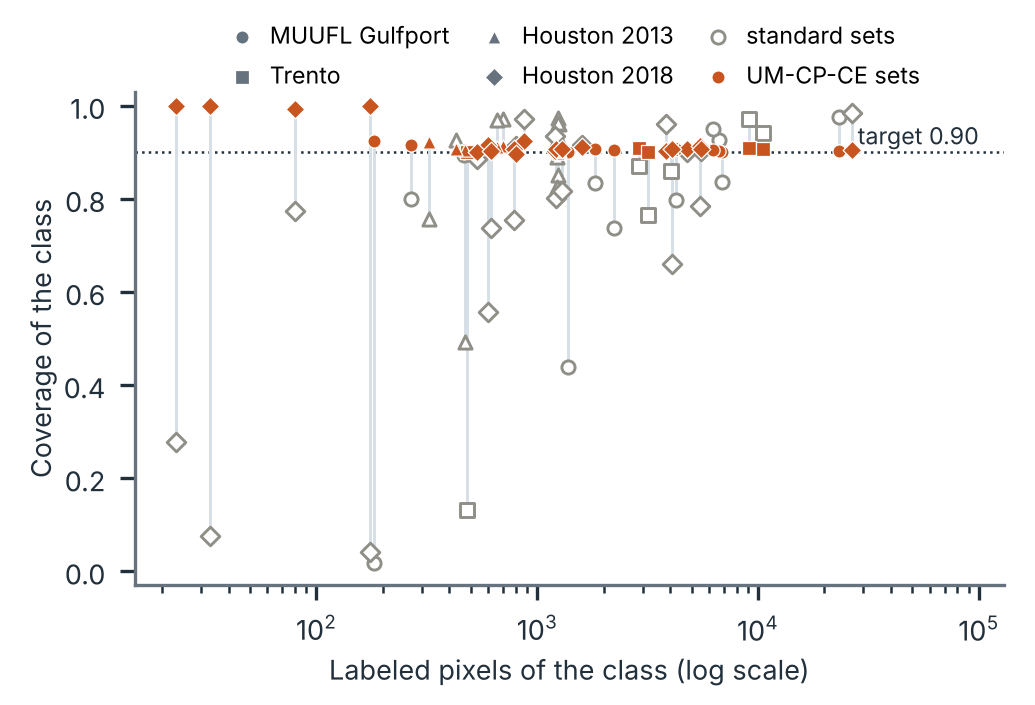}
\caption{Coverage of each class against its number of labeled pixels (RF on ABU+LID, 90\% target coverage, means over the splits, labeled subset on Houston 2018). Open gray markers: standard sets. Orange markers: \umcm{} sets. On Houston 2018, four classes with too few calibration pixels enter every \umcm{} set and are covered trivially.}
\label{fig:rare}
\end{figure}

\emph{Underrepresented classes.} Fig.~\ref{fig:rare} shows the coverage of each class against its number of labeled pixels. Standard sets cover the classes with the fewest labeled pixels least, with several classes of fewer than 500 labeled pixels covered at less than 15\%. \umcm{} brings the calibratable classes close to the 90\% target, whatever their size.

\emph{Cost of class protection.} With \umcm{}, the mean coverage of each calibratable class is 0.87--0.95 across the four scenes, while the mean per-split minimum is 0.84--0.88. The cost in set size is moderate on MUUFL Gulfport and negligible on Trento and Houston 2013. It becomes prohibitive on the Houston 2018 subset, where several classes enter every set. Using all available labels yields a mean size of 1.25 and worst-class coverage of 0.84 with the random forest, and 0.98 and 0.83 with the convolutional network (Section~\ref{S-sec:fullh18} of the Supplement).

\emph{Fallback for classes that cannot be calibrated.} Table~\ref{tab:fallback} evaluates the rule of Section~\ref{sec:fallback}. It engages only where it is needed. On Trento no class falls below $n_{\mathrm{cls}}$, so the results are unchanged, and on Houston 2013 the effect is marginal. The gain appears on MUUFL Gulfport. No class enters every set on any of the 30 splits, against three splits for \umcm{}, and the mean set size falls from 1.179 to 1.059, so every split now yields a usable map. The pooled classes are covered jointly instead of separately, and the worst-class coverage settles at 0.681, between the 0.854 of \umcm{} and the 0.018 of standard calibration. On the Houston 2018 subset the rule brings the sets from 5.25 to 4.25 classes, and $n_{\mathrm{cls}}=10/\alpha$ removes the degenerate thresholds entirely, with sets of 1.42 classes and a worst-class coverage of 0.07. Pooling redistributes the calibration labels that exist. On this subset there are too few of them to obtain compact sets and class protection at once, as the full-label experiment confirms.

\emph{Effect on the diagnosis map.} On MUUFL Gulfport, moving from standard to class--entropy calibration increases the share of flagged pixels from 5.4\% to 27.6\%, and the errors contained from 35\% to 78\%. The worst-class silent-error rate (misclassification with the mapped class as the sole candidate, among classes with at least 20 test pixels per split) falls from 36.0\% to 6.2\%. On Houston 2018, entropy-only calibration reduces silent errors in the most mixed tenth from 12.8\% to 4.7\%. The gain is not universal: on Trento, standard sets capture more errors (92\% versus 82\%) at a similar budget, and entropy-only calibration worsens silent errors on MUUFL Gulfport. The benefit of the proposed calibrations is the group-conditional coverage guarantee under the stated sampling assumptions, rather than uniformly improved error detection (Table~\ref{S-tab:benefit} of the Supplement).

\subsection{Comparison With Other Uncertainty Indicators}
\label{sec:compare}

Table~\ref{tab:compare} compares the diagnosis with maximum class probability (MSP), class-probability entropy, total and epistemic uncertainty of the auxiliary ensemble, local accuracy from the 25 nearest calibration pixels \citep{comber2012spatial}, and an error model. The latter is a logistic regression fitted on calibration errors with MSP, probability entropy, $u$, $m$, and $\rho$ as inputs (default $\ell_2$ regularization, no class weighting or standardization). Each indicator flags the same number of test pixels as the diagnosis.

\begin{table*}[t]
\centering
\caption{Comparison With Other Uncertainty Indicators at Equal Budget}
\label{tab:compare}
\footnotesize
\setlength{\tabcolsep}{4pt}
\begin{tabular}{lcccccccc}
\toprule
 & \multicolumn{2}{c}{MUUFL Gulfport} & \multicolumn{2}{c}{Trento} & \multicolumn{2}{c}{Houston 2013} & \multicolumn{2}{c}{Houston 2018} \\
\cmidrule(lr){2-3}\cmidrule(lr){4-5}\cmidrule(lr){6-7}\cmidrule(lr){8-9}
Indicator & Errors & Silent & Errors & Silent & Errors & Silent & Errors & Silent \\
\midrule
Diagnosis (ours) & 76 & \textbf{6.7} & 82 & 0.8 & 68 & \textbf{4.4} & 56 & 52.7 \\
Maximum probability (MSP) & 83 & 9.1 & \textbf{91} & \textbf{0.3} & \textbf{69} & 4.5 & 63 & 37.6 \\
Probability entropy & 76 & 9.5 & 90 & \textbf{0.3} & 49 & 6.8 & 56 & \textbf{33.9} \\
Ensemble, total uncertainty & 67 & 12.1 & 68 & 1.1 & 26 & 9.9 & 46 & 37.9 \\
Ensemble, epistemic part $u$ & 64 & 12.6 & 58 & 1.5 & 29 & 10.8 & 46 & 46.4 \\
Local accuracy ($k$-NN) & 60 & 46.9 & 86 & 0.7 & 51 & 8.1 & 46 & 74.3 \\
Learned error model & \textbf{85} & 8.5 & \textbf{91} & \textbf{0.3} & 66 & 4.9 & \textbf{65} & 34.7 \\
\bottomrule
\end{tabular}
\tabnote{RF on ABU+LID, 90\% target coverage, first 20 splits (17 on MUUFL Gulfport, excluding three splits in which a rare class enters every prediction set, 10 on Houston 2018). Errors: share of map errors among the flagged pixels. Silent: share of the test pixels of a class that are misclassified and not flagged, maximized over classes with at least 20 test pixels and averaged over splits. In percent.}
\end{table*}

At this budget, the diagnosis has the lowest worst-class silent-error rate on MUUFL Gulfport and Houston 2013. On Trento, this rate is below 1\%, as for the best alternatives. It captures more errors than the ensemble-based indicators on all four scenes and matches MSP on Houston 2013. MSP and the learned error model capture more errors on the three other scenes (7--9 percentage points for the best alternative), and on Houston 2018, where only entropy-based calibration is applicable, the silent-error advantage is not observed. These results show that the diagnosis remains competitive for error detection while providing information that error-ranking scores do not provide: the number of flagged pixels follows from the calibrated sets at a specified target coverage rather than a preselected fraction, its prediction sets have a group-conditional guarantee under the sampling assumptions, and its descriptors provide complementary diagnostic information.

\begin{table}[t]
\centering
\caption{Fallback for Classes That Cannot Be Calibrated}
\label{tab:fallback}
\small
\begin{tabular}{llcccc}
\toprule
Scene & Calib. & Size & Worst & Ent. & Always \\
\midrule
\multirow{3}{*}{MUUFL}
 & \umcm{}        & 1.179 & 0.854 & 0.0146 & 0.10 \\
 & $5/\alpha$     & 1.059 & 0.681 & 0.0145 & \textbf{0.00} \\
 & $10/\alpha$    & 1.053 & 0.611 & 0.0145 & \textbf{0.00} \\
\midrule
\multirow{2}{*}{Trento}
 & \umcm{}        & 0.908 & 0.873 & 0.0134 & 0.00 \\
 & $5/\alpha$     & 0.908 & 0.873 & 0.0134 & 0.00 \\
\midrule
\multirow{3}{*}{H. 2013}
 & \umcm{}        & 0.927 & 0.839 & 0.0239 & 0.00 \\
 & $5/\alpha$     & 0.921 & 0.817 & 0.0233 & 0.00 \\
 & $10/\alpha$    & 0.919 & 0.674 & 0.0216 & 0.00 \\
\midrule
\multirow{3}{*}{H. 2018}
 & \umcm{}        & 5.247 & 0.858 & 0.0121 & 3.90 \\
 & $5/\alpha$     & 4.249 & 0.665 & 0.0124 & 2.70 \\
 & $10/\alpha$    & 1.421 & 0.072 & 0.0130 & \textbf{0.00} \\
\bottomrule
\end{tabular}
\tabnote{RF on ABU+LID, 90\% target coverage, means over 30 splits and over 10 splits on Houston 2018 (H.). Calib.: \umcm{}, or the fallback of Section~\ref{sec:fallback} with the stated $n_{\mathrm{cls}}$. Size: mean number of classes in the prediction set. Worst: coverage of the least covered class. Ent.: entropy coverage gap. Always: mean number of classes that enter every prediction set. The default cutoff for the optional pooling strategy is $n_{\mathrm{cls}}=5/\alpha$. On Trento no class falls below this value and the rule is inactive.}

\end{table}

\subsection{Role of Spectral Unmixing}
\label{sec:controls}

\begin{figure*}[!t]
\centering
\includegraphics[width=0.94\textwidth]{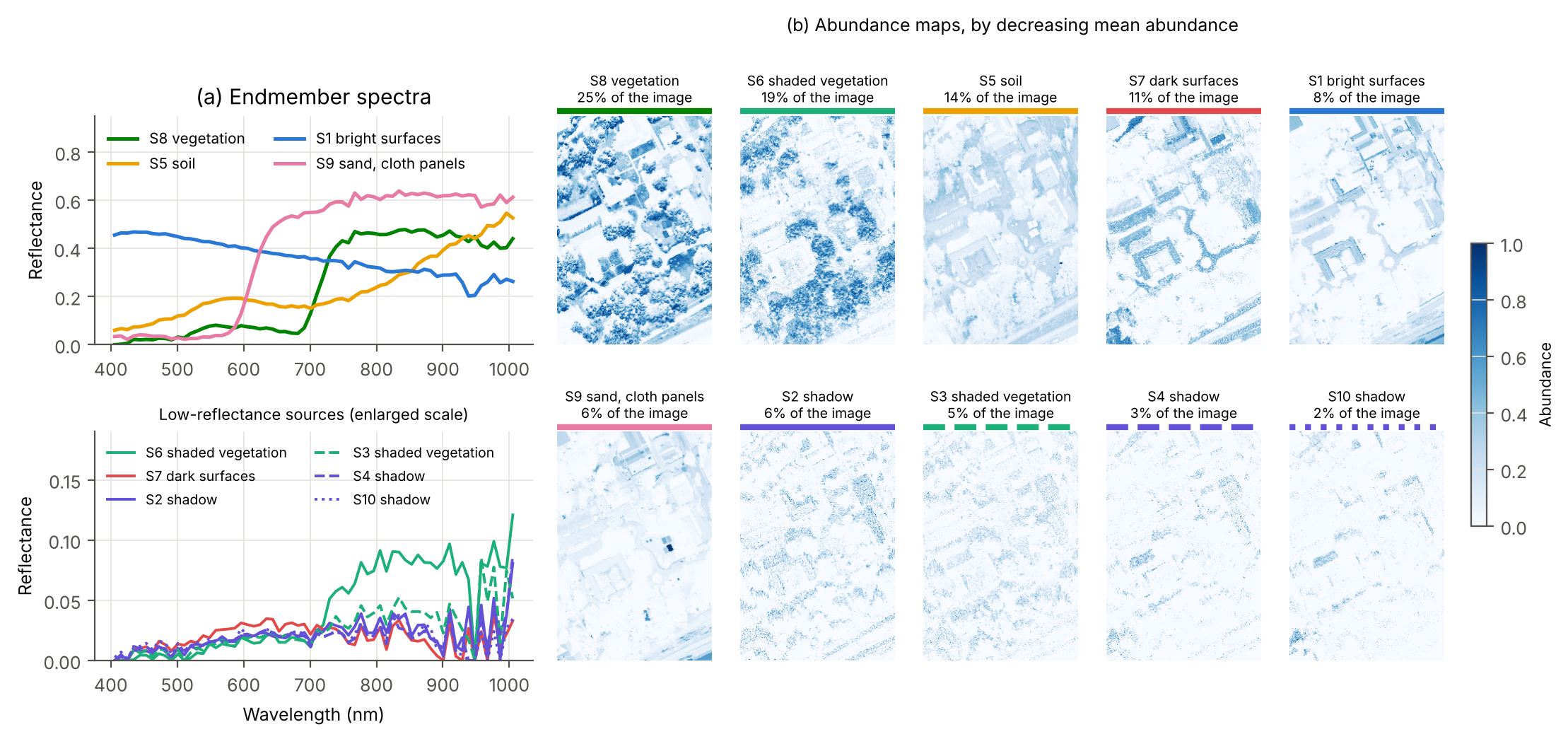}
\caption{Unmixing of MUUFL Gulfport with ten endmembers. (a) Spectra of the four bright endmembers (top) and of the six dark ones on an enlarged scale (bottom). (b) Abundance maps, sorted by decreasing mean abundance. The bar above each map matches the color and line style of the corresponding spectrum. Names summarize each spectrum and the reference classes of the pixels where its abundance exceeds 0.5.}
\label{fig:unmixing}
\end{figure*}

\emph{Interpretable description of the scene.} The ten endmembers of MUUFL Gulfport (Fig.~\ref{fig:unmixing}) describe spectral patterns associated with vegetation, soil, bright surfaces, shaded vegetation, and dark surfaces. Abundance entropy is low in homogeneous roofs and tree crowns and high at object interfaces and in shaded areas (Fig.~\ref{fig:intro}a).

\emph{Compact features.} Abundance-derived features are substantially fewer than spectral features (26 versus 100--288). Combined with LiDAR, they are more accurate than spectra with the RF on all four scenes, but not with the SVM, which favors spectra on both Houston scenes. The CNN remains the most accurate classifier (Table~\ref{S-tab:accuracy} of the Supplement). They also reduce mean prediction-set size on MUUFL Gulfport from 1.37 to 1.18 under \umcm{}.

\emph{Relevance of entropy.} Calibration groups balance coverage along their grouping descriptor, so this alone does not establish its diagnostic relevance. Error rates increase with entropy on three scenes (from 2.9\% to 10.9\% between the extreme entropy quarters on MUUFL Gulfport), but show no clear trend on Houston 2013. Table~\ref{tab:controls} compares alternative label-free grouping descriptors: random groups have no effect, confidence increases set size with little gap reduction, and the largest abundance is the closest single-descriptor alternative to entropy. These comparisons characterize how well each descriptor addresses entropy-associated coverage heterogeneity.

\begin{table}[t]
\centering
\caption{Calibration Within Groups of Label-Free Descriptors on MUUFL Gulfport}
\label{tab:controls}
\setlength{\tabcolsep}{4pt}
\footnotesize
\begin{tabular}{lcc}
\toprule
Descriptor used to form the groups & Size & Entropy gap \\
\midrule
None (standard) & 0.955 & 0.043 \\
Random & 0.956 & 0.043 \\
Classifier confidence & 1.130 & 0.042 \\
LiDAR height & 0.988 & 0.034 \\
Brightness of the spectrum & 0.975 & 0.051 \\
Reconstruction error & 0.961 & 0.039 \\
Largest abundance & 0.967 & 0.021 \\
Abundance entropy & 0.973 & 0.014 \\
Entropy $\times$ brightness & 0.985 & 0.012 \\
\bottomrule
\end{tabular}
\tabnote{RF on ABU+LID, 90\% target coverage, eight groups per descriptor, 20 splits.}
\end{table}

\emph{Mixing or shadow.} On MUUFL Gulfport, the rank correlation between entropy and brightness is only $-0.06$, and high-entropy pixels are under-covered in both bright and dark regions. Synthetic mixtures provide the one reference condition in which the true composition is known. Mixing one to three classes of real pure pixels with Dirichlet fractions raises the median abundance entropy monotonically with the entropy of the true fractions, from 0.54 for pure pixels to 0.63 for three-class mixtures on MUUFL Gulfport, from 0.55 to 0.66 on Trento and from 0.41 to 0.45 on Houston 2013, with rank correlations of 0.29, 0.44 and 0.23 between true and estimated entropy. Uniformly darkening the same pure pixels does not raise it, the median staying between 0.50 and 0.56 on MUUFL Gulfport and decreasing on the two other scenes. The effect is monotone but modest, as the rank correlations and the 0.41 to 0.45 increase on Houston 2013 show, which is expected when a single land-cover class already spans several endmembers. Entropy therefore does not reduce to brightness, and it tracks the known composition in this controlled setting. The Supplement details the protocol (Section~\ref{S-app:more}). Entropy is thus best interpreted as an indicator of estimated compositional complexity, not a direct measurement of sub-pixel mixing.

\emph{Sensitivity to unmixing.} Different VCA initializations yield similar improvements in entropy coverage but less consistent pixel rankings. On MUUFL Gulfport, pairs of solutions share only 18--50\% of their highest-entropy decile. Averaging entropy maps across solutions improves their agreement (Supplement). Varying the number of endmembers between 6 and 20 on MUUFL Gulfport leaves the aggregate detection rates relatively stable: 17--21\% of test pixels are flagged, containing 67--76\% of the errors (ten splits, excluding unstable class-calibration cases). Neither result establishes agreement of the individual flags or diagnostic categories.

\subsection{Spatially Disjoint Calibration}
\label{sec:spatial}
All previous results concern test pixels drawn at random among the labeled pixels, as are the calibration pixels. Table~\ref{tab:spatial} reports the results under spatially disjoint sampling.

\begin{table}[t]
\centering
\caption{Effect of the Sampling Scheme}
\label{tab:spatial}
\setlength{\tabcolsep}{2.2pt}
\footnotesize
\begin{tabular}{llccc}
\toprule
Scene & Sampling & OA & Coverage & Entropy gap \\
\midrule
MUUFL & Random & 92.4 & 0.895--0.909 & 0.043 $\rightarrow$ 0.014 \\
 & Disjoint training & 87.3 & 0.894--0.909 & 0.036 $\rightarrow$ 0.015 \\
 & All disjoint & 87.2 & 0.859--0.940 & 0.044 $\rightarrow$ 0.032 \\
\midrule
Trento & Random & 99.4 & 0.892--0.917 & 0.033 $\rightarrow$ 0.013 \\
 & Disjoint training & 97.9 & 0.894--0.912 & 0.047 $\rightarrow$ 0.014 \\
 & All disjoint & 97.8 & 0.784--0.973 & 0.063 $\rightarrow$ 0.048 \\
\midrule
Houston 13 & Random & 96.6 & 0.893--0.923 & 0.024 $\rightarrow$ 0.021 \\
 & Disjoint training & 83.7 & 0.887--1.000 & 0.057 $\rightarrow$ 0.034 \\
 & All disjoint & 83.3 & 0.789--1.000 & 0.069 $\rightarrow$ 0.074 \\
\midrule
Houston 18 & Random & 85.6 & 0.897--0.911 & 0.025 $\rightarrow$ 0.010 \\
 & Disjoint training & 80.6 & 0.895--0.913 & 0.027 $\rightarrow$ 0.011 \\
 & All disjoint & 80.7 & 0.888--0.919 & 0.028 $\rightarrow$ 0.017 \\
\bottomrule
\end{tabular}
\tabnote{RF on ABU+LID, 90\% target coverage, 30 splits (10 on Houston 2018). OA: overall accuracy. Coverage: range over the splits for standard sets. Entropy gap: standard sets $\rightarrow$ \umm{}.}
\end{table}

With disjoint training blocks, accuracy decreases but calibration and test pixels still share a sampling pool, so that \umm{} continues to reduce the entropy gap. Separating calibration and test blocks removes the sampling basis of the guarantee and can produce large coverage deviations (0.78--0.97 on Trento). The entropy-group benefit then weakens or disappears, particularly on Houston 2013. Spatially separated training changes classifier accuracy and prediction-set efficiency without necessarily changing the validity of calibration. Separating calibration from evaluation is more consequential: the calibration scores may no longer represent the distribution of scores in the test area. These two effects should be distinguished when designing an uncertainty assessment. These results delimit the intended use of the diagnosis map: calibration labels drawn within the mapped area, as in established accuracy-assessment practice \citep{olofsson2014good}.

\section{Discussion}
\label{sec:discussion}

\subsection{Practical Use of the Diagnosis Map}
\label{sec:use}
\begin{table}[t]
\centering
\caption{Reading Guide for the Diagnosis Map}
\label{tab:guide}
\footnotesize
\setlength{\tabcolsep}{3pt}
\begin{tabular}{@{}>{\raggedright\arraybackslash}p{0.2\columnwidth}>{\raggedright\arraybackslash}p{0.36\columnwidth}>{\raggedright\arraybackslash}p{0.37\columnwidth}@{}}
\toprule
Category & Meaning & Possible action \\
\midrule
Reliable & The mapped class is the only candidate. & Lower validation priority, without a guarantee of correctness. \\
\addlinespace
Doubtful: mixture & A lower quantile of true-class probabilities is associated with the estimated compositional complexity. & Inspect object interfaces, finer spatial data, or abundance maps. \\
\addlinespace
Doubtful: reflectance & A lower quantile of true-class probabilities is associated with brightness. & Training samples in this range, verification of shadows and of the radiometric correction. \\
\addlinespace
Doubtful: disagreement & The ensemble-disagreement component meets the diagnostic rule, whereas the physical components do not. & Training samples similar to this pixel, check for land covers poorly represented in the training set. \\
\addlinespace
Doubtful: undetermined & None of the three descriptors meets the diagnostic rule. & Investigate candidate classes, features, and reference labels. \\
\addlinespace
All pixels doubtful & A possible explanation is an uninformative threshold for one class. & More calibration labels for this class, or merging it with another class. \\
\bottomrule
\end{tabular}
\end{table}

\emph{Use of the diagnosis map.} Rather than providing only an error-risk ranking, the framework provides candidate classes, group-conditional coverage under the specified sampling design, and descriptor-based indications of classification difficulty. These outputs support different decisions: prediction sets identify alternative classes, while diagnostic categories help select appropriate checks (Table~\ref{tab:guide}). Concentrations of mixture flags near object interfaces may motivate inspection of finer-resolution imagery or abundance maps, whereas reflectance-related flags may motivate a review of radiometric preprocessing or targeted training samples. The categories guide investigation rather than establish the causes of individual errors. At a fixed review budget, error-ranking scores such as MSP or a learned error model capture more errors on three of the four scenes, with gains of 7--9 percentage points for the best alternative. The two approaches are complementary, since the descriptor-based categories could in principle also be computed for pixels flagged by such scores.

\emph{Calibration design.} Reference labels should represent the mapped area under an appropriate probability sampling design. Nine calibration samples per group at 90\% coverage are a mathematical minimum for a finite threshold, not a recommendation for stable calibration. Class-stratified sampling can improve label availability for rare classes, whereas entropy-only calibration remains an option when class-wise thresholds are uninformative, without providing separate guarantees for each class. Difficulty curves help determine whether a descriptor is informative in the observed scene before interpreting its diagnosis map. A nearly flat entropy curve, as on Houston 2013, offers little support for a composition-related interpretation.

\emph{Choice of target coverage.} Increasing target coverage expands prediction sets: some empty sets become mapped-class singletons, whereas other sets acquire additional candidates. On highly accurate maps, a low target coverage can flag many correctly classified pixels, as observed on Trento. Higher coverage also requires more calibration samples per group (19 at 95\% versus 9 at 90\%). The Supplement examines these trade-offs (Table~\ref{S-tab:benefit95}).

\subsection{Sensitivity to the Unmixing Solution}
\label{sec:stability}
The sensitivity results (Section~\ref{sec:controls}) show that the choice of unmixing solution affects the ranking of individual pixels more than aggregate coverage balance. Averaging entropy maps across solutions improves agreement and preserves the sampling guarantee provided the average is computed independently of calibration--test allocation. For targeted field validation, reproducibility of pixel-level indications is therefore a separate objective from aggregate calibration performance.

\subsection{Limitations}
\label{sec:limits}
\emph{Scope of the guarantee.} The guarantees apply to the labeled population under random calibration--test allocation, not to individual pixels or automatically to the complete map. Equation~\eqref{eq:silentbound} bounds the joint probability of error and absence of a warning, not the conditional error rate among reliable pixels. Spatially disjoint regions may violate the sampling assumptions, and conformal methods for distribution shift \citep{tibshirani2019conformal,barber2023conformal} offer possible extensions under their own assumptions.

\emph{Physical interpretation.} Without reference abundances, validation relies on indirect reference conditions. Spatial degradation tests the association with semantic multi-class composition at one scale, with inconsistent results across two scenes, and semantic classes need not correspond to individual materials. Controlled darkening tests the response to synthetic radiometric changes, and the AUC measures discrimination of the known perturbation among doubtful pixels, not attribution of individual errors. Brightness $\rho$ alone does not distinguish shadows from dark materials, and it carries diagnostic information comparable to that of the observed band mean (Section~\ref{sec:valid}), so this component of the diagnosis rests on brightness rather than on the unmixing. LiDAR geometry and unmixing models accounting for spectral variability \citep{drumetz2016blind} could help distinguish these conditions.

\emph{Diagnostic design.} Difficulty curves summarize true-class score distributions rather than direct error rates. Comparing these curves with error rates on held-out test pixels would clarify their interpretation. The descriptive bootstrap rule, window width, and descriptor priority may influence the assigned categories, and the undetermined category indicates only that none of the three descriptors satisfies the rule. Alternative auxiliary ensembles could also be investigated.

\emph{Rare classes and generalization.} The experiments cover four airborne hyperspectral--LiDAR scenes at 1--2.5~m resolution, with parameters selected on one scene. Coarser spaceborne observations, transformer-based models \citep{hong2021more,roy2023multimodal} and state-space models \citep{li2024mambahsi} remain to be evaluated. Classifier accuracies depend on the sampling protocol and are not directly comparable with published values.

\section{Conclusion}
\label{sec:conclusion}

We proposed a framework that uses spectral unmixing to complement hyperspectral land-cover maps with calibrated prediction sets and descriptor-based diagnosis maps. Abundance entropy informs calibration, while entropy, brightness, and ensemble disagreement provide complementary descriptions of classification difficulty. Under the specified random sampling design, the calibration guarantees coverage within predefined groups and bounds the joint probability of classification error and absence of a warning.

Experiments on four hyperspectral--LiDAR scenes show that entropy-based calibration improves coverage balance with limited increases in prediction-set size. Class--entropy calibration further improves coverage of rare classes when sufficient calibration labels are available. The diagnosis maps concentrate a substantial proportion of classification errors within a minority of evaluated pixels, remain competitive with established uncertainty indicators at an equal review budget, and additionally indicate which aspects of each flagged pixel warrant further investigation. The randomized-descriptor and radiometric experiments also illustrate the complementary information provided by the physical descriptors and the statistical one.

By combining candidate classes with indications of classification difficulty, the framework provides a practical basis for prioritizing map review and targeted reference-data collection. Future work will investigate spatial transfer, validation using reference abundances, and the stability of pixel-level diagnosis.

\section*{Acknowledgment}
The authors thank the Hyperspectral Image Analysis Laboratory and the National Center for Airborne Laser Mapping (NCALM) at the University of Houston for providing the Houston 2013 and Houston 2018 data sets, and the Image Analysis and Data Fusion Technical Committee of the IEEE Geoscience and Remote Sensing Society for organizing the 2013 and 2018 Data Fusion Contests. They also thank P. Gader, A. Zare and their colleagues for the MUUFL Gulfport data set, and L. Bruzzone of the University of Trento for the Trento data set.

\section*{Data and Code Availability}
The four scenes are publicly available. MUUFL Gulfport is available at \url{https://github.com/GatorSense/MUUFLGulfport}, Trento at \url{https://github.com/tyust-dayu/Trento}, and Houston 2013 and Houston 2018 are distributed by the Hyperspectral Image Analysis Laboratory and NCALM at the University of Houston for the 2013 and 2018 IEEE GRSS Data Fusion Contests. The 2013 scene is presented at \url{https://machinelearning.ee.uh.edu/2013-ieee-grss-data-fusion-contest} and the 2018 scene is archived at \url{https://doi.org/10.21227/jnh9-nz89}. The copies used in this work were obtained from the third-party mirror \url{https://github.com/songyz2019/rs-fusion-datasets-dist}. The Python package that implements the framework provides one command per experiment, together with scripts that regenerate every table and figure from the saved results. The random splits are generated from seeds 0 to 29, the check of the parameter selection on MUUFL Gulfport from seeds 200 to 229, and the Houston 2018 subset from seed 0. The package, with pinned dependencies and the saved results, will be made publicly available at \url{https://github.com/LINAJARB/landcover-uncertainty-diagnosis} upon publication and archived with a DOI.
\section*{Declaration of generative AI and AI-assisted technologies in the writing process}
During the preparation of this manuscript, the authors used ChatGPT (OpenAI) and Claude (Anthropic) for language editing to improve clarity and readability. The authors subsequently reviewed and edited the manuscript as needed and take full responsibility for the content of the published article.
\enlargethispage{3\baselineskip}
\section*{Declaration of competing interest}
The authors declare that they have no known competing financial interests or
personal relationships that could have appeared to influence the work reported
in this paper.
\section*{CRediT authorship contribution statement}
\textbf{Lina Jarboui}: Conceptualization, Methodology, Software,
Formal analysis, Investigation, Visualization, Validation, 
Writing -- original draft, Writing -- review \& editing.
\textbf{Daniele Picone}: Methodology, Formal analysis, Investigation, Visualization, Validation,
Writing -- review \& editing.
\bibliographystyle{elsarticle-harv}
\bibliography{refs}

@article{gomezchova2015multimodal,
  author  = {G{\'o}mez-Chova, Luis and Tuia, Devis and Moser, Gabriele and Camps-Valls, Gustau},
  title   = {Multimodal Classification of Remote Sensing Images: A Review and Future Directions},
  journal = {Proceedings of the IEEE}, volume = {103}, number = {9}, pages = {1560--1584}, year = {2015},
  doi     = {10.1109/JPROC.2015.2449668}}

@article{kuras2021hyperspectral,
  author  = {Kuras, Agnieszka and Brell, Maximilian and Rizzi, Jonathan and Burud, Ingunn},
  title   = {Hyperspectral and Lidar Data Applied to the Urban Land Cover Machine Learning and Neural-Network-Based Classification: A Review},
  journal = {Remote Sensing}, volume = {13}, number = {17}, pages = {3393}, year = {2021},
  doi     = {10.3390/rs13173393}}

@article{rehman2025deep,
  author  = {Rehman, Muhammad Zia Ur and Islam, Syed Mohammed Shamsul and Blake, David and Ulhaq, Anwaar and Janjua, Naeem},
  title   = {Deep Learning for Land Use Classification: A Systematic Review of {HS-LiDAR} Imagery},
  journal = {Artificial Intelligence Review}, volume = {58}, number = {9}, year = {2025},
  doi     = {10.1007/s10462-025-11265-z},
  note = {Article 272}
}

@article{dalponte2008fusion,
  author  = {Dalponte, Michele and Bruzzone, Lorenzo and Gianelle, Damiano},
  title   = {Fusion of Hyperspectral and {LIDAR} Remote Sensing Data for Classification of Complex Forest Areas},
  journal = {IEEE Transactions on Geoscience and Remote Sensing}, volume = {46}, number = {5}, pages = {1416--1427}, year = {2008},
  doi     = {10.1109/TGRS.2008.916480}
}

@article{debes2014hyperspectral,
  author  = {Debes, Christian and Merentitis, Andreas and Heremans, Roel and Hahn, J{\"u}rgen and Frangiadakis, Nikolaos and van Kasteren, Tim and Liao, Wenzhi and Bellens, Rik and Pi{\v{z}}urica, Aleksandra and Gautama, Sidharta and Philips, Wilfried and Prasad, Saurabh and Du, Qian and Pacifici, Fabio},
  title   = {Hyperspectral and {LiDAR} Data Fusion: Outcome of the 2013 {GRSS} Data Fusion Contest},
  journal = {IEEE Journal of Selected Topics in Applied Earth Observations and Remote Sensing}, volume = {7}, number = {6}, pages = {2405--2418}, year = {2014},
  doi     = {10.1109/JSTARS.2014.2305441}
}

@article{liao2015generalized,
  author  = {Liao, Wenzhi and Pi{\v{z}}urica, Aleksandra and Bellens, Rik and Gautama, Sidharta and Philips, Wilfried},
  title   = {Generalized Graph-Based Fusion of Hyperspectral and {LiDAR} Data Using Morphological Features},
  journal = {IEEE Geoscience and Remote Sensing Letters}, volume = {12}, number = {3}, pages = {552--556}, year = {2015},
  doi     = {10.1109/LGRS.2014.2350263}
}

@article{khodadadzadeh2015fusion,
  author  = {Khodadadzadeh, Mahdi and Li, Jun and Prasad, Saurabh and Plaza, Antonio},
  title   = {Fusion of Hyperspectral and {LiDAR} Remote Sensing Data Using Multiple Feature Learning},
  journal = {IEEE Journal of Selected Topics in Applied Earth Observations and Remote Sensing}, volume = {8}, number = {6}, pages = {2971--2983}, year = {2015},
  doi     = {10.1109/JSTARS.2015.2432037}
}

@article{rasti2017fusion,
  author  = {Rasti, Behnood and Ghamisi, Pedram and Plaza, Javier and Plaza, Antonio},
  title   = {Fusion of Hyperspectral and {LiDAR} Data Using Sparse and Low-Rank Component Analysis},
  journal = {IEEE Transactions on Geoscience and Remote Sensing}, volume = {55}, number = {11}, pages = {6354--6365}, year = {2017},
  doi     = {10.1109/TGRS.2017.2726901}
}

@article{ghamisi2017hyperspectral,
  author  = {Ghamisi, Pedram and H{\"o}fle, Bernhard and Zhu, Xiao Xiang},
  title   = {Hyperspectral and {LiDAR} Data Fusion Using Extinction Profiles and Deep Convolutional Neural Network},
  journal = {IEEE Journal of Selected Topics in Applied Earth Observations and Remote Sensing}, volume = {10}, number = {6}, pages = {3011--3024}, year = {2017},
  doi     = {10.1109/JSTARS.2016.2634863}
}

@article{hang2020classification,
  author  = {Hang, Renlong and Li, Zhu and Ghamisi, Pedram and Hong, Danfeng and Xia, Guiyu and Liu, Qingshan},
  title   = {Classification of Hyperspectral and {LiDAR} Data Using Coupled {CNNs}},
  journal = {IEEE Transactions on Geoscience and Remote Sensing}, volume = {58}, number = {7}, pages = {4939--4950}, year = {2020},
  doi     = {10.1109/TGRS.2020.2969024}
}

@article{hong2021more,
  author  = {Hong, Danfeng and Gao, Lianru and Yokoya, Naoto and Yao, Jing and Chanussot, Jocelyn and Du, Qian and Zhang, Bing},
  title   = {More Diverse Means Better: Multimodal Deep Learning Meets Remote-Sensing Imagery Classification},
  journal = {IEEE Transactions on Geoscience and Remote Sensing}, volume = {59}, number = {5}, pages = {4340--4354}, year = {2021},
  doi     = {10.1109/TGRS.2020.3016820}
}

@article{roy2023multimodal,
  author  = {Roy, Swalpa Kumar and Deria, Ankur and Hong, Danfeng and Rasti, Behnood and Plaza, Antonio and Chanussot, Jocelyn},
  title   = {Multimodal Fusion Transformer for Remote Sensing Image Classification},
  journal = {IEEE Transactions on Geoscience and Remote Sensing}, volume = {61}, pages = {1--20}, year = {2023}, note = {Art. no. 5515620},
  doi     = {10.1109/TGRS.2023.3286826}}

@article{keshava2002spectral,
  author  = {Keshava, Nirmal and Mustard, John F.},
  title   = {Spectral Unmixing},
  journal = {IEEE Signal Processing Magazine}, volume = {19}, number = {1}, pages = {44--57}, year = {2002},
  doi     = {10.1109/79.974727}
}

@article{bioucas2012hyperspectral,
  author  = {Bioucas-Dias, Jos{\'e} M. and Plaza, Antonio and Dobigeon, Nicolas and Parente, Mario and Du, Qian and Gader, Paul and Chanussot, Jocelyn},
  title   = {Hyperspectral Unmixing Overview: Geometrical, Statistical, and Sparse Regression-Based Approaches},
  journal = {IEEE Journal of Selected Topics in Applied Earth Observations and Remote Sensing}, volume = {5}, number = {2}, pages = {354--379}, year = {2012},
  doi     = {10.1109/JSTARS.2012.2194696}
}

@article{nascimento2005vertex,
  author  = {Nascimento, Jos{\'e} M. P. and Dias, Jos{\'e} M. B.},
  title   = {Vertex Component Analysis: A Fast Algorithm to Unmix Hyperspectral Data},
  journal = {IEEE Transactions on Geoscience and Remote Sensing}, volume = {43}, number = {4}, pages = {898--910}, year = {2005},
  doi     = {10.1109/TGRS.2005.844293}
}

@article{heinz2001fully,
  author  = {Heinz, Daniel C. and Chang, Chein-I},
  title   = {Fully Constrained Least Squares Linear Spectral Mixture Analysis Method for Material Quantification in Hyperspectral Imagery},
  journal = {IEEE Transactions on Geoscience and Remote Sensing}, volume = {39}, number = {3}, pages = {529--545}, year = {2001},
  doi     = {10.1109/36.911111}
}

@article{uezato2018hyperspectral,
  author  = {Uezato, Tatsumi and Fauvel, Mathieu and Dobigeon, Nicolas},
  title   = {Hyperspectral Image Unmixing With {LiDAR} Data-Aided Spatial Regularization},
  journal = {IEEE Transactions on Geoscience and Remote Sensing}, volume = {56}, number = {7}, pages = {4098--4108}, year = {2018},
  doi     = {10.1109/TGRS.2018.2823419}}

@article{andrejchenko2019decision,
  author  = {Andrejchenko, Vera and Liao, Wenzhi and Philips, Wilfried and Scheunders, Paul},
  title   = {Decision Fusion Framework for Hyperspectral Image Classification Based on {Markov} and Conditional Random Fields},
  journal = {Remote Sensing}, volume = {11}, number = {6}, pages = {624}, year = {2019},
  doi     = {10.3390/rs11060624}
}

@article{dopido2012quantitative,
  author  = {D{\'o}pido, Inmaculada and Villa, Alberto and Plaza, Antonio and Gamba, Paolo},
  title   = {A Quantitative and Comparative Assessment of Unmixing-Based Feature Extraction Techniques for Hyperspectral Image Classification},
  journal = {IEEE Journal of Selected Topics in Applied Earth Observations and Remote Sensing}, volume = {5}, number = {2}, pages = {421--435}, year = {2012},
  doi     = {10.1109/JSTARS.2011.2176721}
}

@inproceedings{guo2017calibration,
  author    = {Guo, Chuan and Pleiss, Geoff and Sun, Yu and Weinberger, Kilian Q.},
  title     = {On Calibration of Modern Neural Networks},
  booktitle = {Proc. Int. Conf. Mach. Learn. (ICML)}, pages = {1321--1330}, year = {2017},
  url = {https://proceedings.mlr.press/v70/guo17a.html}
}

@article{gawlikowski2023survey,
  author  = {Gawlikowski, Jakob and Tassi, Cedrique Rovile Njieutcheu and Ali, Mohsin and Lee, Jongseok and Humt, Matthias and Feng, Jianxiang and Kruspe, Anna and Triebel, Rudolph and Jung, Peter and Roscher, Ribana and Shahzad, Muhammad and Yang, Wen and Bamler, Richard and Zhu, Xiao Xiang},
  title   = {A Survey of Uncertainty in Deep Neural Networks},
  journal = {Artificial Intelligence Review}, volume = {56}, pages = {1513--1589}, year = {2023},
  doi     = {10.1007/s10462-023-10562-9},
  number = {Suppl. 1}
}

@article{liu2024classification,
  author  = {Liu, Jian and Xue, Xinzheng and Zuo, Qunyang and Ren, Jie},
  title   = {Classification of Hyperspectral-{LiDAR} Dual-View Data Using Hybrid Feature and Trusted Decision Fusion},
  journal = {Remote Sensing}, volume = {16}, number = {23}, pages = {4381}, year = {2024},
  doi     = {10.3390/rs16234381}}

@book{vovk2005algorithmic,
  author    = {Vovk, Vladimir and Gammerman, Alexander and Shafer, Glenn},
  title     = {Algorithmic Learning in a Random World},
  publisher = {Springer},
  address   = {New York, NY, USA},
  year      = {2005},
  edition   = {1},
  doi       = {10.1007/b106715}
}

@article{angelopoulos2023conformal,
  author  = {Angelopoulos, Anastasios N. and Bates, Stephen},
  title   = {Conformal Prediction: A Gentle Introduction},
  journal = {Foundations and Trends in Machine Learning}, volume = {16}, number = {4}, pages = {494--591}, year = {2023},
  doi     = {10.1561/2200000101}
}

@article{valle2023quantifying,
  author  = {Valle, Denis and Izbicki, Rafael and Leite, Rodrigo Vieira},
  title   = {Quantifying Uncertainty in Land-Use Land-Cover Classification Using Conformal Statistics},
  journal = {Remote Sensing of Environment}, volume = {295}, pages = {113682}, year = {2023},
  doi     = {10.1016/j.rse.2023.113682}}

@article{valle2024local,
  author  = {Valle, Denis and Leite, Rodrigo and Izbicki, Rafael and Silva, Carlos and Haneda, Leo},
  title   = {Local Uncertainty Maps for Land-Use/Land-Cover Classification Without Remote Sensing and Modeling Work Using a Class-Conditional Conformal Approach},
  journal = {International Journal of Applied Earth Observation and Geoinformation}, volume = {135}, pages = {104288}, year = {2024},
  doi     = {10.1016/j.jag.2024.104288}}

@article{singh2024uncertainty,
  author  = {Singh, Geethen and Moncrieff, Glenn and Venter, Zander and Cawse-Nicholson, Kerry and Slingsby, Jasper and Robinson, Tamara B.},
  title   = {Uncertainty Quantification for Probabilistic Machine Learning in Earth Observation Using Conformal Prediction},
  journal = {Scientific Reports}, volume = {14}, year = {2024},
  pages   = {16166},
  doi     = {10.1038/s41598-024-65954-w}}

@article{liu2025spatial,
  author  = {Liu, Kangdao and Sun, Tianhao and Zeng, Hao and Zhang, Yongshan and Pun, Chi-Man and Vong, Chi-Man},
  title   = {Spatial-Aware Conformal Prediction for Trustworthy Hyperspectral Image Classification},
  journal = {IEEE Transactions on Circuits and Systems for Video Technology}, year = {2025},
  doi     = {10.1109/TCSVT.2025.3558753}}

@article{sadinle2019least,
  author  = {Sadinle, Mauricio and Lei, Jing and Wasserman, Larry},
  title   = {Least Ambiguous Set-Valued Classifiers With Bounded Error Levels},
  journal = {Journal of the American Statistical Association}, volume = {114}, number = {525}, pages = {223--234}, year = {2019},
  doi     = {10.1080/01621459.2017.1395341}
}

@inproceedings{romano2020classification,
  author    = {Romano, Yaniv and Sesia, Matteo and Cand{\`e}s, Emmanuel J.},
  title     = {Classification With Valid and Adaptive Coverage},
  booktitle = {Adv. Neural Inf. Process. Syst. (NeurIPS)}, volume = {33}, pages = {3581--3591}, year = {2020},
  url = {https://proceedings.neurips.cc/paper_files/paper/2020/hash/244edd7e85dc81602b7615cd705545f5-Abstract.html}
}

@inproceedings{angelopoulos2021uncertainty,
  author    = {Angelopoulos, Anastasios N. and Bates, Stephen and Malik, Jitendra and Jordan, Michael I.},
  title     = {Uncertainty Sets for Image Classifiers Using Conformal Prediction},
  booktitle = {International Conference on Learning Representations (ICLR)},
  year      = {2021},
  url       = {https://arxiv.org/abs/2009.14193}
}

@article{vovk2013conditional,
  author  = {Vovk, Vladimir},
  title   = {Conditional Validity of Inductive Conformal Predictors},
  journal = {Machine Learning}, volume = {92}, pages = {349--376}, year = {2013},
  doi     = {10.1007/s10994-013-5355-6}
}

@article{barber2021limits,
  author  = {Foygel Barber, Rina and Cand{\`e}s, Emmanuel J. and Ramdas, Aaditya and Tibshirani, Ryan J.},
  title   = {The Limits of Distribution-Free Conditional Predictive Inference},
  journal = {Information and Inference: A Journal of the IMA}, volume = {10}, number = {2}, pages = {455--482}, year = {2021},
  doi     = {10.1093/imaiai/iaaa017}
}

@inproceedings{ding2023class,
  author    = {Ding, Tiffany and Angelopoulos, Anastasios N. and Bates, Stephen and Jordan, Michael I. and Tibshirani, Ryan J.},
  title     = {Class-Conditional Conformal Prediction With Many Classes},
  booktitle = {Adv. Neural Inf. Process. Syst. (NeurIPS)}, volume = {36}, year = {2023},
  url = {https://proceedings.neurips.cc/paper_files/paper/2023/hash/cb931eddd563f8d473c355518ce8601c-Abstract-Conference.html}
}

@article{barber2023conformal,
  author  = {Foygel Barber, Rina and Cand{\`e}s, Emmanuel J. and Ramdas, Aaditya and Tibshirani, Ryan J.},
  title   = {Conformal Prediction Beyond Exchangeability},
  journal = {The Annals of Statistics}, volume = {51}, number = {2}, pages = {816--845}, year = {2023},
  doi     = {10.1214/23-AOS2276}
}

@article{liang2017sampling,
  author  = {Liang, Jie and Zhou, Jun and Qian, Yuntao and Wen, Lian and Bai, Xiao and Gao, Yongsheng},
  title   = {On the Sampling Strategy for Evaluation of Spectral-Spatial Methods in Hyperspectral Image Classification},
  journal = {IEEE Transactions on Geoscience and Remote Sensing}, volume = {55}, number = {2}, pages = {862--880}, year = {2017},
  doi     = {10.1109/TGRS.2016.2616489}}

@techreport{gader2013muufl,
  author      = {Gader, Paul and Zare, Alina and Close, Ryan and Aitken, Jen and Tuell, Grady},
  title       = {{MUUFL} {Gulfport} Hyperspectral and {LiDAR} Airborne Data Set},
  institution = {Univ. Florida}, address = {Gainesville, FL, USA}, number = {REP-2013-570}, year = {2013},
  url = {https://github.com/GatorSense/MUUFLGulfport}
}

@techreport{du2017technical,
  author      = {Du, Xiaoxiao and Zare, Alina},
  title       = {Technical Report: Scene Label Ground Truth Map for {MUUFL} {Gulfport} Data Set},
  institution = {Univ. Florida}, address = {Gainesville, FL, USA}, number = {20170417}, year = {2017},
  url = {http://ufdc.ufl.edu/IR00009711/00001}
}

@article{breiman2001random,
  author  = {Breiman, Leo},
  title   = {Random Forests},
  journal = {Machine Learning}, volume = {45}, number = {1}, pages = {5--32}, year = {2001},
  doi     = {10.1023/A:1010933404324}
}

@article{cortes1995support,
  author  = {Cortes, Corinna and Vapnik, Vladimir},
  title   = {Support-Vector Networks},
  journal = {Machine Learning}, volume = {20}, number = {3}, pages = {273--297}, year = {1995},
  doi     = {10.1007/BF00994018}
}

@incollection{platt1999probabilistic,
  author    = {Platt, John C.},
  title     = {Probabilistic Outputs for Support Vector Machines and Comparisons to Regularized Likelihood Methods},
  booktitle = {Advances in Large Margin Classifiers},
  editor    = {Smola, Alexander J. and Bartlett, Peter and Sch{\"o}lkopf, Bernhard and Schuurmans, Dale},
  publisher = {MIT Press},
  address   = {Cambridge, MA, USA},
  pages     = {61--74},
  year      = {1999}
}

@article{lei2018distribution,
  author  = {Lei, Jing and G'Sell, Max and Rinaldo, Alessandro and Tibshirani, Ryan J. and Wasserman, Larry},
  title   = {Distribution-Free Predictive Inference for Regression},
  journal = {Journal of the American Statistical Association}, volume = {113}, number = {523}, pages = {1094--1111}, year = {2018},
  doi     = {10.1080/01621459.2017.1307116}
}

@article{drumetz2016blind,
  author  = {Drumetz, Lucas and Veganzones, Miguel-Angel and Henrot, Simon and Phlypo, Ronald and Chanussot, Jocelyn and Jutten, Christian},
  title   = {Blind Hyperspectral Unmixing Using an Extended Linear Mixing Model to Address Spectral Variability},
  journal = {IEEE Transactions on Image Processing}, volume = {25}, number = {8}, pages = {3890--3905}, year = {2016},
  doi     = {10.1109/TIP.2016.2579259}
}

@inproceedings{tibshirani2019conformal,
  author    = {Tibshirani, Ryan J. and Foygel Barber, Rina and Cand{\`e}s, Emmanuel J. and Ramdas, Aaditya},
  title     = {Conformal Prediction Under Covariate Shift},
  booktitle = {Adv. Neural Inf. Process. Syst. (NeurIPS)}, volume = {32}, year = {2019},
  url = {https://proceedings.neurips.cc/paper_files/paper/2019/hash/8fb21ee7a2207526da55a679f0332de2-Abstract.html}
}

@article{bioucas2008hyperspectral,
  author  = {Bioucas-Dias, Jos{\'e} M. and Nascimento, Jos{\'e} M. P.},
  title   = {Hyperspectral Subspace Identification},
  journal = {IEEE Transactions on Geoscience and Remote Sensing}, volume = {46}, number = {8}, pages = {2435--2445}, year = {2008},
  doi     = {10.1109/TGRS.2008.918089}
}

@article{foody2002status,
  author  = {Foody, Giles M.},
  title   = {Status of Land Cover Classification Accuracy Assessment},
  journal = {Remote Sensing of Environment}, volume = {80}, number = {1}, pages = {185--201}, year = {2002},
  doi     = {10.1016/S0034-4257(01)00295-4}
}

@article{olofsson2014good,
  author  = {Olofsson, Pontus and Foody, Giles M. and Herold, Martin and Stehman, Stephen V. and Woodcock, Curtis E. and Wulder, Michael A.},
  title   = {Good Practices for Estimating Area and Assessing Accuracy of Land Change},
  journal = {Remote Sensing of Environment}, volume = {148}, pages = {42--57}, year = {2014},
  doi     = {10.1016/j.rse.2014.02.015}}

@article{khatami2017mapping,
  author  = {Khatami, Reza and Mountrakis, Giorgos and Stehman, Stephen V.},
  title   = {Mapping Per-Pixel Predicted Accuracy of Classified Remote Sensing Images},
  journal = {Remote Sensing of Environment}, volume = {191}, pages = {156--167}, year = {2017},
  doi     = {10.1016/j.rse.2017.01.025}
}

@article{fisher1997pixel,
  author  = {Fisher, Peter},
  title   = {The Pixel: A Snare and a Delusion},
  journal = {International Journal of Remote Sensing}, volume = {18}, number = {3}, pages = {679--685}, year = {1997},
  doi     = {10.1080/014311697219015}}

@article{stehman2019key,
  author  = {Stehman, Stephen V. and Foody, Giles M.},
  title   = {Key Issues in Rigorous Accuracy Assessment of Land Cover Products},
  journal = {Remote Sensing of Environment}, volume = {231}, pages = {111199}, year = {2019},
  doi     = {10.1016/j.rse.2019.05.018}}

@article{comber2012spatial,
  author  = {Comber, Alexis and Fisher, Peter and Brunsdon, Chris and Khmag, Abdulhakim},
  title   = {Spatial Analysis of Remote Sensing Image Classification Accuracy},
  journal = {Remote Sensing of Environment}, volume = {127}, pages = {237--246}, year = {2012},
  doi     = {10.1016/j.rse.2012.09.005}}

@article{loosvelt2012random,
  author  = {Loosvelt, Lien and Peters, Jan and Skriver, Henning and Lievens, Hans and Van Coillie, Frieke M. B. and De Baets, Bernard and Verhoest, Niko E. C.},
  title   = {Random Forests as a Tool for Estimating Uncertainty at Pixel-Level in {SAR} Image Classification},
  journal = {International Journal of Applied Earth Observation and Geoinformation}, volume = {19}, pages = {173--184}, year = {2012},
  doi     = {10.1016/j.jag.2012.05.011}
}

@article{roodposhti2019uncertainty,
  author  = {Shadman Roodposhti, Majid and Aryal, Jagannath and Lucieer, Arko and Bryan, Brett A.},
  title   = {Uncertainty Assessment of Hyperspectral Image Classification: Deep Learning vs. Random Forest},
  journal = {Entropy}, volume = {21}, number = {1}, pages = {78}, year = {2019},
  doi     = {10.3390/e21010078}}

@inproceedings{gal2016dropout,
  author    = {Gal, Yarin and Ghahramani, Zoubin},
  title     = {Dropout as a {B}ayesian Approximation: Representing Model Uncertainty in Deep Learning},
  booktitle = {Proc. Int. Conf. Mach. Learn. (ICML)}, pages = {1050--1059}, year = {2016},
  url = {https://proceedings.mlr.press/v48/gal16.html}
}

@inproceedings{lakshminarayanan2017simple,
  author    = {Lakshminarayanan, Balaji and Pritzel, Alexander and Blundell, Charles},
  title     = {Simple and Scalable Predictive Uncertainty Estimation Using Deep Ensembles},
  booktitle = {Adv. Neural Inf. Process. Syst. (NeurIPS)}, volume = {30}, year = {2017},
  url = {https://proceedings.neurips.cc/paper/2017/hash/9ef2ed4b7fd2c810847ffa5fa85bce38-Abstract.html}
}

@inproceedings{sensoy2018evidential,
  author    = {Sensoy, Murat and Kaplan, Lance and Kandemir, Melih},
  title     = {Evidential Deep Learning to Quantify Classification Uncertainty},
  booktitle = {Adv. Neural Inf. Process. Syst. (NeurIPS)}, volume = {31}, year = {2018},
  url = {https://proceedings.neurips.cc/paper_files/paper/2018/hash/a981f2b708044d6fb4a71a1463242520-Abstract.html}
}

@inproceedings{kendall2017uncertainties,
  author    = {Kendall, Alex and Gal, Yarin},
  title     = {What Uncertainties Do We Need in {B}ayesian Deep Learning for Computer Vision?},
  booktitle = {Adv. Neural Inf. Process. Syst. (NeurIPS)}, volume = {30}, year = {2017},
  url = {https://proceedings.neurips.cc/paper/2017/hash/2650d6089a6d640c5e85b2b88265dc2b-Abstract.html}
}

@article{hullermeier2021aleatoric,
  author  = {H{\"u}llermeier, Eyke and Waegeman, Willem},
  title   = {Aleatoric and Epistemic Uncertainty in Machine Learning: An Introduction to Concepts and Methods},
  journal = {Machine Learning}, volume = {110}, number = {3}, pages = {457--506}, year = {2021},
  doi     = {10.1007/s10994-021-05946-3}
}

@article{gibbs2025conformal,
  author  = {Gibbs, Isaac and Cherian, John J. and Cand{\`e}s, Emmanuel J.},
  title   = {Conformal Prediction With Conditional Guarantees},
  journal = {Journal of the Royal Statistical Society Series B: Statistical Methodology}, volume = {87}, number = {4}, pages = {1100--1126}, year = {2025},
  doi     = {10.1093/jrsssb/qkaf008}}

@article{mao2024valid,
  author  = {Mao, Huiying and Martin, Ryan and Reich, Brian J.},
  title   = {Valid Model-Free Spatial Prediction},
  journal = {Journal of the American Statistical Association}, volume = {119}, number = {546}, pages = {904--914}, year = {2024},
  doi     = {10.1080/01621459.2022.2147531}}

@misc{koller2024assessing,
  author = {Koller, Christoph and Bhattacharjee, Protim and Jung, Peter},
  title = {Assessing Predictive Uncertainties in Remote Sensing Image Classification via Conformal Prediction},
  year = {2024},
  howpublished = {Poster presented at MIGARS 2024, Wellington, New Zealand},
  url = {https://elib.dlr.de/208182/}
}

@inproceedings{mossina2024conformal,
  author    = {Mossina, Luca and Dalmau, Joseba and And{\'e}ol, L{\'e}o},
  title     = {Conformal Semantic Image Segmentation: Post-Hoc Quantification of Predictive Uncertainty},
  booktitle = {Proc. IEEE/CVF Conf. Comput. Vis. Pattern Recognit. Workshops (CVPRW)}, pages = {3574--3584}, year = {2024},
  url = {https://openaccess.thecvf.com/content/CVPR2024W/SAIAD/html/Mossina_Conformal_Semantic_Image_Segmentation_Post-hoc_Quantification_of_Predictive_Uncertainty_CVPRW_2024_paper.html},
  doi = {10.1109/CVPRW63382.2024.00361}
}

@article{meyer2021predicting,
  author  = {Meyer, Hanna and Pebesma, Edzer},
  title   = {Predicting Into Unknown Space? {E}stimating the Area of Applicability of Spatial Prediction Models},
  journal = {Methods in Ecology and Evolution}, volume = {12}, number = {9}, pages = {1620--1633}, year = {2021},
  doi     = {10.1111/2041-210X.13650}}

@article{hohl2024opening,
  author  = {H{\"o}hl, Adrian and Obadic, Ivica and Fern{\'a}ndez-Torres, Miguel-{\'A}ngel and Najjar, Hiba and Oliveira, Dario and Akata, Zeynep and Dengel, Andreas and Zhu, Xiao Xiang},
  title   = {Opening the Black Box: A Systematic Review on Explainable Artificial Intelligence in Remote Sensing},
  journal = {IEEE Geoscience and Remote Sensing Magazine}, volume = {12}, number = {4}, pages = {261--304}, year = {2024},
  doi     = {10.1109/MGRS.2024.3467001}}

@article{cracknell1998synergy,
  author  = {Cracknell, Arthur P.},
  title   = {Synergy in Remote Sensing: What's in a Pixel?},
  journal = {International Journal of Remote Sensing}, volume = {19}, number = {11}, pages = {2025--2047}, year = {1998},
  doi     = {10.1080/014311698214848}}

@article{foody1996approaches,
  author  = {Foody, Giles M.},
  title   = {Approaches for the Production and Evaluation of Fuzzy Land Cover Classifications From Remotely-Sensed Data},
  journal = {International Journal of Remote Sensing}, volume = {17}, number = {7}, pages = {1317--1340}, year = {1996},
  doi     = {10.1080/01431169608948706}}

@article{zhang2020recurrent,
  author  = {Zhang, Yindan and Chen, Gang and Vukomanovic, Jelena and Singh, Kunwar K. and Liu, Yong and Holden, Samuel and Meentemeyer, Ross K.},
  title   = {Recurrent Shadow Attention Model ({RSAM}) for Shadow Removal in High-Resolution Urban Land-Cover Mapping},
  journal = {Remote Sensing of Environment}, volume = {247}, pages = {111945}, year = {2020},
  doi     = {10.1016/j.rse.2020.111945}}

@article{douzas2019imbalanced,
  author  = {Douzas, Georgios and Bacao, Fernando and Fonseca, Joao and Khudinyan, Manvel},
  title   = {Imbalanced Learning in Land Cover Classification: Improving Minority Classes' Prediction Accuracy Using the Geometric {SMOTE} Algorithm},
  journal = {Remote Sensing}, volume = {11}, number = {24}, pages = {3040}, year = {2019},
  doi     = {10.3390/rs11243040}}

@article{heylen2014review,
  author  = {Heylen, Rob and Parente, Mario and Gader, Paul},
  title   = {A Review of Nonlinear Hyperspectral Unmixing Methods},
  journal = {IEEE Journal of Selected Topics in Applied Earth Observations and Remote Sensing}, volume = {7}, number = {6}, pages = {1844--1868}, year = {2014},
  doi     = {10.1109/JSTARS.2014.2320576}
}

@article{borsoi2021spectral,
  author  = {Borsoi, Ricardo Augusto and Imbiriba, Tales and Bermudez, Jos{\'e} Carlos Moreira and Richard, C{\'e}dric and Chanussot, Jocelyn and Drumetz, Lucas and Tourneret, Jean-Yves and Zare, Alina and Jutten, Christian},
  title   = {Spectral Variability in Hyperspectral Data Unmixing: A Comprehensive Review},
  journal = {IEEE Geoscience and Remote Sensing Magazine}, volume = {9}, number = {4}, pages = {223--270}, year = {2021},
  doi     = {10.1109/MGRS.2021.3071158}}

@inproceedings{ovadia2019can,
  author    = {Ovadia, Yaniv and Fertig, Emily and Ren, Jie and Nado, Zachary and Sculley, D. and Nowozin, Sebastian and Dillon, Joshua V. and Lakshminarayanan, Balaji and Snoek, Jasper},
  title     = {Can You Trust Your Model's Uncertainty? {E}valuating Predictive Uncertainty Under Dataset Shift},
  booktitle = {Advances in Neural Information Processing Systems},
  volume    = {32},
  year      = {2019},
  url       = {https://proceedings.neurips.cc/paper_files/paper/2019/hash/8558cb408c1d76621371888657d2eb1d-Abstract.html}
}

@inproceedings{hooker2019benchmark,
  author    = {Hooker, Sara and Erhan, Dumitru and Kindermans, Pieter-Jan and Kim, Been},
  title     = {A Benchmark for Interpretability Methods in Deep Neural Networks},
  booktitle = {Adv. Neural Inf. Process. Syst. (NeurIPS)}, volume = {32}, year = {2019},
  url = {https://proceedings.neurips.cc/paper/2019/hash/fe4b8556000d0f0cae99daa5c5c5a410-Abstract.html}
}

@article{williams2017application,
  author  = {Williams, McKay D. and Kerekes, John P. and van Aardt, Jan},
  title   = {Application of Abundance Map Reference Data for Spectral Unmixing},
  journal = {Remote Sensing}, volume = {9}, number = {8}, pages = {793}, year = {2017},
  doi     = {10.3390/rs9080793}}

@article{schweden2026assessing,
  author  = {Schweden, Christoph and Jung, Peter and Zhu, Xiao Xiang},
  title   = {Assessing Conformal Prediction for Remote Sensing: Application to Local Climate Zone Classification},
  journal = {IEEE Transactions on Geoscience and Remote Sensing}, volume = {64}, year = {2026},
  note    = {Art. no. 4705916},
  doi     = {10.1109/TGRS.2026.3719780}}

@inproceedings{caparrini2026explaining,
  author    = {Caparrini, Antonio and Ariza-Garz{\'o}n, Miller-Janny and Arroyo, Javier},
  title     = {Explaining Conformal Prediction: Diagnosing Reliability through Feature-Conditioned Outcomes and {p}-Value Margins},
  booktitle = {Proc. Symp. Conformal and Probabilistic Prediction with Applications (COPA)},
  series    = {Proc. Mach. Learn. Res.}, volume = {329}, pages = {509--528}, year = {2026},
  url       = {https://proceedings.mlr.press/v329/caparrini26a.html}}

@inproceedings{johansson2025explaining,
  author    = {Johansson, Ulf and S{\"o}nstr{\"o}d, Cecilia and Maalej, Aicha},
  title     = {Explaining Set-Valued Predictions: {SHAP} Analysis for Conformal Classification},
  booktitle = {Proc. Symp. Conformal and Probabilistic Prediction with Applications (COPA)},
  series    = {Proc. Mach. Learn. Res.}, volume = {266}, pages = {359--378}, year = {2025},
  url       = {https://proceedings.mlr.press/v266/johansson25a.html}}

@article{cheng2026uncertainty,
  author  = {Cheng, Ximeng and Wang, Tianqi and Zhu, Di and Ma, Jackie},
  title   = {Uncertainty Explanation of Artificial Intelligence Models by {SHAP}},
  journal = {Knowledge-Based Systems}, volume = {337}, pages = {115437}, year = {2026},
  doi     = {10.1016/j.knosys.2026.115437}}

@article{wieczorek2023design,
  author  = {Wieczorek, Jerzy},
  title   = {Design-based Conformal Prediction},
  journal = {Survey Methodology},
  volume  = {49}, number = {2}, pages = {443--473}, year = {2023},
  url     = {https://www150.statcan.gc.ca/n1/pub/12-001-x/2023002/article/00007-eng.htm}}

@article{xu2019advanced,
  author  = {Xu, Yonghao and Du, Bo and Zhang, Liangpei and Cerra, Daniele and Pato, Miguel and Carmona, Emiliano and Prasad, Saurabh and Yokoya, Naoto and H{\"a}nsch, Ronny and Le Saux, Bertrand},
  title   = {Advanced Multi-Sensor Optical Remote Sensing for Urban Land Use and Land Cover Classification: Outcome of the 2018 {IEEE} {GRSS} Data Fusion Contest},
  journal = {IEEE Journal of Selected Topics in Applied Earth Observations and Remote Sensing},
  volume  = {12},
  number  = {6},
  pages   = {1709--1724},
  year    = {2019},
  doi     = {10.1109/JSTARS.2019.2911113}
}

@article{mcroberts2018effects,
  author  = {McRoberts, Ronald E. and Stehman, Stephen V. and Liknes, Greg C. and N{\ae}sset, Erik and Sannier, Christophe and Walters, Brian F.},
  title   = {The Effects of Imperfect Reference Data on Remote Sensing-Assisted Estimators of Land Cover Class Proportions},
  journal = {ISPRS Journal of Photogrammetry and Remote Sensing},
  volume  = {142},
  pages   = {292--300},
  year    = {2018},
  doi     = {10.1016/j.isprsjprs.2018.06.002}
}

@article{paoletti2019deep,
  author  = {Paoletti, M. E. and Haut, J. M. and Plaza, J. and Plaza, A.},
  title   = {Deep Learning Classifiers for Hyperspectral Imaging: A Review},
  journal = {ISPRS Journal of Photogrammetry and Remote Sensing},
  volume  = {158},
  pages   = {279--317},
  year    = {2019},
  doi     = {10.1016/j.isprsjprs.2019.09.006}
}

@article{wang2015fusion,
  author  = {Wang, Hongzhou and Glennie, Craig},
  title   = {Fusion of Waveform {LiDAR} Data and Hyperspectral Imagery for Land Cover Classification},
  journal = {ISPRS Journal of Photogrammetry and Remote Sensing},
  volume  = {108},
  pages   = {1--11},
  year    = {2015},
  doi     = {10.1016/j.isprsjprs.2015.05.012}
}

@article{jin2022fusion,
  author  = {Jin, Huiran and Mountrakis, Giorgos},
  title   = {Fusion of Optical, Radar and Waveform {LiDAR} Observations for Land Cover Classification},
  journal = {ISPRS Journal of Photogrammetry and Remote Sensing},
  volume  = {187},
  pages   = {171--190},
  year    = {2022},
  doi     = {10.1016/j.isprsjprs.2022.03.010}
}

@article{tits2012hyperspectral,
  author  = {Tits, Laurent and De Keersmaecker, Wanda and Somers, Ben and Asner, Gregory P. and Farifteh, Jamshid and Coppin, Pol},
  title   = {Hyperspectral Shape-Based Unmixing to Improve Intra- and Interclass Variability for Forest and Agro-Ecosystem Monitoring},
  journal = {ISPRS Journal of Photogrammetry and Remote Sensing},
  volume  = {74},
  pages   = {163--174},
  year    = {2012},
  doi     = {10.1016/j.isprsjprs.2012.09.013}
}

@article{somers2011endmember,
  author  = {Somers, Ben and Asner, Gregory P. and Tits, Laurent and Coppin, Pol},
  title   = {Endmember Variability in Spectral Mixture Analysis: A Review},
  journal = {Remote Sensing of Environment},
  volume  = {115},
  number  = {7},
  pages   = {1603--1616},
  year    = {2011},
  doi     = {10.1016/j.rse.2011.03.003}
}

@article{guan2023localized,
  author  = {Guan, Leying},
  title   = {Localized Conformal Prediction: A Generalized Inference Framework for Conformal Prediction},
  journal = {Biometrika},
  volume  = {110},
  number  = {1},
  pages   = {33--50},
  year    = {2023},
  doi     = {10.1093/biomet/asac040}
}

@article{kuronen2025uncertainty,
  author  = {Kuronen, Mikko and R{\"a}ty, Janne and Packalen, Petteri and Myllym{\"a}ki, Mari},
  title   = {Uncertainty Quantification for Forest Attribute Maps With Conformal Prediction and $k$-Nearest Neighbor Method},
  journal = {Remote Sensing of Environment},
  volume  = {325},
  pages   = {114758},
  year    = {2025},
  doi     = {10.1016/j.rse.2025.114758}
}

@article{ahmad2025comprehensive,
  author  = {Ahmad, Muhammad and Distefano, Salvatore and Khan, Adil Mehmood and Mazzara, Manuel and Li, Chenyu and Li, Hao and Aryal, Jagannath and Ding, Yao and Vivone, Gemine and Hong, Danfeng},
  title   = {A Comprehensive Survey for Hyperspectral Image Classification: The Evolution From Conventional to Transformers and {Mamba} Models},
  journal = {Neurocomputing},
  volume  = {644},
  pages   = {130428},
  year    = {2025},
  doi     = {10.1016/j.neucom.2025.130428}
}

@article{li2024mambahsi,
  author  = {Li, Yapeng and Luo, Yong and Zhang, Lefei and Wang, Zengmao and Du, Bo},
  title   = {{MambaHSI}: Spatial-Spectral {Mamba} for Hyperspectral Image Classification},
  journal = {IEEE Transactions on Geoscience and Remote Sensing},
  volume  = {62},
  year    = {2024},
  doi     = {10.1109/TGRS.2024.3430985},
  pages = {1--16},
  note = {Article 5524216}
}
\clearpage
\twocolumn[
  \begin{center}
    {\LARGE\bfseries Supplementary Material\par}
    \vspace{0.5cm}
  \end{center}
]
\setcounter{section}{0}
\setcounter{subsection}{0}
\setcounter{subsubsection}{0}
\setcounter{table}{0}
\setcounter{figure}{0}
\setcounter{equation}{0}
\setcounter{algorithm}{0}
\setcounter{proposition}{0}
\setcounter{corollary}{0}
\renewcommand{\theproposition}{S\arabic{proposition}}
\renewcommand{\thecorollary}{S\arabic{corollary}}
\renewcommand{\thesection}{S-\Roman{section}}
\renewcommand{\thetable}{S-\Roman{table}}
\renewcommand{\thefigure}{S\arabic{figure}}
\renewcommand{\theequation}{S\arabic{equation}}
\renewcommand{\thealgorithm}{S\arabic{algorithm}}

\section{Purpose and Vocabulary}
\label{S-sec:purpose}
This supplement provides the theoretical background (Section~\ref{S-sec:background}), formal calibration definitions and guarantees (Section~\ref{S-sec:formal}), proofs (Section~\ref{S-app:proof}), protocol and guarantee details (Sections~\ref{S-app:details} and~\ref{S-app:protocol}), and complete experimental comparisons and additional results (Sections~\ref{S-sec:full} and~\ref{S-app:more}). Supplementary items carry the prefix S, and references to the main article are identified explicitly.

\section{Background}
\label{S-sec:background}
\subsection{Linear Mixing Model}
\label{S-sec:lmm}
Let $\mathbf{r}_i \in \mathbb{R}^B$ be the reflectance spectrum of pixel $i$, observed in $B$ spectral bands. The linear mixing model assumes that this spectrum is a combination of $p$ pure material spectra, the endmembers, which form the columns of a matrix $\mathbf{E} \in \mathbb{R}^{B \times p}$ \citep{keshava2002spectral,bioucas2012hyperspectral}. The weights of the combination are the abundances $\mathbf{a}_i = (a_{i1}, \dots, a_{ip})$, interpreted as the fractions of the pixel covered by each material:
\begin{equation}
\mathbf{r}_i = \mathbf{E}\,\mathbf{a}_i + \mathbf{n}_i, \qquad a_{ij} \ge 0, \qquad \sum_{j=1}^{p} a_{ij} = 1 ,
\label{S-eq:lmm}
\end{equation}
where $\mathbf{n}_i$ is a noise term. When both $\mathbf{E}$ and the abundances are unknown, their estimation is a blind source separation problem under nonnegativity and sum-to-one constraints. A common two-step solution first extracts the endmembers from the geometry of the data, for instance with vertex component analysis (VCA) \citep{nascimento2005vertex}, and then estimates the abundances of every pixel by fully constrained least squares (FCLS) \citep{heinz2001fully}.

\subsection{Split Conformal Prediction}
\label{S-sec:cp}
Consider a land-cover classifier with $K$ classes, which returns for a pixel described by its feature vector $x$ an estimated probability $\hat{\pi}_k(x)$ for each class $k \in \{1, \dots, K\}$. A nonconformity score $s(x, k)$ measures how poorly class $k$ agrees with this prediction. The simplest choice, known as the least ambiguous set-valued classifier (LAC) score, is $s(x, k) = 1 - \hat{\pi}_k(x)$ \citep{sadinle2019least}. Conformal prediction also requires a calibration set $\{(x_i, y_i)\}_{i=1}^{n}$ of $n$ labeled pixels that were not used for training, where $y_i$ denotes the class of pixel $i$. Split conformal prediction computes the scores $s_i = s(x_i, y_i)$ of the calibration pixels and takes as threshold
\begin{equation}
\hat{q} =
\begin{cases}
s_{(j)}, & j \le n,\\
+\infty, & j > n,
\end{cases}
\qquad j = \lceil (n+1)(1-\alpha) \rceil ,
\label{S-eq:quantile}
\end{equation}
where $s_{(j)}$ is the $j$-th smallest calibration score when $j \le n$. A finite threshold is close to the empirical quantile of level $1-\alpha$ of the calibration scores. An infinite threshold admits every candidate class of the corresponding calibration group. The prediction set of a test pixel $x$ contains every class whose score does not exceed this threshold \citep{vovk2005algorithmic,lei2018distribution}, and for a test pixel $X$ of true class $Y$,
\begin{equation}
C(x) = \{ k : s(x, k) \le \hat{q} \}, \qquad \mathbb{P}\big( Y \in C(X) \big) \ge 1 - \alpha .
\label{S-eq:marginal}
\end{equation}
The probability in \eqref{S-eq:marginal} is the coverage of the predictor. The guarantee holds for any classifier and any data distribution, provided that the calibration and test pixels are exchangeable, which is the case when they are drawn at random from the same set of pixels. A singleton retains one candidate class, a larger set retains multiple candidates, and an empty set retains none at the chosen level. In the article, a pixel is reliable only when its prediction set is the singleton containing the mapped class. The LAC score targets small prediction sets \citep{sadinle2019least}. Adaptive scores instead enlarge the sets of difficult pixels, either by adding up the probabilities of the classes ranked above the candidate class, as in adaptive prediction sets (APS) \citep{romano2020classification}, or by further penalizing the rank of the class, as in RAPS \citep{angelopoulos2021uncertainty}.

\subsection{Marginal and Conditional Coverage}
\label{S-sec:mondrian}
The guarantee \eqref{S-eq:marginal} is marginal, in the sense that it averages over all test pixels and says nothing about a specific group of pixels, such as the pixels of one class or the most mixed pixels. A guarantee conditional on the exact value of $x$ is impossible without distributional assumptions \citep{barber2021limits}, but a guarantee conditional on a finite number of groups is achievable. Mondrian conformal prediction \citep{vovk2005algorithmic,vovk2013conditional} assigns every pixel to a calibration group through a function called the taxonomy, and calibrates one threshold per calibration group by applying \eqref{S-eq:quantile} to the calibration pixels of that calibration group, so that the coverage is guaranteed within each calibration group. Its best-known instance is class-conditional conformal prediction, whose taxonomy is the class itself \citep{sadinle2019least,ding2023class}. The usefulness of a Mondrian predictor depends on three properties of its taxonomy, which must isolate the pixels on which the classifier behaves differently, be computable for the pixels to be mapped, and leave enough calibration pixels in each calibration group. Section~\ref{sec:method} of the article uses abundance entropy and class membership to define the calibration taxonomies. The diagnostic stage separately uses descriptor-based difficulty curves.

\section{Formal Definition of the Calibrations and Guarantee}
\label{S-sec:formal}
\subsection{Unmixing-Informed Calibration}
\label{S-sec:umcp}
The labeled pixels are split at random into a training set, used to train the classifier, a calibration set, used to compute the thresholds, and a test set, used to evaluate the prediction sets. Unless otherwise stated, the score is LAC. UM-CP replaces the single threshold of \eqref{S-eq:quantile} by one threshold per group, with two definitions of the groups.

\subsubsection{\umm{} (entropy groups)}
The abundance entropy is partitioned using quantile boundaries of $m$ over all pixels of the image, targeting $G$ groups. Repeated boundaries are retained only once. Let $g(x) \in \{1,\dots,G\}$ denote the group of pixel $x$. The threshold $\hat{q}_g$ of group $g$ is computed with \eqref{S-eq:quantile} from the calibration pixels of this group only, and the prediction set of a test pixel uses the threshold of its own group,
\begin{equation}
C_{\mathrm{E}}(x) = \{ k : s(x, k) \le \hat{q}_{g(x)} \} ,
\end{equation}
so that the coverage is guaranteed in every group $g$ (Section~\ref{S-sec:guarantee}),
\begin{equation}
\mathbb{P}\big( Y \in C_{\mathrm{E}}(X) \mid g(X) = g \big) \ge 1 - \alpha .
\label{S-eq:guarantee_m}
\end{equation}

\subsubsection{\umcm{} (class and entropy groups)}
The second taxonomy also guarantees the coverage of every class. Each class $k$ has its own entropy groups, delimited by the quantiles of the entropy of the training pixels of class $k$, and $g_k(x)$ denotes the group of pixel $x$ for class $k$. The number of groups is chosen according to the expected calibration count of each class. Let $N_k^{\mathrm{tr}}$ be the number of training pixels of class $k$, and $n_{\mathrm{tr}}$ and $n_{\mathrm{cal}}$ the sizes of the training and calibration sets. The expected number of calibration pixels of class $k$ is $n_k = N_k^{\mathrm{tr}}\, n_{\mathrm{cal}} / n_{\mathrm{tr}}$, and the number of groups of class $k$ is
\begin{equation}
G_k = \min\big( G_{\max},\; \max(1, \lfloor n_k / n_{\min} \rfloor ) \big) ,
\end{equation}
where $G_{\max}$ is the largest number of groups per class and $n_{\min}$ the smallest expected number of calibration pixels per group. Rare classes thus keep a single group, whereas frequent classes are refined. Both $n_k$ and the groups are computed from the training set and never from the calibration labels. One threshold $\hat{q}_{k,g}$ is calibrated for each pair $(k, g)$, and class $k$ enters the set of a pixel when its score does not exceed the threshold of class $k$ in the group of this pixel,
\begin{equation}
C_{\mathrm{CE}}(x) = \{ k : s(x, k) \le \hat{q}_{k,\,g_k(x)} \} ,
\end{equation}
which guarantees the coverage for every class $k$ and every group $g$,
\begin{equation}
\mathbb{P}\big( Y \in C_{\mathrm{CE}}(X) \mid Y = k,\; g_k(X) = g \big) \ge 1 - \alpha .
\label{S-eq:guarantee_cm}
\end{equation}

\subsubsection{Fallback for the classes that cannot be calibrated}
\label{S-sec:supfallback}
Equation~\eqref{S-eq:guarantee_cm} remains valid even when a calibration threshold is infinite or equal to the largest possible score. A class whose estimated calibration count $n_k$ is very small is at risk of a degenerate threshold. An infinite threshold, or a threshold equal to the maximum possible LAC score of $1$, includes the class in every prediction set when it has a single calibration group. Coverage is then attained trivially for that class, at the expense of the efficiency of the sets. Section~\ref{sec:fallback} of the article therefore pools these classes. Writing $\mathcal K_{\mathrm{own}} = \{k : n_k \ge n_{\mathrm{cls}}\}$ and $\mathcal K_\star$ for its complement, the taxonomy becomes $(k, g_k(x))$ for $k \in \mathcal K_{\mathrm{own}}$ and $(\star, g_\star(x))$ for $k \in \mathcal K_\star$, where $g_\star$ uses the entropy quantiles of the pooled training pixels and the number of groups follows the same rule as for an individual class, applied to $\sum_{k\in\mathcal K_\star}n_k$. The heuristic cutoff is $n_{\mathrm{cls}}=5/\alpha$. The guarantee then reads
\begin{equation}
\mathbb{P}\big( Y \in C(X) \mid \kappa(X,Y) = c \big) \ge 1 - \alpha
\end{equation}
for every group $c$ of this taxonomy, that is, separately for each class of $\mathcal K_{\mathrm{own}}$ as in \eqref{S-eq:guarantee_cm}, and jointly within each pooled entropy group for $\mathcal K_\star$, with no separate claim for any single class of that set. Because $n_k$ uses the training labels and the sampling fractions, the taxonomy is again fixed before the calibration--test allocation, as Proposition~\ref{S-prop:validity} requires.

Algorithm~\ref{S-alg:umcp} summarizes the procedure.

\begin{algorithm}[t]
\caption{\umcm{} Without Class Pooling}
\label{S-alg:umcp}
\begin{algorithmic}[1]
\REQUIRE HSI, LiDAR rasters, training set $\mathcal{T}$, calibration set $\mathcal{C}$, target coverage $1-\alpha$, parameters $p$, $G_{\max}$, $n_{\min}$
\STATE Unmix the HSI with VCA and FCLS and compute the abundance entropy $m$ of every pixel with \eqref{eq:entropy} of the article
\STATE Train the classifier on $\mathcal{T}$ with abundance and LiDAR features
\FOR{each class $k$}
\STATE $G_k \leftarrow \min\big(G_{\max}, \max(1, \lfloor n_k / n_{\min} \rfloor)\big)$, with $n_k$ the expected number of calibration pixels of class $k$
\STATE Define $G_k$ groups from the quantiles of $m$ over the pixels of class $k$ in $\mathcal{T}$
\FOR{each group $g$}
\STATE $\hat{q}_{k,g} \leftarrow$ quantile \eqref{S-eq:quantile} of the scores $s(x_i, y_i)$ of the pixels of $\mathcal{C}$ with $y_i = k$ and $g_k(x_i) = g$
\ENDFOR
\ENDFOR
\RETURN for a test pixel $x$, $C_{\mathrm{CE}}(x) = \{ k : s(x,k) \le \hat{q}_{k, g_k(x)} \}$
\end{algorithmic}
\end{algorithm}

Two practical remarks apply to these calibrations. First, a calibration group needs at least $\lceil 1/\alpha \rceil - 1$ calibration pixels, that is, 9 at $\alpha = 0.10$ and 19 at $\alpha = 0.05$, to receive a finite threshold, and below this minimum the threshold is infinite: the corresponding candidate class is included for every pixel belonging to that calibration group. Class-wise calibration therefore requires sufficient labeled pixels per class, whereas entropy-only calibration is not directly constrained by individual class counts. Second, UM-CP modifies the calibration and keeps the score, whereas adaptive scores such as APS and RAPS and the spatial aggregation of SACP act on the score \citep{romano2020classification,angelopoulos2021uncertainty,liu2025spatial}. The two mechanisms can therefore be combined, and Section~\ref{sec:results} of the article also reports UM-CP with these scores.

\subsection{Guarantee}
\label{S-sec:guarantee}
We establish the guarantees \eqref{S-eq:guarantee_m} and \eqref{S-eq:guarantee_cm} in a finite-population setting. The image and its labeled pixels are fixed, and validity follows from random allocation of labeled pixels rather than a spatial independence assumption. Let $\mathcal{L}$ be the set of labeled pixels and $\mathcal{T} \subset \mathcal{L}$ the training set. All the predictors of this paper are Mondrian predictors defined by a taxonomy $\kappa(x, y)$, which gives the calibration group of a pixel $x$ for a candidate class $y$. It is constant for standard calibration, equal to $y$ for class-conditional calibration, equal to $g(x)$ for \umm{}, and equal to $(y, g_y(x))$ for \umcm{} without pooling. For the optional pooled taxonomy, it is defined in Section~\ref{S-sec:supfallback} and in \eqref{eq:fallback} of the article. For a calibration group $c$, let $n_c$ be the number of calibration pixels in calibration group $c$ and $\hat{q}_c$ the $\lceil (n_c+1)(1-\alpha) \rceil$-th smallest of their scores, or $+\infty$ when this rank exceeds $n_c$. A class $k$ enters the set of a test pixel $x$ when $s(x, k) \le \hat{q}_{\kappa(x, k)}$.

\begin{proposition}
\label{S-prop:validity}
Assume the following.
(A1) The image, the set $\mathcal{L}$ with its labels and the training set $\mathcal{T}$ are fixed.
(A2) The score $s$ and the taxonomy $\kappa$ are determined by the image and $\mathcal{T}$, up to auxiliary random variables that are independent of the partition. These are the internal randomness of the training algorithm and variables that are independent and identically distributed across pixels, such as the uniform variables of APS. Fixed parameters of $s$ and $\kappa$ may also depend on $\mathcal{L}$, provided they are selected on allocations drawn independently of the partition.
(A3) The calibration set $\mathcal{C}$ is drawn uniformly at random among the subsets of size $n$ of $\mathcal{R} = \mathcal{L} \setminus \mathcal{T}$, and the test pixel $(x_t, y_t)$ is drawn uniformly at random in $\mathcal{R} \setminus \mathcal{C}$.

Then, for every calibration group $c$ and every integer $h \ge 0$ for which the conditioning event has a positive probability,
\begin{equation}
\mathbb{P}\big( y_t \in C(x_t) \;\big|\; \kappa(x_t, y_t) = c,\; n_c = h \big) \ge 1 - \alpha ,
\end{equation}
where the probability is taken over the draw of $\mathcal{C}$, of the test pixel and of the auxiliary variables.
\end{proposition}

The proof is given in Section~\ref{S-app:proof}. In words, in every calibration group, the true class of a test pixel belongs to its set with probability at least $1-\alpha$, where the probability refers to the random choice of the calibration and test pixels among the labeled pixels. The statement holds whatever the spatial dependence between pixels, since it uses no model of the image, and it allows the score and the taxonomy to use all the unlabeled pixels, test pixels included, which is what makes it possible to unmix the whole scene before the split. The same proposition applies to the pooled taxonomy of Section~\ref{S-sec:supfallback} under (A3), as Corollary~\ref{cor:silent} of the article states. The guarantees \eqref{S-eq:guarantee_m} and \eqref{S-eq:guarantee_cm} are its special cases for \umm{} and \umcm{}. The coverage guarantee applies to the prediction sets, not to the diagnostic categories assigned to doubtful pixels.

Under random sampling, rare classes may receive too few calibration pixels. The calibration set can then be drawn class by class, and the guarantee still holds for taxonomies whose calibration groups are contained in a single reference class.
\begin{corollary}
\label{S-cor:stratified}
Assume (A1) and (A2). For each class $k$, let the calibration pixels of class $k$ form a subset of fixed size $\nu_k$, drawn uniformly at random among the pixels of class $k$ in $\mathcal{R}$, independently across classes, and let the test pixel be drawn uniformly at random in $\mathcal{R} \setminus \mathcal{C}$. Then the conclusion of Proposition~\ref{S-prop:validity} holds for class-conditional calibration and for \umcm{} without class pooling, for every calibration group $c$ and every integer $h \ge 0$ for which the conditioning event has a positive probability.
\end{corollary}
The proof is also given in Section~\ref{S-app:proof}. For standard calibration, \umm{} and the optional pooled taxonomy, whose calibration groups can mix reference classes, the guarantee is stated under the uniform design (A3). The stratified-design corollary does not establish validity for pooled groups.

The guarantee has a precise scope, which the experiments respect. It is an average over random draws, so the coverage of a map obtained with one calibration set fluctuates around $1-\alpha$, all the more as the calibration group is small. It concerns pixels drawn among the labeled pixels, so it extends to the other pixels of the scene only if the labeled pixels are a random sample of the scene. Finally, it is not guaranteed by this result when the calibration and test pixels come from different areas, a situation examined in Section~\ref{sec:spatial} of the article. Section~\ref{S-app:details} explains how the protocols of this paper meet the assumptions of Proposition~\ref{S-prop:validity}.

\section{Proofs of Proposition~\ref{S-prop:validity} and Corollary~\ref{S-cor:stratified}}
\label{S-app:proof}
Throughout the proof, the image, $\mathcal{L}$ and $\mathcal{T}$ are fixed (A1). Let $N = |\mathcal{R}|$ and $\mathcal{U} = \mathcal{C} \cup \{t\}$. Under (A3), the pair $(\mathcal{C}, t)$ is uniformly distributed over the pairs formed by a subset of size $n$ of $\mathcal{R}$ and an element of its complement. Equivalently, $\mathcal{U}$ is a uniformly distributed subset of size $n+1$ of $\mathcal{R}$ and, conditionally on $\mathcal{U}$, the test pixel $t$ is uniformly distributed over $\mathcal{U}$. The auxiliary variables of (A2) are independent of this draw, so we also condition on their values. Given these values, the score $s(x, y)$ and the calibration group $\kappa(x, y)$ of every labeled pixel are fixed numbers by (A2).

Fix $\mathcal{U}$ and a calibration group $c$, let $\mathcal{U}_c = \{ i \in \mathcal{U} : \kappa(x_i, y_i) = c \}$ and $M = |\mathcal{U}_c|$. On the event $\kappa(x_t, y_t) = c$, the number of calibration pixels in calibration group $c$ is $n_c = M - 1$, which is determined by $\mathcal{U}$. Conditionally on $\mathcal{U}$ and on $\kappa(x_t, y_t) = c$, the test pixel is uniformly distributed over $\mathcal{U}_c$.

Let $r = \lceil M (1-\alpha) \rceil$. If $r > M - 1$, then $\hat{q}_c = +\infty$ and $y_t \in C(x_t)$ with probability one. Otherwise, let $v_{(1)} \le \dots \le v_{(M)}$ be the sorted scores $s(x_i, y_i)$ of the pixels of $\mathcal{U}_c$. The threshold $\hat{q}_c$ is the $r$-th smallest score of $\mathcal{U}_c \setminus \{t\}$. Removing one element from a finite set of numbers cannot decrease its $r$-th smallest value when $r$ does not exceed the size of the reduced set, so $\hat{q}_c \ge v_{(r)}$. Hence $s(x_t, y_t) \le v_{(r)}$ implies $s(x_t, y_t) \le \hat{q}_c$, that is $y_t \in C(x_t)$. At least $r$ pixels of $\mathcal{U}_c$ have a score lower than or equal to $v_{(r)}$, whatever the ties, and $t$ is uniform over $\mathcal{U}_c$, so
\begin{equation}
\mathbb{P}\big( y_t \in C(x_t) \,\big|\, \mathcal{U},\, \kappa(x_t, y_t) = c \big) \ge \frac{r}{M} \ge 1 - \alpha .
\end{equation}
The event $n_c = h$ is a union of events of the form $\{\mathcal{U} = U\}$ on the event $\kappa(x_t, y_t) = c$. Averaging the bound over the sets $U$ compatible with $n_c = h$, then over the auxiliary variables, gives the proposition.

Two remarks complete the proof. First, the coverage event only involves the threshold of the true calibration group, because $y_t \in C(x_t)$ if and only if $s(x_t, y_t) \le \hat{q}_{\kappa(x_t, y_t)}$. The labels $k \ne y_t$ may use thresholds of other calibration groups without affecting the argument, which is why the taxonomy of \umcm{} may depend on the label. Second, the argument never uses the spatial positions of the pixels. Spatial dependence may affect set efficiency and the representativeness of $\mathcal{L}$, but not the validity of the bound under (A1) to (A3).

We now prove Corollary~\ref{S-cor:stratified}. For both predictors, every calibration group $c$ is contained in a single class $k$. The coverage event of a test pixel of class $k$ and the count $n_c$ of a calibration group of class $k$ depend only on the calibration pixels of class $k$, through the thresholds of this class. Let $\mathcal{R}_k$ be the pixels of class $k$ in $\mathcal{R}$ and $\mathcal{C}_k = \mathcal{C} \cap \mathcal{R}_k$. Because the sizes $\nu_k$ are fixed, the probability that the test pixel belongs to class $k$ does not depend on $\mathcal{C}$. Conditionally on $y_t = k$, the set $\mathcal{C}_k$ is therefore a uniform subset of size $\nu_k$ of $\mathcal{R}_k$, independent of the calibration pixels of the other classes, and the test pixel is uniform in $\mathcal{R}_k \setminus \mathcal{C}_k$. This is assumption (A3) for the population $\mathcal{R}_k$, with $\nu_k$ in place of $n$, while (A1) and (A2) are unchanged. Proposition~\ref{S-prop:validity} applied to this population gives the conclusion for every calibration group of class $k$, and hence for every calibration group.

For the detection rule in the article, $F_t=0$ if and only if $C(x_t)=\{\hat y_t\}$. Consequently,
\begin{equation}
\{\hat y_t\neq y_t,\ F_t=0\}
\subseteq\{y_t\notin C(x_t)\}.
\label{S-eq:silentinclusion}
\end{equation}
Taking probabilities conditional on $\kappa(x_t,y_t)=c$ and $n_c=h$, the coverage guarantees of Proposition~\ref{S-prop:validity} and Corollary~\ref{S-cor:stratified} yield the corresponding upper bound $\alpha$ on the joint probability of misclassification and absence of a warning.

\section{Details of the Guarantee}
\label{S-app:details}
This section explains how the protocols of Section~\ref{sec:setup} of the article meet the assumptions of Proposition~\ref{S-prop:validity}, and how ties and small calibration groups are handled.

\emph{Assumption (A3).} It is met by the random sampling of Section~\ref{sec:setup} of the article, and by the sampling with disjoint training blocks, conditionally on the training set, provided that $\mathcal{R}$ denotes the labeled pixels outside the training blocks. The pixels discarded by the subsampling then play no role, because the calibration set is a uniform subset of $\mathcal{R}$ and the test pixels are drawn uniformly among the pixels of $\mathcal{R}$ that are not calibration candidates, so that the calibration and test pixels remain exchangeable. The assumption is violated when the calibration and test pixels come from different spatial blocks (Section~\ref{sec:spatial} of the article), and more generally when a model calibrated on one area is applied to another one.

\emph{Assumption (A2).} The score and taxonomy constructions are independent of the calibration--test allocation, subject to the qualification on parameter selection below. The unmixing, the principal component analysis of the CNN and the feature windows use all the pixels of the image, test pixels included, but they use no label and are computed before the split. The SACP score of a pixel depends on the scores of its neighbors in $\mathcal{R}$, which is the same set whatever the role of each pixel. The groups of \umm{} depend on the image only, and those of \umcm{} on $\mathcal{T}$ only. On MUUFL Gulfport, the calibration parameters were selected on other splits of the same labeled pixels (Section~\ref{sec:setup} of the article), as discussed below.

\emph{Ties and fluctuations.} A class enters the set when its score is lower than or equal to the threshold, so ties are resolved in favor of inclusion, which is conservative. Since the scores of a random forest take discrete values, ties are frequent, and the usual upper bound $1 - \alpha + 1/(n_c+1)$ on the coverage does not apply. The coverage of one split fluctuates around the guaranteed level, all the more as the calibration group is small.

\emph{Small calibration groups.} When a calibration group contains fewer than $\lceil 1/\alpha \rceil - 1$ calibration pixels, its threshold is $+\infty$, the corresponding class enters the set of every test pixel of the calibration group, and the guarantee holds trivially without carrying any information. This is the main practical limit of \umcm{} and of any class-wise calibration, observed on our subset of Houston 2018 (Section~\ref{S-sec:other}). It depends on the number of labeled pixels, and it disappears at $\alpha = 0.10$ when all the labeled pixels of this scene are used (Section~\ref{S-sec:fullh18}).

\section{Details of the Protocol}
\label{S-app:protocol}
\emph{Spatial blocks.} The blocks of Section~\ref{sec:protocol} of the article are defined by a fixed grid aligned on the upper left corner of the image. Only the blocks that contain labeled pixels are used, that is, 117 blocks on MUUFL Gulfport, 121 on Trento, 469 on Houston 2013 and 2100 on Houston 2018. For each split, these blocks are randomly permuted. The training and calibration sets are then randomly subsampled to 5\% and 10\% of the labeled pixels, as in the random protocol. With disjoint training blocks, two sevenths of the pixels outside the training blocks are drawn as calibration candidates, the candidates removed by the subsampling are discarded, and the other pixels form the test set. When all sets are disjoint, the test set contains all the pixels of the test blocks. There is no buffer zone between blocks. Labels are never shared between sets, but the inputs of a pixel close to a border include pixels of neighboring blocks, up to 4 pixels for the patches of the CNN, 2 pixels for the local means of the abundances, and several tens of pixels for the LiDAR features, whose terrain estimate uses windows of $41 \times 41$ pixels. This overlap may reduce the observed effect of spatial separation, and the effect of a buffer zone was not measured.

\emph{Deep network.} The first branch of the CNN processes the 20 principal components of the HSI with two convolutional blocks of 32 and 64 filters, and the second branch processes the LiDAR rasters with two blocks of 16 and 32 filters. Each block is a $3 \times 3$ convolution followed by batch normalization and a rectified linear unit. The two feature maps are concatenated and passed to a fusion block of 64 filters, global average pooling, dropout and a linear layer. The network is trained for 60 epochs with AdamW, a one-cycle learning rate schedule, and random rotations and flips. Under random sampling, the $9 \times 9$ patches of test pixels overlap those of neighboring training pixels, which is the usual protocol for this kind of network and favors its accuracy \citep{liang2017sampling}. Section~\ref{sec:spatial} of the article therefore also evaluates the CNN with spatially disjoint blocks.

\emph{SACP.} SACP is computed with the aggregation rule of the public implementation of its authors\footnote{\url{https://github.com/J4ckLiu/SACP}, file \texttt{libs/sacp.py}, commit \texttt{54d9b24}.}, with their default settings: randomized APS base score, one aggregation step and a weight of 0.5. The score of each class at a calibration or test pixel is averaged with the mean score of the same class over those of its eight neighbors that are calibration or test pixels. We ported this rule to our pipeline and verified on random inputs that the port reproduces the original loop to machine precision. Two differences with the original experiments remain. A pixel without any calibration or test neighbor keeps its base score, a case that the public code does not handle and that occurs in our sparse subset of Houston 2018. The scores are computed from our classifiers, without the temperature scaling and the networks used by the authors. We also evaluated a variant in which the neighborhood includes all neighboring pixels, labeled or not. On MUUFL Gulfport, Trento and Houston 2013, the two variants agree within 0.01 for the set size and within 0.002 for the entropy gap. On Houston 2018, the variant with all neighbors gives smaller sets (1.35 against 1.56 with the RF and 1.03 against 1.09 with the CNN), because it is not limited by the sparsity of the labeled pixels. All tables and figures report the rule of the authors.

\emph{Selection of the parameters.} The calibration parameters were selected on ten development splits of MUUFL Gulfport, drawn with the seeds 100 to 109, among $G \in \{4, 8\}$ and $(G_{\max}, n_{\min}) \in \{(2, 50), (4, 50), (4, 100), (8, 100)\}$. On the same splits we also tried, and did not retain, a taxonomy based on the dominant endmember and smooth thresholds obtained by quantile regression of the score on the entropy. The reported results use the seeds 0 to 29. The development and evaluation splits use different seeds but the same labeled population. Overlap of the fixed labeled population between development and evaluation splits does not by itself invalidate the guarantee, because the selected parameters then depend only on this population and on allocations drawn independently of the evaluation allocations. To rule out any influence of the reported splits on this selection, we repeated the MUUFL Gulfport experiment on 30 new splits (seeds 200 to 229), never used before, with the parameters frozen at their selected values (Table~\ref{S-tab:fresh}). The mean overall accuracy is 92.4\% in both cases. Coverage, set size, entropy gap and worst-class coverage differ by at most 0.025, and the entropy gap of \umm{} and \umcm{} remains about three times smaller than that of the standard predictor. The theoretical guarantee applies to these new splits under the stated sampling assumptions. The comparable empirical results support the robustness of the reported MUUFL Gulfport findings to the choice of evaluation splits. The unmixing solution is selected among ten runs of VCA by its reconstruction error on up to 5000 randomly selected pixels. For larger images, VCA uses a random subset of 200\,000 pixels. This criterion uses no label and is computed once per scene before any split, so it is independent of the evaluation.

\begin{table}[t]
\centering
\caption{Check of the Parameter Selection on MUUFL Gulfport}
\label{S-tab:fresh}
\footnotesize
\setlength{\tabcolsep}{3pt}
\begin{tabular}{lcccccccc}
\toprule
 & \multicolumn{2}{c}{Coverage} & \multicolumn{2}{c}{Size} & \multicolumn{2}{c}{Entropy gap} & \multicolumn{2}{c}{Worst class} \\
\cmidrule(lr){2-3}\cmidrule(lr){4-5}\cmidrule(lr){6-7}\cmidrule(lr){8-9}
 & Rep. & New & Rep. & New & Rep. & New & Rep. & New \\
\midrule
Standard & 0.901 & 0.902 & 0.955 & 0.955 & 0.043 & 0.043 & 0.018 & 0.013 \\
Class-wise & 0.902 & 0.902 & 1.150 & 1.172 & 0.037 & 0.037 & 0.856 & 0.848 \\
\umm{} & 0.902 & 0.902 & 0.972 & 0.972 & 0.014 & 0.014 & 0.085 & 0.079 \\
\umcm{} & 0.903 & 0.903 & 1.179 & 1.199 & 0.015 & 0.014 & 0.854 & 0.848 \\
\bottomrule
\end{tabular}
\tabnote{RF on ABU+LID, LAC score, 90\% target coverage, parameters frozen. Rep.: 30 reported splits (seeds 0 to 29). New: 30 new splits (seeds 200 to 229). Worst class: coverage of the least covered class with at least 20 test pixels. Means over the splits.}
\end{table}

\emph{Ratio intervals.} For the ratio of two mean gaps, the interval is a percentile bootstrap interval obtained by resampling the splits with replacement 5000 times. The same resampled splits are used for the two predictors, which preserves their pairing.

\section{Scene, Accuracy and Complete Comparison of the Conformal Predictors}
\label{S-sec:full}
This section provides the complete results supporting Tables~\ref{tab:conformal} and~\ref{tab:scenes} of the article, together with the classifier accuracy comparison (Table~\ref{S-tab:accuracy}).

\begin{figure*}[t]
\centering
\includegraphics[width=0.9\textwidth]{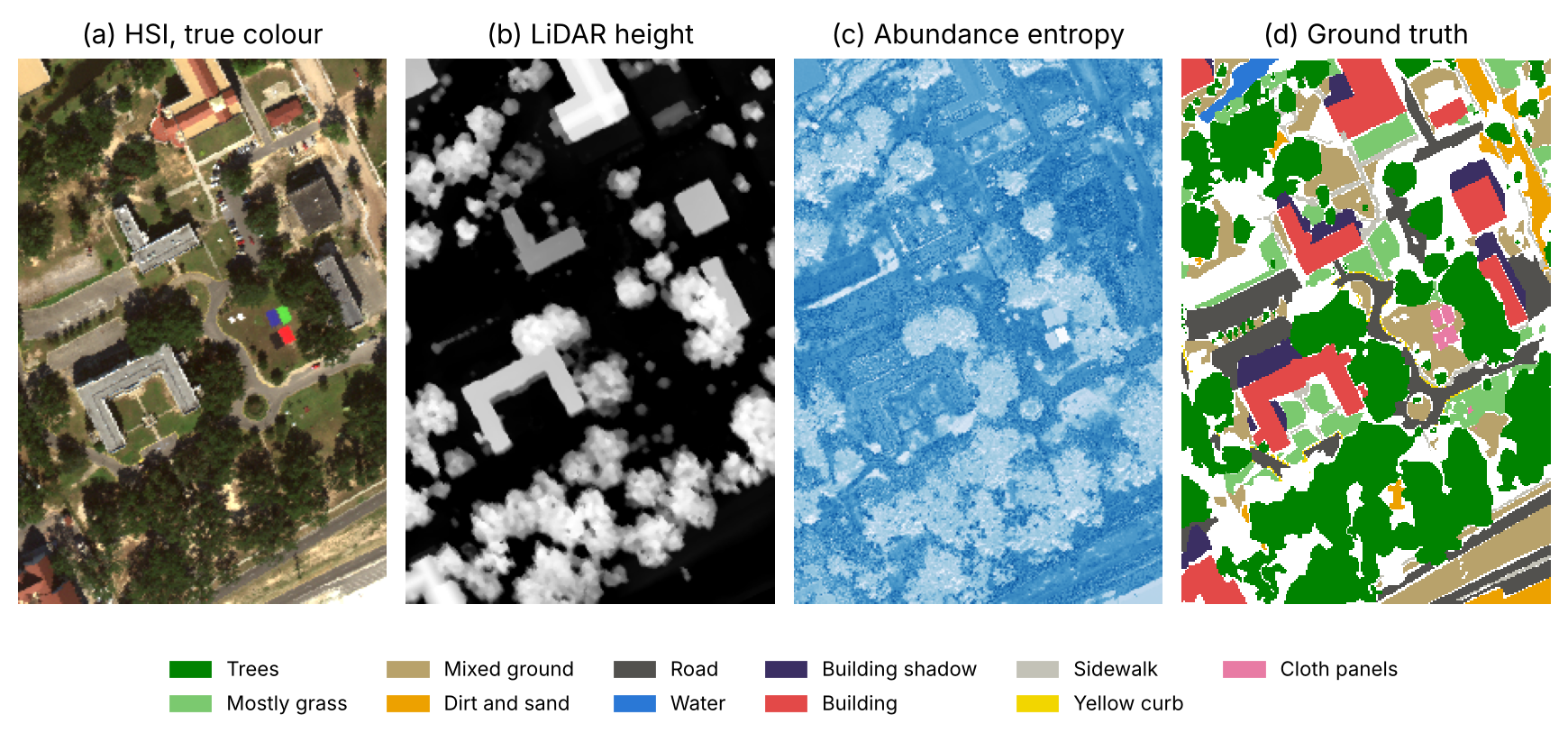}
\caption{MUUFL Gulfport scene. (a) True-color composite of the HSI. (b) Height above ground derived from the first LiDAR elevation raster. (c) Abundance entropy of each pixel. (d) Scene labels.}
\label{S-fig:data}
\end{figure*}

\subsection{Accuracy of the Feature Sets}
\label{S-sec:acc}
Table~\ref{S-tab:accuracy} reports the overall accuracy (OA) of the six feature sets with the RF and the SVM, and that of the CNN. Adding LiDAR features improves every hyperspectral representation, for instance by 2.9 to 3.9 points with the RF on MUUFL Gulfport. With the RF, the fusion of abundances and LiDAR is more accurate than the fusion of spectra and LiDAR on the four scenes, by 0.9 to 2.5 points. With the SVM, the two fusions are equivalent on MUUFL Gulfport and Trento, whereas the spectra perform better on Houston 2013 and Houston 2018, by 1.3 and 3.1 points. The abundances are therefore a compact substitute for the spectra rather than a uniformly better one. As expected, the CNN is the most accurate classifier on the four scenes, by 0.4 to 3.9 points over the best shallow model. The fused representation also yields smaller prediction sets. With \umcm{} on MUUFL Gulfport, the sets contain 1.81 classes on average with the spectra alone, 1.37 with HSI+LID and 1.18 with ABU+LID, a reduction of 35\%, and the reduction reaches 27\% on Houston 2013 (Table~\ref{S-tab:fusion} in Section~\ref{S-app:more}).

\begin{table}[t]
\centering
\caption{Overall Accuracy}
\label{S-tab:accuracy}
\setlength{\tabcolsep}{1.4pt}
\footnotesize
\begin{tabular}{llcccc}
\toprule
 Classifier & Features & MUUFL & Trento & Houston 13 & Houston 18 \\
\midrule
\multirow{6}{*}{RF}
 & HSI & 86.87\,{\tiny$\pm$0.30} & 96.52\,{\tiny$\pm$0.27} & 89.28\,{\tiny$\pm$0.52} & 76.76\,{\tiny$\pm$0.41} \\
 & ABU & 89.55\,{\tiny$\pm$0.27} & 97.69\,{\tiny$\pm$0.18} & 89.95\,{\tiny$\pm$0.66} & 77.87\,{\tiny$\pm$0.39} \\
 & LID & 82.37\,{\tiny$\pm$0.34} & 97.13\,{\tiny$\pm$0.22} & 76.98\,{\tiny$\pm$1.09} & 66.30\,{\tiny$\pm$0.40} \\
 & HSI+LID & 90.76\,{\tiny$\pm$0.35} & 98.52\,{\tiny$\pm$0.14} & 94.22\,{\tiny$\pm$0.64} & 83.79\,{\tiny$\pm$0.42} \\
 & \textbf{ABU+LID (ours)} & 92.42\,{\tiny$\pm$0.21} & 99.38\,{\tiny$\pm$0.09} & 96.69\,{\tiny$\pm$0.42} & 85.56\,{\tiny$\pm$0.32} \\
 & HSI+ABU+LID & 91.47\,{\tiny$\pm$0.33} & 98.91\,{\tiny$\pm$0.10} & 95.11\,{\tiny$\pm$0.60} & 85.25\,{\tiny$\pm$0.31} \\
\midrule
\multirow{6}{*}{SVM}
 & HSI & 90.33\,{\tiny$\pm$0.19} & 97.40\,{\tiny$\pm$0.33} & 93.67\,{\tiny$\pm$0.61} & 84.45\,{\tiny$\pm$0.48} \\
 & ABU & 89.10\,{\tiny$\pm$0.34} & 97.02\,{\tiny$\pm$0.24} & 89.51\,{\tiny$\pm$0.85} & 79.36\,{\tiny$\pm$0.53} \\
 & LID & 75.57\,{\tiny$\pm$0.34} & 94.83\,{\tiny$\pm$0.26} & 56.30\,{\tiny$\pm$1.57} & 61.56\,{\tiny$\pm$0.94} \\
 & HSI+LID & 91.98\,{\tiny$\pm$0.22} & 99.26\,{\tiny$\pm$0.14} & 96.58\,{\tiny$\pm$0.44} & 87.21\,{\tiny$\pm$0.45} \\
 & \textbf{ABU+LID (ours)} & 92.10\,{\tiny$\pm$0.26} & 99.38\,{\tiny$\pm$0.08} & 95.24\,{\tiny$\pm$0.64} & 84.16\,{\tiny$\pm$0.77} \\
 & HSI+ABU+LID & 92.44\,{\tiny$\pm$0.18} & 99.42\,{\tiny$\pm$0.08} & 96.63\,{\tiny$\pm$0.52} & 87.35\,{\tiny$\pm$0.68} \\
\midrule
CNN & Patches & 93.93\,{\tiny$\pm$0.20} & 99.78\,{\tiny$\pm$0.05} & 98.70\,{\tiny$\pm$0.28} & 91.28\,{\tiny$\pm$0.14} \\
\bottomrule
\end{tabular}
\tabnote{In percent, mean $\pm$ standard deviation over 20 random splits (10 for the CNN and on Houston 2018). RF: random forest. SVM: support vector machine. CNN: two-branch convolutional network trained on patches. ABU+LID: proposed fusion of abundances and LiDAR features. HSI+LID: conventional fusion of spectra and LiDAR features.}
\end{table}

\subsection{Coverage of Standard and Unmixing-Informed Calibration}
\label{S-sec:cond}
Table~\ref{S-tab:conformal} compares the conformal predictors on MUUFL Gulfport, for the RF trained on ABU+LID at $\alpha = 0.10$. All of them reach the target coverage on average, between 0.899 and 0.903, but they differ in every other respect.

\begin{table*}[t]
\centering
\caption{Conformal Predictors on MUUFL Gulfport}
\label{S-tab:conformal}
\footnotesize
\setlength{\tabcolsep}{3pt}
\begin{tabular}{llcccccccc}
\toprule
Score & Calibration & Coverage & Mean size & Median size & Entropy gap & Worst group & Class gap & Worst class & Block gap \\
\midrule
LAC & Marginal & 0.901 & 0.955 & 0.954 & 0.043 & 0.828 & 0.183 & 0.018 & 0.066 \\
APS & Marginal & 0.901 & 1.313 & 1.312 & 0.017 & 0.867 & 0.047 & 0.626 & 0.025 \\
RAPS & Marginal & 0.899 & 1.269 & 1.270 & 0.017 & 0.868 & 0.050 & 0.582 & 0.025 \\
SACP & Marginal & 0.901 & 1.061 & 1.061 & 0.009 & 0.883 & 0.094 & 0.231 & 0.033 \\
LAC & Class & 0.902 & 1.150 & 1.051 & 0.037 & 0.822 & 0.022 & 0.856 & 0.052 \\
APS & Class & 0.901 & 1.434 & 1.340 & 0.015 & 0.873 & 0.022 & 0.850 & 0.023 \\
\midrule
LAC & \umm{} (ours) & 0.902 & 0.972 & 0.973 & 0.014 & 0.874 & 0.189 & 0.085 & 0.060 \\
LAC & \umcm{} (ours) & 0.903 & 1.179 & 1.083 & 0.015 & 0.872 & 0.023 & 0.854 & 0.047 \\
APS & \umcm{} (ours) & 0.903 & 1.459 & 1.365 & 0.009 & 0.886 & 0.022 & 0.851 & 0.020 \\
SACP & \umcm{} (ours) & 0.903 & 1.226 & 1.160 & 0.009 & 0.887 & 0.023 & 0.847 & 0.027 \\
\bottomrule
\end{tabular}
\tabnote{RF on ABU+LID, $\alpha = 0.10$, means over 30 splits of per-split metrics. Gaps are mean absolute deviations from 0.90. Lower is better for sizes and gaps.}
\end{table*}

\emph{Coverage imbalance under standard calibration.} LAC with standard calibration gives the smallest sets, with 0.955 classes on average, but its coverage is far from uniform (Fig.~\ref{fig:intro} of the article). It reaches 0.95 to 0.97 for the 30\% purest pixels and falls to 0.83 among the most mixed ones, and across classes it ranges from 0.98 for trees to 0.44 for sidewalk and 0.02 for yellow curb. The target of 90\% is thus met by over-covering the pure pixels of frequent classes at the expense of mixed pixels and rare classes.

\emph{Entropy groups improve coverage balance.} \umm{} divides the entropy gap by three, from 0.043 to 0.014, and raises the coverage of the worst group of pixels from 0.828 to 0.874, with sets that are only 1.8\% larger. It does not address the classes, however, since yellow curb remains covered at 0.09 and the coverage of the cloth panels even decreases from 0.80 to 0.54. Class-conditional calibration has the opposite effect, as it covers every class between 0.90 and 0.93 on average but leaves the entropy gap almost unchanged (0.037).

\begin{figure}[t]
\centering
\includegraphics[width=\columnwidth]{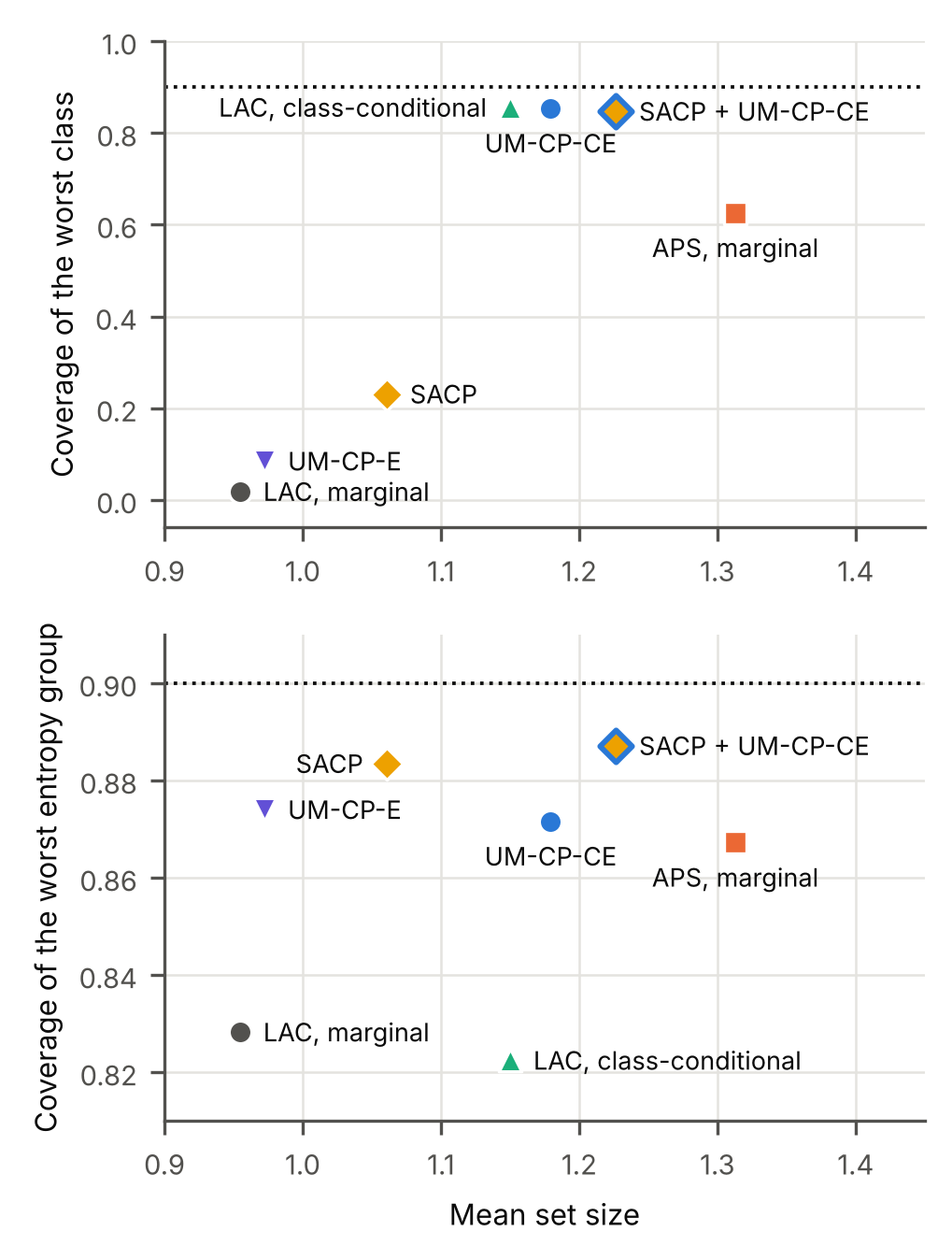}
\caption{Mean set size against the coverage of the worst class (top) and of the worst of the ten groups of pixels sorted by abundance entropy (bottom), on MUUFL Gulfport at $\alpha = 0.10$ (RF on ABU+LID, means over 30 splits). For these worst cases, a higher coverage is better up to the target (dotted lines), and the best predictors are at the top left. SACP + UM-CP-CE is the SACP score calibrated within the groups of UM-CP-CE.}
\label{S-fig:tradeoff}
\end{figure}

\emph{\umcm{} balances coverage along both dimensions.} Every class is covered between 0.90 and 0.93 on average, and the entropy gap falls to 0.015. The sets contain 1.179 classes, against 1.150 with class-conditional calibration, and they remain 10\% smaller than those of standard APS and 18\% smaller than those of class-conditional APS, which are the usual choices when a more balanced coverage is needed (Fig.~\ref{S-fig:tradeoff}).

\emph{SACP is complementary.} Its spatial aggregation gives the lowest entropy gap (0.009) with sets of 1.061 classes, but it covers rare classes poorly, at 0.23 for yellow curb. Calibrating the SACP score within the groups of \umcm{} combines both advantages (Fig.~\ref{S-fig:tradeoff}). The entropy gap stays at 0.009, the class gap falls to 0.023 and the spatial homogeneity of the coverage is preserved, with sets of 1.226 classes instead of 1.061.

\emph{Rare classes set the cost of class-wise guarantees.} In 3 of the 30 splits, the threshold of yellow curb is infinite or equal to the maximum score, so that this class enters every set, and this happens in 13 splits at $\alpha = 0.05$. Section~\ref{S-app:more} details these cases and shows that the same pattern is observed with the SVM.

\subsection{Generalization to Other Scenes and to a Deep Network}
\label{S-sec:other}
Table~\ref{S-tab:scenes} and Fig.~\ref{fig:scenes} of the article report the main predictors on the four scenes for the RF and the CNN, with the parameters selected on MUUFL Gulfport.

\begin{table*}[t]
\centering
\caption{Conformal Predictors on the Four Scenes}
\label{S-tab:scenes}
\setlength{\tabcolsep}{5pt}
\begin{tabular}{llcccccccc}
\toprule
 & & \multicolumn{4}{c}{Random forest} & \multicolumn{4}{c}{Two-branch CNN} \\
\cmidrule(lr){3-6}\cmidrule(lr){7-10}
Scene & Predictor & Size & Ent. & Cls. & Worst & Size & Ent. & Cls. & Worst \\
\midrule
\multirow{7}{*}{MUUFL Gulfport}
 & LAC marginal & 0.955 & 0.043 & 0.183 & 0.018 & 0.932 & 0.041 & 0.178 & 0.000 \\
 & APS marginal & 1.313 & 0.017 & 0.047 & 0.626 & 1.072 & 0.007 & 0.076 & 0.356 \\
 & SACP & 1.061 & 0.009 & 0.094 & 0.231 & 0.986 & 0.014 & 0.123 & 0.056 \\
 & LAC class & 1.150 & 0.037 & 0.022 & 0.856 & 1.277 & 0.024 & 0.022 & 0.839 \\
 & APS class & 1.434 & 0.015 & 0.022 & 0.850 & 1.411 & 0.006 & 0.025 & 0.823 \\
 & \umm{} (ours) & 0.972 & 0.014 & 0.189 & 0.085 & 0.945 & 0.013 & 0.176 & 0.011 \\
 & \umcm{} (ours) & 1.179 & 0.015 & 0.023 & 0.854 & 1.291 & 0.012 & 0.022 & 0.840 \\
\midrule
\multirow{7}{*}{Trento}
 & LAC marginal & 0.902 & 0.033 & 0.182 & 0.132 & 0.903 & 0.034 & 0.116 & 0.498 \\
 & APS marginal & 0.955 & 0.007 & 0.022 & 0.890 & 0.903 & 0.006 & 0.008 & 0.885 \\
 & SACP & 0.910 & 0.008 & 0.022 & 0.890 & 0.900 & 0.008 & 0.012 & 0.872 \\
 & LAC class & 0.906 & 0.015 & 0.016 & 0.874 & 0.904 & 0.012 & 0.017 & 0.881 \\
 & APS class & 0.950 & 0.007 & 0.014 & 0.882 & 0.904 & 0.007 & 0.014 & 0.875 \\
 & \umm{} (ours) & 0.904 & 0.013 & 0.160 & 0.178 & 0.903 & 0.014 & 0.096 & 0.534 \\
 & \umcm{} (ours) & 0.908 & 0.013 & 0.017 & 0.873 & 0.906 & 0.012 & 0.017 & 0.881 \\
\midrule
\multirow{7}{*}{Houston 2013}
 & LAC marginal & 0.914 & 0.024 & 0.081 & 0.488 & 0.903 & 0.025 & 0.053 & 0.676 \\
 & APS marginal & 1.253 & 0.022 & 0.034 & 0.821 & 0.953 & 0.010 & 0.013 & 0.872 \\
 & SACP & 0.986 & 0.024 & 0.035 & 0.802 & 0.918 & 0.010 & 0.018 & 0.852 \\
 & LAC class & 0.927 & 0.024 & 0.027 & 0.839 & 0.909 & 0.020 & 0.025 & 0.847 \\
 & APS class & 1.249 & 0.016 & 0.027 & 0.844 & 0.968 & 0.014 & 0.026 & 0.850 \\
 & \umm{} (ours) & 0.918 & 0.021 & 0.082 & 0.501 & 0.909 & 0.018 & 0.050 & 0.683 \\
 & \umcm{} (ours) & 0.927 & 0.024 & 0.027 & 0.839 & 0.909 & 0.020 & 0.025 & 0.847 \\
\midrule
\multirow{7}{*}{Houston 2018}
 & LAC marginal & 1.148 & 0.025 & 0.191 & 0.018 & 0.974 & 0.023 & 0.162 & 0.000 \\
 & APS marginal & 1.772 & 0.010 & 0.119 & 0.081 & 1.142 & 0.006 & 0.101 & 0.080 \\
 & SACP & 1.556 & 0.007 & 0.120 & 0.073 & 1.088 & 0.008 & 0.112 & 0.052 \\
 & LAC class & 5.228 & 0.017 & 0.033 & 0.856 & 4.209 & 0.013 & 0.031 & 0.837 \\
 & APS class & 5.475 & 0.008 & 0.035 & 0.833 & 4.355 & 0.005 & 0.031 & 0.851 \\
 & \umm{} (ours) & 1.167 & 0.010 & 0.191 & 0.008 & 0.984 & 0.011 & 0.160 & 0.004 \\
 & \umcm{} (ours) & 5.247 & 0.012 & 0.034 & 0.858 & 4.223 & 0.011 & 0.031 & 0.835 \\
\bottomrule
\end{tabular}
\tabnote{RF on ABU+LID and two-branch CNN, $\alpha = 0.10$, means over the splits of per-split metrics. Size: mean set size. Ent.: entropy gap. Cls.: class gap. Worst: coverage of the worst class. APS: adaptive prediction sets~\citep{romano2020classification}. On Houston 2018, the class-wise rows include classes with an infinite threshold (three) or a threshold equal to the maximum score (one, LAC with the RF). These classes enter every set, hence set sizes above four (Section~\ref{S-sec:other}).}
\end{table*}

\emph{Coverage imbalance with a more accurate classifier.} On MUUFL Gulfport, the CNN is 1.5 points more accurate than the RF, but its standard sets are just as unbalanced, with an entropy gap of 0.041 and a coverage of zero for yellow curb. \umm{} reduces the entropy gap to 0.013, and \umcm{} brings the class gap from 0.178 to 0.022. On Houston 2018, the CNN gains 5.7 points of accuracy over the RF and still leaves one class uncovered. These results show that higher classification accuracy alone does not eliminate coverage imbalance under standard calibration.

\emph{Entropy groups.} The reduction of the entropy gap by \umm{} is significant on the four scenes and for both classifiers (Wilcoxon test, $p < 0.01$, except for the CNN on Houston 2013, where $p = 0.02$), with sets that are at most 2\% larger. Its magnitude depends on the scene. The gap decreases by 0.028 to 0.030 on MUUFL Gulfport, by 0.020 on Trento, by 0.013 to 0.016 on Houston 2018, and by only 0.003 to 0.007 on Houston 2013 (Table~\ref{S-tab:paired} in Section~\ref{S-app:more}). On the first three scenes, standard calibration covers the most mixed pixels at 0.81 to 0.87, and \umm{} brings them back to the target (Fig.~\ref{fig:scenes} of the article). On Houston 2013, the coverage of standard calibration does not decrease with the entropy, and the improvement is correspondingly smaller (see the diagnostic analysis in Section~\ref{sec:why} of the article).

\emph{Calibration or adaptive score.} The comparison with adaptive and spatial scores is a trade-off (Fig.~\ref{S-fig:scorecal} in Section~\ref{S-app:more}). Over the eight configurations of Table~\ref{S-tab:scenes}, \umm{} gives sets that are smaller than or equal to those of SACP in seven, by up to 25\%, whereas SACP gives a lower entropy gap in six, by 0.003 to 0.008. The balance of SACP is observed rather than guaranteed, and on Houston 2013 it covers the purest tenth of the pixels at only 0.84 with the RF, whereas \umm{} keeps every group between 0.88 and 0.93 (Fig.~\ref{fig:scenes} of the article). The comparison with APS depends on the classifier. With the RF, whose probabilities are coarse, \umm{} reaches the entropy gap of standard APS on MUUFL Gulfport, Houston 2013 and Houston 2018 with sets that are 26\%, 27\% and 34\% smaller. With the CNN, whose probabilities are better calibrated, standard APS is better balanced than \umm{} on the four scenes, with sets 0\% to 16\% larger. Balancing the coverage through the calibration rather than through the score is therefore most useful when the probabilities of the classifier are coarse, and the two mechanisms can be combined, since entropy groups reduce the entropy gap of APS and RAPS on MUUFL Gulfport from 0.017 to 0.009 and 0.010 without enlarging the sets.

\emph{Class-wise guarantees.} Standard calibration leaves some classes under-covered on the four scenes, with a worst class covered at 0.02 to 0.49 with the RF and at 0.00 to 0.68 with the CNN (Table~\ref{S-tab:scenes}). With \umcm{}, the mean coverage of every class that receives a regular threshold lies between 0.87 and 0.95 on the four scenes. The cost of this guarantee depends on the rarest classes. It is negligible on Trento and Houston 2013, where the sets grow by at most 1.4\%, and moderate on MUUFL Gulfport, where they grow by 20\% to 24\% with the RF. It becomes prohibitive on our subset of Houston 2018, where three or four classes have too few calibration or training pixels and enter every set. This limitation stems from the subsampling of the labeled pixels, since with all the labeled pixels of Houston 2018, \umcm{} gives sets of 1.25 classes and covers its worst class at 0.84, against 0.04 for standard calibration (Section~\ref{S-sec:fullh18}). Drawing the calibration set class by class (Corollary~\ref{S-cor:stratified}) further reduces the cost, for instance from 1.179 to 1.087 classes on MUUFL Gulfport (Section~\ref{S-app:more}).

\section{Additional Results}
\label{S-app:more}
\begin{figure*}[t]
\centering
\includegraphics[width=\textwidth]{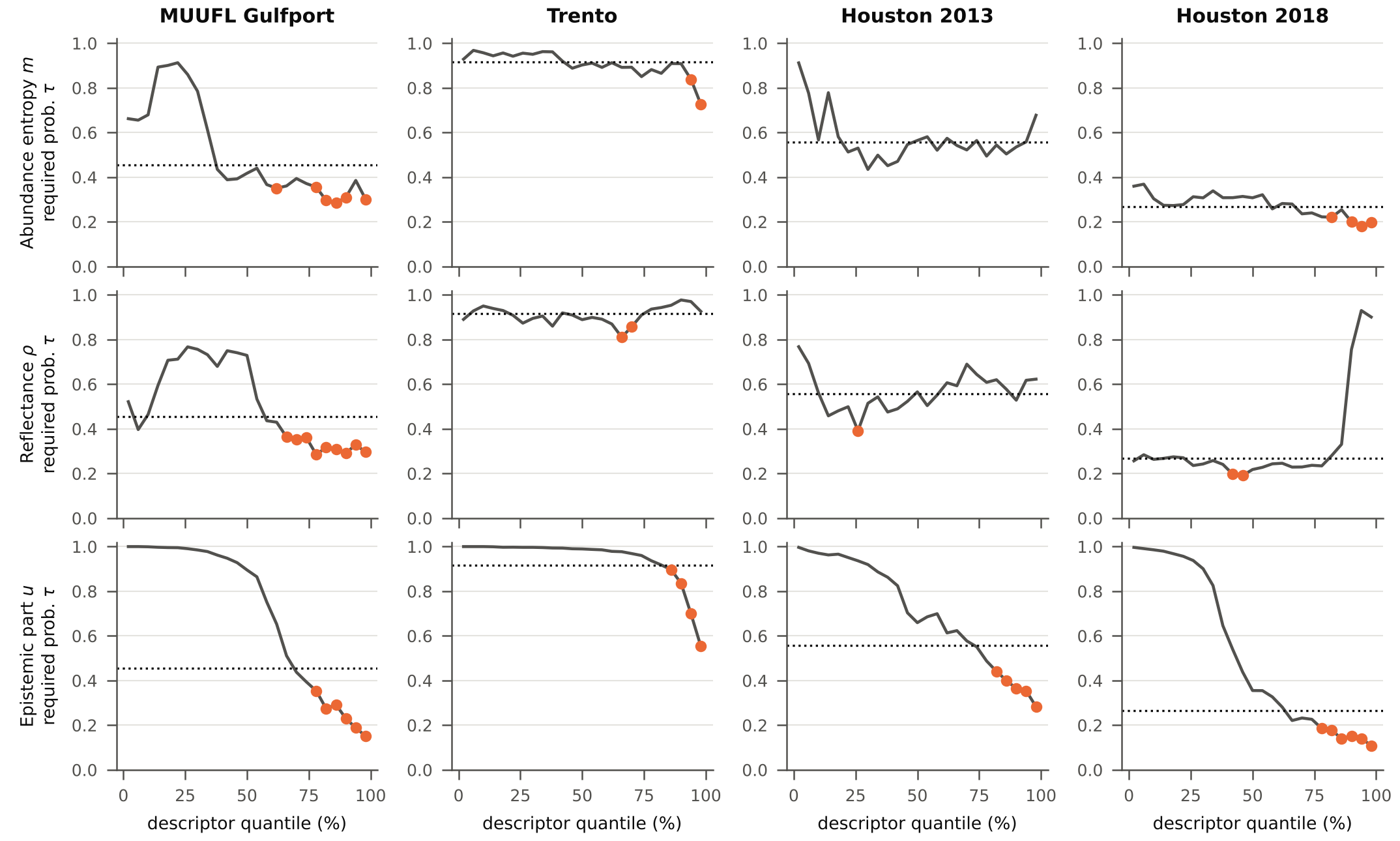}
\caption{Original absolute difficulty curves corresponding to the diagnostic strengths in Fig.~\ref{fig:levels} of the article. Required probability $\tau_d$ along abundance entropy (top), brightness (middle), and ensemble disagreement (bottom), for the four scenes (RF on ABU+LID, 90\% target coverage, means over the first five splits). Each curve is evaluated at 25 descriptor percentiles among labeled pixels, whereas the windows are built from calibration pixels. Dotted lines denote the pooled required probability, and orange markers identify values satisfying the bootstrap screen in at least three of the five splits.}
\label{S-fig:levels_absolute}
\end{figure*}

\emph{Houston 2018 subset.} The subset of 60\,000 labeled pixels is drawn uniformly at random and without stratification, with a fixed seed. The other labeled pixels are treated as unlabeled. Uniform sampling preserves the class proportions of the scene, which are very imbalanced (Table~\ref{S-tab:h18}). With 10\% of calibration pixels, water and unpaved parking lots never reach the nine pixels required for a finite class-wise threshold at $\alpha = 0.10$, and artificial turf reaches them in 1 of the 10 splits only. Water is absent from the training set in 4 of the 10 splits, and unpaved parking lots in 1 split.

\begin{table}[t]
\centering
\caption{Houston 2018: Labeled, Training and Calibration Pixels per Class}
\label{S-tab:h18}
\setlength{\tabcolsep}{2.5pt}
\scriptsize
\begin{tabular}{lrrcc}
\toprule
Class & Scene & Subset & Training & Calibration \\
\midrule
Healthy grass & 9\,799 & 1\,205 & 59 (53--81) & 121 (110--141) \\
Stressed grass & 32\,502 & 3\,838 & 197 (187--214) & 383 (368--397) \\
Artificial turf & 684 & 80 & 4.6 (1--8) & 6.5 (4--9) \\
Evergreen trees & 13\,595 & 1\,596 & 75 (62--97) & 157 (145--176) \\
Deciduous trees & 5\,021 & 598 & 30 (21--44) & 56 (46--66) \\
Bare earth & 4\,516 & 532 & 27 (16--37) & 49 (44--59) \\
Water & 266 & 33 & 1.1 (0--4) & 3.1 (1--5) \\
Residential buildings & 39\,772 & 4\,770 & 237 (201--254) & 471 (432--493) \\
Non-residential buildings & 223\,752 & 26\,514 & 1315 (1270--1338) & 2660 (2596--2707) \\
Roads & 45\,866 & 5\,446 & 273 (234--304) & 548 (498--569) \\
Sidewalks & 34\,029 & 4\,059 & 206 (179--230) & 415 (380--444) \\
Crosswalks & 1\,518 & 174 & 9.2 (6--11) & 19 (14--27) \\
Major thoroughfares & 46\,348 & 5\,543 & 278 (251--302) & 549 (529--580) \\
Highways & 9\,865 & 1\,217 & 61 (51--74) & 116 (102--138) \\
Railways & 6\,937 & 872 & 44 (32--56) & 83 (65--102) \\
Paved parking lots & 11\,500 & 1\,300 & 67 (56--82) & 133 (120--150) \\
Unpaved parking lots & 146 & 23 & 1.6 (0--3) & 2.6 (1--4) \\
Cars & 6\,547 & 782 & 41 (35--54) & 82 (74--91) \\
Trains & 5\,369 & 615 & 30 (19--40) & 66 (46--78) \\
Stadium seats & 6\,824 & 803 & 43 (30--49) & 81 (74--95) \\
\bottomrule
\end{tabular}
\tabnote{Number of labeled pixels per class in the scene and in the subset, and number of training and calibration pixels over the 10 splits (mean and range).}
\end{table}

\emph{Number of endmembers.} We checked our implementation of HySime \citep{bioucas2008hyperspectral} on synthetic data of known dimension before applying it to the four scenes. On MUUFL Gulfport, the accuracy and the effect of the entropy groups are stable for $p$ between 6 and 20 (Section~\ref{S-sec:sens}). On Houston 2013, the scene where the entropy groups bring the least, using $p = 23$ increases the accuracy of ABU+LID with the RF from 96.6\% to 97.8\% (30 splits). The error rate still does not vary with the entropy (2.1\% to 2.3\% across its quartiles), and \umm{} reduces the entropy gap from 0.030 to 0.018, against 0.024 to 0.021 with $p = 10$. The conclusions for this scene are therefore not due to the choice of $p$.

\subsection{All Predictors on MUUFL Gulfport}
\begin{figure*}[t]
\centering
\includegraphics[width=0.92\textwidth]{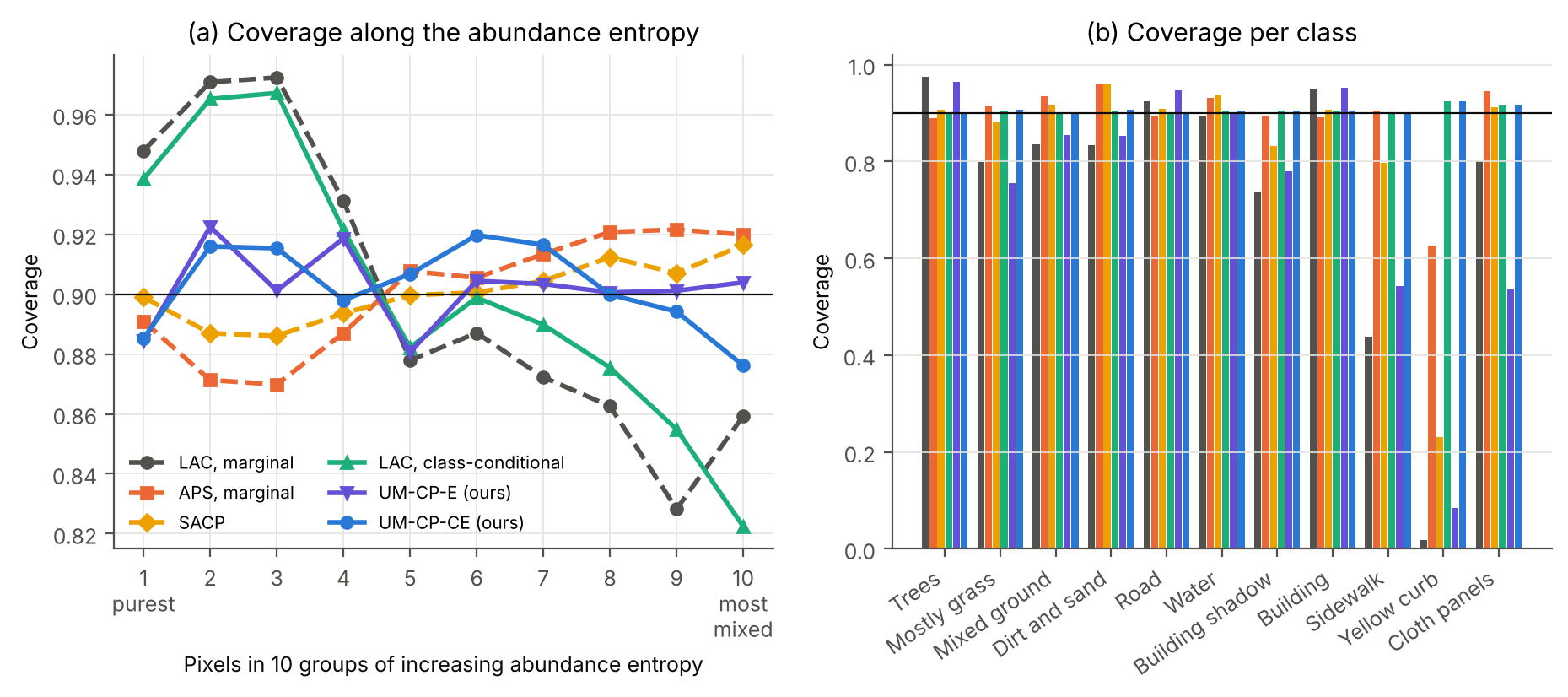}
\caption{Conditional coverage on MUUFL Gulfport at $\alpha = 0.10$ (ABU+LID, random forest, mean over 30 splits). (a) Coverage of the ten groups of pixels sorted by abundance entropy. (b) Coverage per class, with the same colors as in (a). The horizontal line is the target.}
\label{S-fig:conditional}
\end{figure*}

Fig.~\ref{S-fig:conditional} gives the coverage of the ten groups of pixels sorted by entropy and of each class for all the predictors of Table~\ref{S-tab:conformal}. With the SVM at $\alpha = 0.10$, the entropy gap is 0.042 for standard LAC, 0.014 for \umm{} and 0.014 for \umcm{}, with mean sizes of 0.958, 0.975 and 1.152, and the worst class is covered at 0.21 by standard LAC and at 0.86 by \umcm{}. The thin yellow curb class is recognized less often from the abundances than from the spectra (8\% of its pixels with ABU+LID and the RF, against 23\% with HSI+LID).

The mean size of the class-wise calibrations of LAC and APS on MUUFL Gulfport has a large standard deviation, about 0.29, and their median is clearly lower than their mean. In 3 of the 30 splits, the threshold of yellow curb, calibrated on 19 pixels on average, is infinite (1 split) or equal to the maximum score (2 splits). At $\alpha = 0.05$, at least 19 calibration pixels per calibration group are required, yellow curb has fewer in 13 of the 30 splits, and the mean size of \umcm{} rises to 1.81 (median 1.47), against 1.08 for standard LAC and 1.10 for \umm{}. At this level \umm{} still divides the entropy gap by three (0.007 against 0.021).

\subsection{Sensitivity Analysis}
\label{S-sec:sens}
\begin{figure*}[t]
\centering
\includegraphics[width=0.92\textwidth]{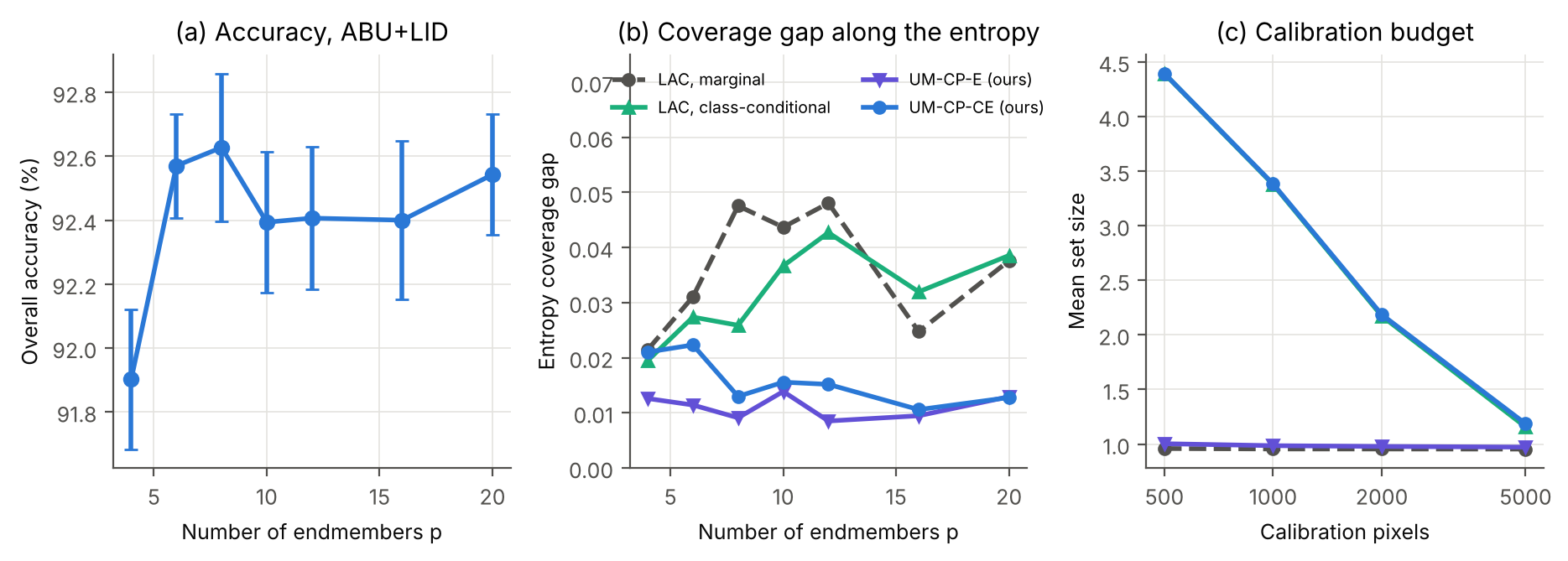}
\caption{Sensitivity analysis on MUUFL Gulfport at $\alpha = 0.10$. (a) Overall accuracy against the number of endmembers. (b) Entropy gap against the number of endmembers. (c) Mean set size against the number of calibration pixels. Means over 10 splits in (a) and (b) and over 30 splits in (c).}
\label{S-fig:sensitivity}
\end{figure*}

\emph{Number of endmembers.} The accuracy of ABU+LID on MUUFL Gulfport is stable between 92.4\% and 92.6\% for $p$ from 6 to 20 and is lower for $p = 4$ (91.9\%, Fig.~\ref{S-fig:sensitivity}a). For every value of $p$, the entropy gap of standard LAC lies between 0.021 and 0.048, and \umm{} brings it between 0.009 and 0.014 (Fig.~\ref{S-fig:sensitivity}b).

\emph{Number of groups.} For \umm{}, the entropy gap decreases from 0.034 with $G = 2$ to 0.021 with $G = 4$, 0.014 with $G = 8$ and 0.011 with $G = 16$, while the mean size stays between 0.966 and 0.976. For \umcm{}, the gap is 0.037, 0.028, 0.015 and 0.010 for $G_{\max} = 1$, 2, 4 and 8, with mean sizes of 1.150, 1.166, 1.179 and 1.183.

\emph{Calibration budget.} \umm{} remains usable with few calibration pixels. With 500 pixels, its sets contain 1.00 label and its entropy gap is 0.032, against 0.044 for standard LAC (Fig.~\ref{S-fig:sensitivity}c). Class-wise calibrations need far more data. At $\alpha = 0.10$, a calibration group needs at least 9 calibration pixels to obtain a finite threshold. Yellow curb represents 0.34\% of the labeled pixels, which corresponds to about 2600 randomly drawn calibration pixels. Below this budget, the mean set size exceeds two labels (4.4 with 500 pixels and 2.2 with 2000).

\subsection{Paired Comparisons}
Table~\ref{S-tab:paired} gives the paired differences between \umm{} and standard LAC on the four scenes. Expressed as a ratio of the mean gaps, the reduction of the entropy gap is 3.1 to 3.2 on MUUFL Gulfport, 2.5 on Trento, 2.2 to 2.7 on Houston 2018 and 1.2 to 1.4 on Houston 2013. The ratio is less stable than the difference when the gaps are small, as shown by its wider interval for the CNN on Houston 2013, and the differences should be preferred for comparison.

\begin{table*}[t]
\centering
\caption{Paired Comparison of the Entropy Gap}
\label{S-tab:paired}
\footnotesize
\setlength{\tabcolsep}{2pt}
\begin{tabular}{llccccc}
\toprule
 & & \multicolumn{4}{c}{Entropy gap} & Set size \\
\cmidrule(lr){3-6}\cmidrule(lr){7-7}
Scene & Classifier & Marginal LAC & \umm & Difference & Ratio & Difference \\
\midrule
MUUFL Gulfport & RF & 0.043 & 0.014 & $-0.030$ [$-0.031$, $-0.028$] & 3.15 [2.96, 3.36] & $+0.018$ [$0.016$, $0.020$] \\
 & CNN & 0.041 & 0.013 & $-0.028$ [$-0.031$, $-0.025$] & 3.11 [2.84, 3.41] & $+0.013$ [$0.010$, $0.016$] \\
Trento & RF & 0.033 & 0.013 & $-0.020$ [$-0.022$, $-0.017$] & 2.49 [2.26, 2.75] & $+0.002$ [$0.001$, $0.003$] \\
 & CNN & 0.034 & 0.014 & $-0.020$ [$-0.025$, $-0.016$] & 2.48 [2.13, 3.00] & $+0.000$ [$-0.002$, $0.002$] \\
Houston 2013 & RF & 0.024 & 0.021 & $-0.003$ [$-0.005$, $-0.001$] & 1.16 [1.07, 1.27] & $+0.004$ [$0.002$, $0.006$] \\
 & CNN & 0.025 & 0.018 & $-0.007$ [$-0.013$, $-0.002$] & 1.39 [1.15, 1.71] & $+0.006$ [$0.003$, $0.009$] \\
Houston 2018 & RF & 0.025 & 0.010 & $-0.016$ [$-0.018$, $-0.013$] & 2.65 [2.30, 3.11] & $+0.019$ [$0.013$, $0.025$] \\
 & CNN & 0.023 & 0.011 & $-0.013$ [$-0.014$, $-0.011$] & 2.19 [2.01, 2.39] & $+0.010$ [$0.006$, $0.014$] \\
\bottomrule
\end{tabular}
\tabnote{Marginal LAC versus \umm{} at $\alpha = 0.10$: paired difference with 95\% Student interval, ratio of the mean gaps with 95\% bootstrap interval, and paired difference of the mean set size. Intervals reflect the random sampling of labeled pixels within each scene (30 splits for the RF on the first three scenes, 10 otherwise), not the variability between scenes.}
\end{table*}

\subsection{Houston 2018}
\begin{figure*}[p]
\centering
\includegraphics[height=0.86\textheight]{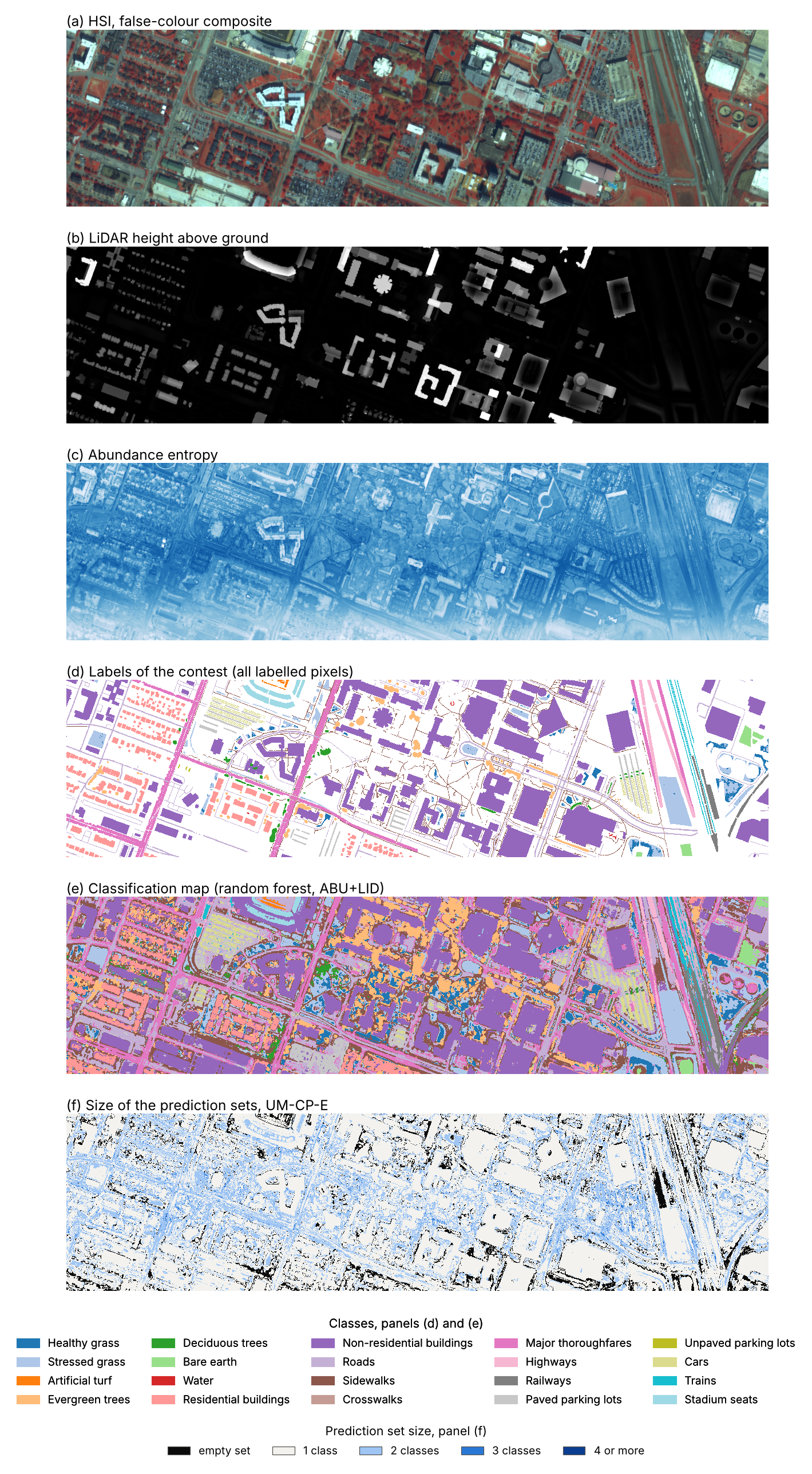}
\caption{Houston 2018 scene. (a) False-color composite of the HSI. (b) Height above ground derived from the LiDAR surface model. (c) Abundance entropy. (d) Labels of the contest. (e) Classification map of the random forest trained on ABU+LID for one split. (f) Size of the prediction sets of \umm{} at $\alpha = 0.10$ for the same split.}
\label{S-fig:h18}
\end{figure*}

Fig.~\ref{S-fig:h18} illustrates the result on Houston 2018. For the split shown, the test coverage of \umm{} is 0.90 with 1.16 labels on average, and the sets with two or more labels follow roads, sidewalks and the edges of buildings. The entropy map also shows a smooth gradient across the lower part of the image, which is not related to the land cover and indicates that the entropy is sensitive to acquisition conditions as well. On this scene, 43\% of the calibration and test pixels have no labeled neighbor, so the aggregation of SACP has little to average and the comparison is unfavorable to it.

\subsection{Class-Wise Calibration}
Three situations must be separated when a class is rare, because they have different consequences.
\begin{itemize}
\item \emph{Class absent from the training set.} The RF assigns it a zero probability, so its score is maximal for every pixel and it can enter a set only through one of the two cases below. On Houston 2018 this occurs for water in 4 splits and for unpaved parking lots in 1 split.
\item \emph{Infinite threshold.} The class has fewer than nine calibration pixels and is added to every set. On Houston 2018 this is the case of water and unpaved parking lots in the 10 splits and of artificial turf in 9 splits. On MUUFL Gulfport it occurs for yellow curb in 1 of the 30 splits.
\item \emph{Finite threshold equal to the maximum score.} The class has enough calibration pixels, but about 10\% or more of them receive a zero probability, and the class is again added to every set. With the RF this is the case of crosswalks on Houston 2018 in the 10 splits (19 calibration pixels on average) and of yellow curb on MUUFL Gulfport in 2 splits. It reflects a failure of the classifier on this class and not a lack of calibration data. With the CNN, whose probabilities are never exactly zero, the threshold of crosswalks is regular, the class is included in 23\% of the sets and its mean coverage is 0.95.
\end{itemize}
In the last two cases the coverage of 1.00 is trivial and must not be read as a result of the method.

\begin{figure*}[t]
\centering
\includegraphics[width=0.95\textwidth]{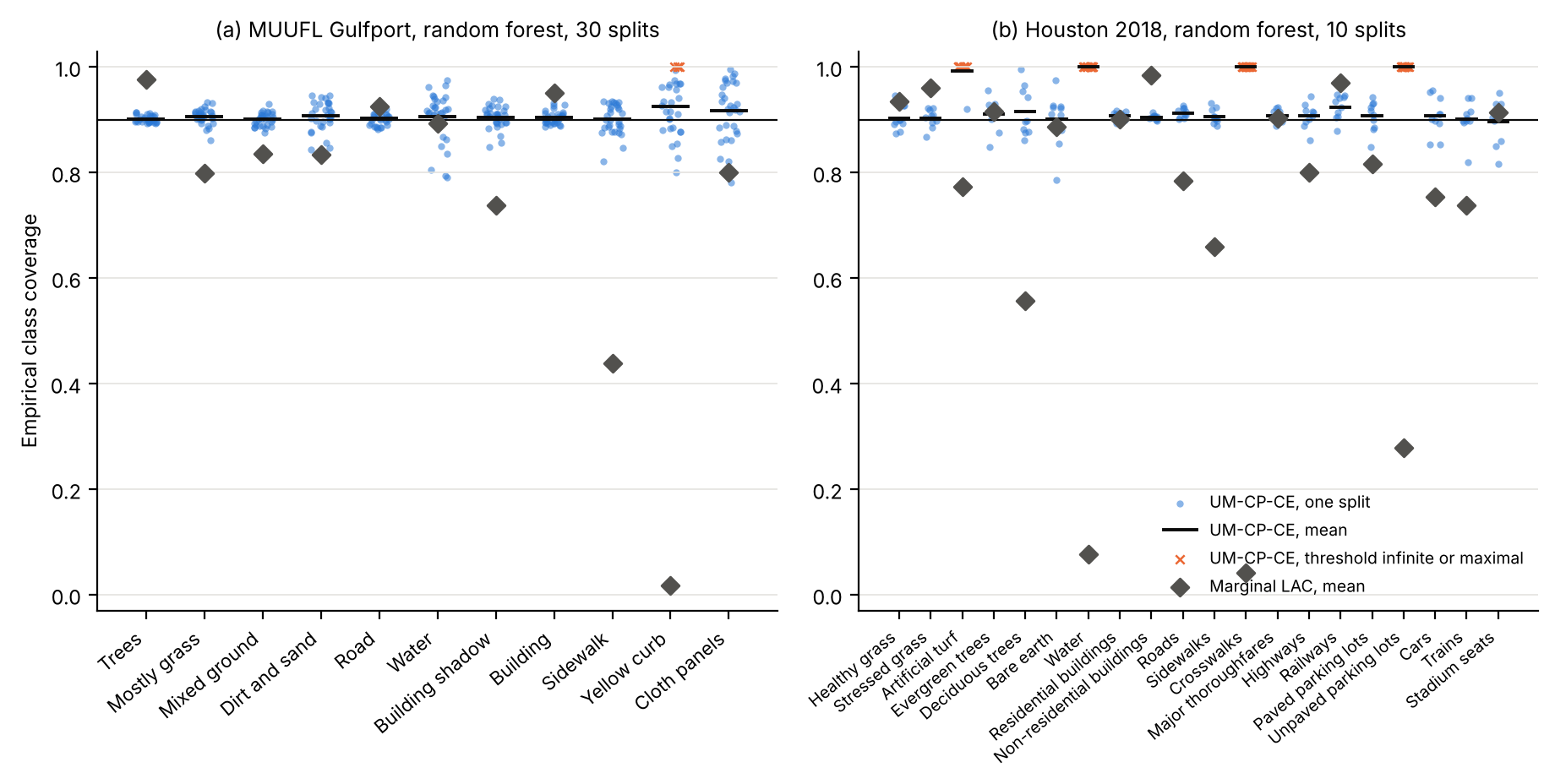}
\caption{Empirical coverage of each class at $\alpha = 0.10$ with the random forest. Blue points: \umcm{} on one split. Black bars: mean over the splits. Orange crosses: splits in which the threshold of the class is infinite or equal to the maximum score, so that the class is included in every set and its coverage is trivial. Gray diamonds: mean coverage with marginal LAC. The horizontal line is the target.}
\label{S-fig:classcov}
\end{figure*}

The guarantee \eqref{S-eq:guarantee_cm} is a lower bound on the probability of coverage in each calibration group, on average over the draw of the calibration set, and the empirical coverage of a class on one split fluctuates around it. Fig.~\ref{S-fig:classcov} shows these fluctuations for \umcm{}. On MUUFL Gulfport, the mean over the splits of the coverage of each class lies between 0.90 and 0.93. For the classes with more than 400 calibration pixels, the central 95\% range of the class coverage over the 30 splits is within 0.03 of the target. It widens to 0.79--0.97 for water (47 calibration pixels on average), 0.81--0.99 for cloth panels (27) and 0.82--1.00 for yellow curb (19). With the CNN, the means lie between 0.87 and 0.94 over 10 splits. On Trento, Houston 2013 and Houston 2018, the means of the classes with a regular threshold lie between 0.88 and 0.95. On Houston 2013, the rule of Section~\ref{S-sec:umcp} assigns a single group to every class, and \umcm{} coincides with class-conditional calibration. Where several groups are available, \umcm{} reduces the entropy gap of class-conditional LAC from 0.037 to 0.015 on MUUFL Gulfport and from 0.017 to 0.012 on Houston 2018, and the two are equivalent on Trento.

\emph{Class-stratified calibration.} Since the cost of class-wise calibration comes from the rarest classes, we also drew the calibration set per class, with the same training sets. Every class receives at least 40 calibration pixels, or half of its non-training pixels if it has fewer, and the other classes keep 10\% of their pixels, so the calibration set grows by less than 2\%. By Corollary~\ref{S-cor:stratified}, the guarantees of class-conditional calibration and of \umcm{} still hold with this sampling. Table~\ref{S-tab:strat} gives the results. On MUUFL Gulfport, the infinite thresholds disappear, and the mean set size of \umcm{} falls from 1.179 to 1.087 at $\alpha = 0.10$ and from 1.809 to 1.383 at $\alpha = 0.05$, with unchanged class and entropy gaps. The additional size with respect to standard LAC falls from 23\% to 14\% and from 68\% to 29\%. On Trento and Houston 2013, where every class already had enough calibration pixels, the sizes change by less than 2.5\%. On Houston 2018 the infinite thresholds also disappear at $\alpha = 0.10$, but the sets still contain 3.4 labels on average, against 5.2 with random sampling. Water, unpaved parking lots and crosswalks have at most about ten training pixels, the RF assigns them probabilities close to zero, and their thresholds reach the maximum score. The bottleneck then lies in the training set. At $\alpha = 0.05$, water and unpaved parking lots, with 16 and 11 calibration pixels, keep an infinite threshold. With 33 and 23 labeled pixels in the subset, these two classes cannot provide enough pixels for training, calibration and testing at the same time.

\begin{table}[t]
\centering
\caption{Random Versus Class-Stratified Calibration Sampling}
\label{S-tab:strat}
\footnotesize
\setlength{\tabcolsep}{2pt}
\begin{tabular}{llcccc}
\toprule
Scene & $\alpha$ & Inf. & Size, class & Size, CE & Cls., CE \\
\midrule
\multirow{2}{*}{MUUFL} & 0.10 & 0.0 / 0.0 & 1.15 / 1.05 & 1.18 / 1.09 & 0.023 / 0.021 \\
 & 0.05 & 0.4 / 0.0 & 1.76 / 1.34 & 1.81 / 1.38 & 0.017 / 0.015 \\
\midrule
\multirow{2}{*}{Trento} & 0.10 & 0.0 / 0.0 & 0.91 / 0.90 & 0.91 / 0.91 & 0.017 / 0.017 \\
 & 0.05 & 0.0 / 0.0 & 0.95 / 0.95 & 0.96 / 0.96 & 0.011 / 0.012 \\
\midrule
\multirow{2}{*}{H.~2013} & 0.10 & 0.0 / 0.0 & 0.93 / 0.93 & 0.93 / 0.93 & 0.027 / 0.026 \\
 & 0.05 & 0.0 / 0.0 & 1.03 / 1.01 & 1.03 / 1.01 & 0.019 / 0.018 \\
\midrule
\multirow{2}{*}{H.~2018} & 0.10 & 2.9 / 0.0 & 5.23 / 3.42 & 5.25 / 3.44 & 0.034 / 0.026 \\
 & 0.05 & 3.4 / 2.0 & 5.71 / 4.71 & 5.76 / 4.74 & 0.021 / 0.018 \\
\midrule
\multirow{2}{*}{H.~2018 (all)} & 0.10 & 0.0 / 0.0 & 1.24 / 1.14 & 1.25 / 1.15 & 0.017 / 0.013 \\
 & 0.05 & 1.0 / 0.0 & 2.90 / 1.65 & 2.91 / 1.67 & 0.012 / 0.010 \\
\bottomrule
\end{tabular}
\tabnote{LAC score, RF on ABU+LID, same training sets. Each cell gives random / stratified. Inf.: mean number of classes with an infinite threshold. Size: mean set size of class-conditional calibration (Class) and of \umcm{} (CE). Cls.: class gap of \umcm{}. H.: Houston. H.~2018 (All): all 504\,856 labeled pixels of Houston 2018, 10 splits, with stratified training sets in the stratified rows.}
\end{table}

\emph{Class-stratified training.} We also drew the training set per class, with at least $\min(20, N_k/3)$ pixels for a class of $N_k$ labeled pixels and 5\% of the other classes. With a random calibration set, this sampling preserves the guarantees of Proposition~\ref{S-prop:validity}, conditionally on the training set. On the subset of Houston 2018, it leaves the class-wise sets almost unchanged (4.8 labels for \umcm{} at $\alpha = 0.10$). Combined with the class-stratified calibration set, it halves them (2.6 labels against 5.2), but unpaved parking lots, with 23 labeled pixels, still has an infinite threshold. On the three other scenes, stratified training changes the set sizes by at most 1.2\% at $\alpha = 0.10$.

\subsection{Calibration Without LiDAR}
\label{S-sec:hsionly}
Section~\ref{sec:nolidar} of the article opens the results on hyperspectral features alone, with the abundance features. Table~\ref{S-tab:hsionly} adds the spectral features taken alone, and reports the three feature sets on the four scenes with the same protocol. Relative to the fused abundance and LiDAR features, the overall accuracy is lower on every scene, by 1.7 to 7.7 points for the abundance features alone and by 2.8 to 8.8 points for the spectral features alone. The benefit of \umm{} persists in both cases: the entropy gap falls under \umm{} on the four scenes and for the three feature sets, and the worst-class coverage of \umcm{} with the abundance features stays between 0.833 and 0.876 without LiDAR, against 0.839 to 0.873 with it (Table~\ref{tab:nolidar} of the article). Table~\ref{S-tab:hsionly} reports the standard predictor and \umm{} for the three feature sets. The prediction sets are larger without the LiDAR, which follows from the lower accuracy rather than from the calibration.

\begin{table}[htbp]
\centering
\caption{Entropy-Informed Calibration Without LiDAR}
\label{S-tab:hsionly}
\footnotesize
\setlength{\tabcolsep}{4pt}
\begin{tabular}{llccccc}
\toprule
 & & & \multicolumn{2}{c}{Standard} & \multicolumn{2}{c}{\umm{}} \\
\cmidrule(lr){4-5}\cmidrule(lr){6-7}
Scene & Feat. & OA & Ent. & Size & Ent. & Size \\
\midrule
\multirow{3}{*}{MUUFL}
 & ABU+LID & 0.924 & 0.0435 & 0.955 & 0.0138 & 0.972 \\
 & ABU     & 0.896 & 0.0375 & 1.014 & 0.0144 & 1.040 \\
 & HSI     & 0.869 & 0.0407 & 1.084 & 0.0136 & 1.134 \\
\midrule
\multirow{3}{*}{Trento}
 & ABU+LID & 0.994 & 0.0327 & 0.902 & 0.0131 & 0.904 \\
 & ABU     & 0.977 & 0.0596 & 0.906 & 0.0126 & 0.914 \\
 & HSI     & 0.966 & 0.0503 & 0.912 & 0.0130 & 0.919 \\
\midrule
\multirow{3}{*}{H. 2013}
 & ABU+LID & 0.966 & 0.0238 & 0.914 & 0.0205 & 0.918 \\
 & ABU     & 0.898 & 0.0279 & 1.012 & 0.0214 & 1.045 \\
 & HSI     & 0.892 & 0.0284 & 1.028 & 0.0233 & 1.069 \\
\midrule
\multirow{3}{*}{H. 2018}
 & ABU+LID & 0.856 & 0.0255 & 1.148 & 0.0096 & 1.167 \\
 & ABU     & 0.779 & 0.0186 & 1.519 & 0.0092 & 1.555 \\
 & HSI     & 0.768 & 0.0245 & 1.603 & 0.0093 & 1.629 \\
\bottomrule
\end{tabular}
\tabnote{RF, 90\% target coverage, means over 30 splits and over 10 on Houston 2018 (H.). ABU+LID: abundance and LiDAR features. ABU: abundance features alone. HSI: spectral features alone. OA: overall accuracy. Ent.: entropy coverage gap. Size: mean number of classes in the prediction set.}
\end{table}

\subsection{Houston 2018 With All Labeled Pixels}
\label{S-sec:fullh18}
We repeated the RF experiments on Houston 2018 with all its 504\,856 labeled pixels, with the same proportions of 5\%, 10\% and 85\% and 10 splits. The four rarest classes then have 146 to 1518 labeled pixels instead of 23 to 174, and class-wise calibration becomes usable (last rows of Table~\ref{S-tab:strat}). At $\alpha = 0.10$, \umcm{} gives sets of 1.25 labels, against 0.94 for standard LAC, and its worst class is covered at 0.84, against 0.04. With class-stratified training and calibration, the sets fall to 1.15 labels. At $\alpha = 0.05$, unpaved parking lots keeps an infinite threshold with random sampling (2.91 labels), and stratified sampling brings the sets down to 1.67 labels. The entropy groups behave as on the subset, with an entropy gap of 0.006 for \umm{} against 0.027 for standard LAC at $\alpha = 0.10$, for sets of 0.95 and 0.94 labels. These results link the large class-wise sets on the subset of Houston 2018 to the scarcity of labeled pixels introduced by subsampling.

The same splits also served to train a deep classifier, a two-branch convolutional network that receives $9 \times 9$ patches of the hyperspectral image reduced to twenty principal components and of the LiDAR rasters. Its overall accuracy reaches 0.963 over the ten splits, against 0.934 for the random forest. The entropy groups are still built from the abundances, so the classifier is the only element that changes. The calibration then behaves as it does with the random forest. At $\alpha = 0.10$, the standard predictor leaves an entropy gap of 0.022 and covers its worst class at 0.03, while \umm{} brings the gap down to 0.009 at the same set size of 0.91 labels, and \umcm{} raises the worst class to 0.83 for sets of 0.98 labels. At $\alpha = 0.05$, \umm{} brings the gap from 0.011 down to 0.004, and \umcm{} raises the worst class from 0.12 to 0.92 for sets of 2.10 labels. The groups therefore keep their effect with a classifier of another family and a higher accuracy.

\subsection{Synthetic Mixtures and Brightness}
To test whether the entropy responds to mixing, we built synthetic pixels from real ones on MUUFL Gulfport, Trento and Houston 2013. The interior pixels of the labeled regions, obtained by a $3 \times 3$ erosion of each class mask, serve as proxies for pure pixels. Each synthetic pixel mixes one to three classes with fractions drawn from a uniform Dirichlet distribution. Each class is represented by a randomly drawn pure pixel, so that the spectral variability within classes is preserved, and Gaussian noise is added at a signal-to-noise ratio of 30~dB. The 20\,000 pixels of each scene are unmixed with the endmembers of the reference solution, which differ from the class spectra, so that the reference mixture fractions are defined independently of the estimated abundances. The median entropy increases monotonically with the entropy of the true fractions on the three scenes. It rises from 0.54 for pure pixels to 0.63 for three-class mixtures on MUUFL Gulfport, from 0.55 to 0.66 on Trento and from 0.41 to 0.45 on Houston 2013, with rank correlations of 0.29, 0.44 and 0.23 between true and estimated entropy. A uniform darkening of pure pixels, with the same absolute noise, does not increase the entropy. For a factor between 0.2 and 1, the median entropy stays between 0.50 and 0.56 on MUUFL Gulfport and decreases on Trento (from 0.55 to 0.26) and on Houston 2013 (from 0.41 to 0.27), because the dark endmembers absorb the attenuated pixels.

Labeled pixels adjacent to another class have a higher entropy than interior pixels on MUUFL Gulfport (0.56 against 0.48), but the difference is small on Houston 2018 (0.56 against 0.54). The correlation between entropy and brightness changes sign between scenes ($-0.33$ on Trento and 0.40 on Houston 2013). Entropy and brightness also interact. Within each half of the brightness range, the entropy gap measured inside that half is about 0.05 with entropy groups alone. A taxonomy that crosses four entropy groups with two brightness levels reduces it to 0.012 in the bright half and 0.020 in the dark half. Over all pixels, this taxonomy gives the lowest entropy gap of Table~\ref{tab:controls} of the article (0.012, last row), but its brightness gap (0.032) remains three times that of the brightness groups.

\subsection{Dependence on the Unmixing Solution}
On MUUFL Gulfport, ten unmixing solutions obtained with different random seeds give entropy maps whose pairwise rank correlation lies between 0.42 and 0.87, and only 18\% to 50\% of the pixels in the top tenth of the entropy are common to two solutions. Each of the six solutions that we inspected returns six low-reflectance endmembers. With another number of endmembers the maps differ more (rank correlation with the map for $p = 10$ of 0.41 to 0.75 for $p$ between 6 and 20, and of 0.06 for $p = 4$). The effect on calibration is nevertheless reproduced with every solution. Over five of these solutions, the entropy gap of standard LAC is 0.026 to 0.050 and that of \umm{} is 0.010 to 0.017. Averaging entropy maps across unmixing solutions improves the stability of the descriptor on the four scenes. We computed ten solutions per scene (five on Houston 2018). The mean maps of two disjoint halves of the solutions have rank correlations of 0.88 to 0.97 and share 54\% to 76\% of their top tenth, against 0.61 to 0.83 and 27\% to 52\% on average for two single solutions. The median of the maps is less stable than their mean on MUUFL Gulfport (0.83 and 49\%). With the RF at $\alpha = 0.10$, standard LAC has an entropy gap of 0.023 to 0.050 along the mean entropy, and groups built on it reduce this gap to 0.010 to 0.018, for at most 2.4\% of additional set size. On Houston 2013, the mean entropy reveals a larger imbalance than the reference solution (0.032 against 0.024), and its groups reduce it to 0.018. The two descriptors are not interchangeable, since the groups of one leave a gap of 0.011 to 0.027 along the other.

For MUUFL Gulfport with $p=6$ to $20$ endmembers (ten splits, excluding the splits in which a rare class could not be calibrated), doubtful pixels represent 17\% to 21\% of test pixels and contain 67\% to 76\% of the errors, and the error rate among reliable pixels is 2.3\% to 3.0\%. In a preliminary analysis using eight fixed groups per descriptor rather than the continuous difficulty curves of the final method, the share of errors in the reflectance category was 42\% to 46\%, while the share in the mixture category varied from 25\% at $p=6$ to 46\% at $p=10$, $12$, and $20$. These results concern aggregate shares and the preliminary category rule, not the pixel-level stability of the final diagnosis.

\subsection{Empty Sets and Benefit at a Target of 0.95}
With the LAC score and a classifier whose accuracy exceeds the target coverage, some prediction sets are empty. They flag pixels for which no candidate class meets the calibrated inclusion criterion and can be treated as rejections. If every pixel needs a label, the most probable class can be added to the empty sets, which can only increase the coverage. On MUUFL Gulfport at $\alpha = 0.10$, 5.0\% of the standard LAC sets are empty and 49\% of them correspond to errors. On Trento, 9.8\% of the sets are empty for an error rate of 0.6\%, so that 94\% of the empty sets correspond to correctly classified pixels. On Houston 2018, where the error rate is 14\%, empty sets are rare (1.3\%) but 68\% of them are errors.

Table~\ref{S-tab:benefit95} repeats the analysis of Table~\ref{S-tab:benefit} at a target of 0.95. On MUUFL Gulfport, \umm{} then flags 12\% of the pixels, which contain 60\% of the errors, and the reliable pixels have an error rate of 3.5\%. \umcm{} flags 93\% of the errors but leaves only 39\% of the pixels reliable. On Houston 2018, the entropy groups reduce the silent errors of the most mixed tenth of the pixels from 3.3\% to 0.6\%.

\begin{table}[t]
\centering
\caption{Benefit for the Classification at 95\% Target Coverage}
\label{S-tab:benefit95}
\footnotesize
\setlength{\tabcolsep}{3pt}
\begin{tabular}{llccccc}
\toprule
 & & & & & \multicolumn{2}{c}{Silent} \\
\cmidrule(lr){6-7}
Scene (map error) & Method & Rel. & Err. & Flagged & Mixed & Class \\
\midrule
\multirow{3}{*}{\shortstack[l]{MUUFL Gulfport\\(7.6)}} & Standard & 91.8 & 4.5 & 46 & 6.0 & 64.8 \\
 & \umm & 88.1 & 3.5 & 60 & 3.3 & 42.8 \\
 & \umcm & 38.9 & 0.9 & 93 & 0.9 & 2.0 \\
\midrule
\multirow{3}{*}{\shortstack[l]{Trento\\(0.6)}} & Standard & 95.1 & 0.1 & 79 & 0.4 & 0.6 \\
 & \umm & 95.3 & 0.2 & 66 & 1.2 & 1.1 \\
 & \umcm & 95.5 & 0.2 & 64 & 0.9 & 1.2 \\
\midrule
\multirow{3}{*}{\shortstack[l]{Houston 2013\\(3.4)}} & Standard & 96.4 & 2.2 & 39 & 1.7 & 8.7 \\
 & \umm & 95.6 & 2.0 & 44 & 1.6 & 8.7 \\
 & \umcm & 90.8 & 1.3 & 64 & 1.2 & 4.0 \\
\midrule
\multirow{3}{*}{\shortstack[l]{Houston 2018\\(14.4)}} & Standard & 63.5 & 3.2 & 86 & 3.3 & 45.6 \\
 & \umm & 63.1 & 3.4 & 85 & 0.6 & 52.1 \\
 & \umcm & 0.0 & -- & 100 & 0.0 & 0.0 \\
\bottomrule
\end{tabular}
\tabnote{RF on ABU+LID, LAC score. A pixel is reliable when its set contains only the class of the map, and flagged otherwise. Rel.: share of reliable pixels. Err.: error rate among them. Flagged: share of misclassified pixels that are flagged. Silent: share of the pixels of the subset that are reliable and misclassified, that is, whose prediction set contains the mapped class alone while that class differs from the reference, which is the event bounded by Corollary~\ref{cor:silent} of the article. Reported for the most mixed tenth of the pixels and for the worst class. In percent, means over 30 splits (10 on Houston 2018).}
\end{table}

\subsection{Spatially Disjoint Calibration}
When the calibration blocks are disjoint from the test blocks, the class-wise calibrations become very conservative on MUUFL Gulfport, with 3.4 to 3.5 labels on average. With the CNN on MUUFL Gulfport (10 splits), the coverage of standard LAC stays between 0.89 and 0.91 with disjoint training blocks, where \umm{} reduces the entropy gap from 0.033 to 0.016, and it ranges from 0.85 to 0.95 when the calibration blocks are also disjoint.

\subsection{Additional Figures and Tables}
\begin{figure*}[t]
\centering
\includegraphics[width=0.92\textwidth]{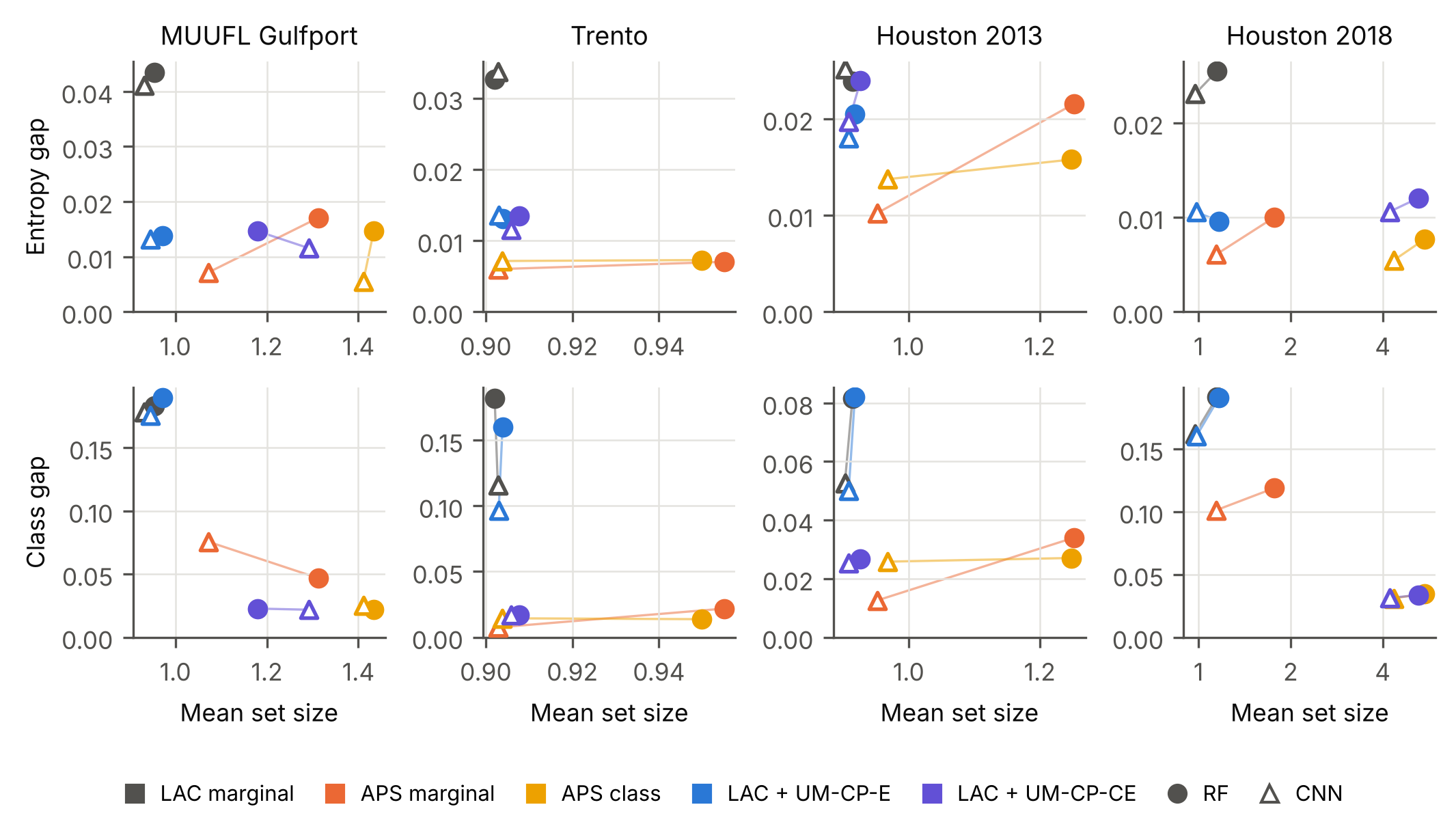}
\caption{Mean set size against entropy gap (top) and class gap (bottom) at $\alpha = 0.10$ for five predictors, with the random forest on ABU+LID (filled circles) and the CNN (open triangles). The lines join the two classifiers for the same predictor. Houston 2018 uses a logarithmic size axis because the class-wise predictors include classes with an infinite threshold. Lower left is better. Means over 30 splits for the random forest on the first three scenes and over 10 splits otherwise.}
\label{S-fig:scorecal}
\end{figure*}

\begin{figure*}[t]
\centering
\includegraphics[width=0.9\textwidth]{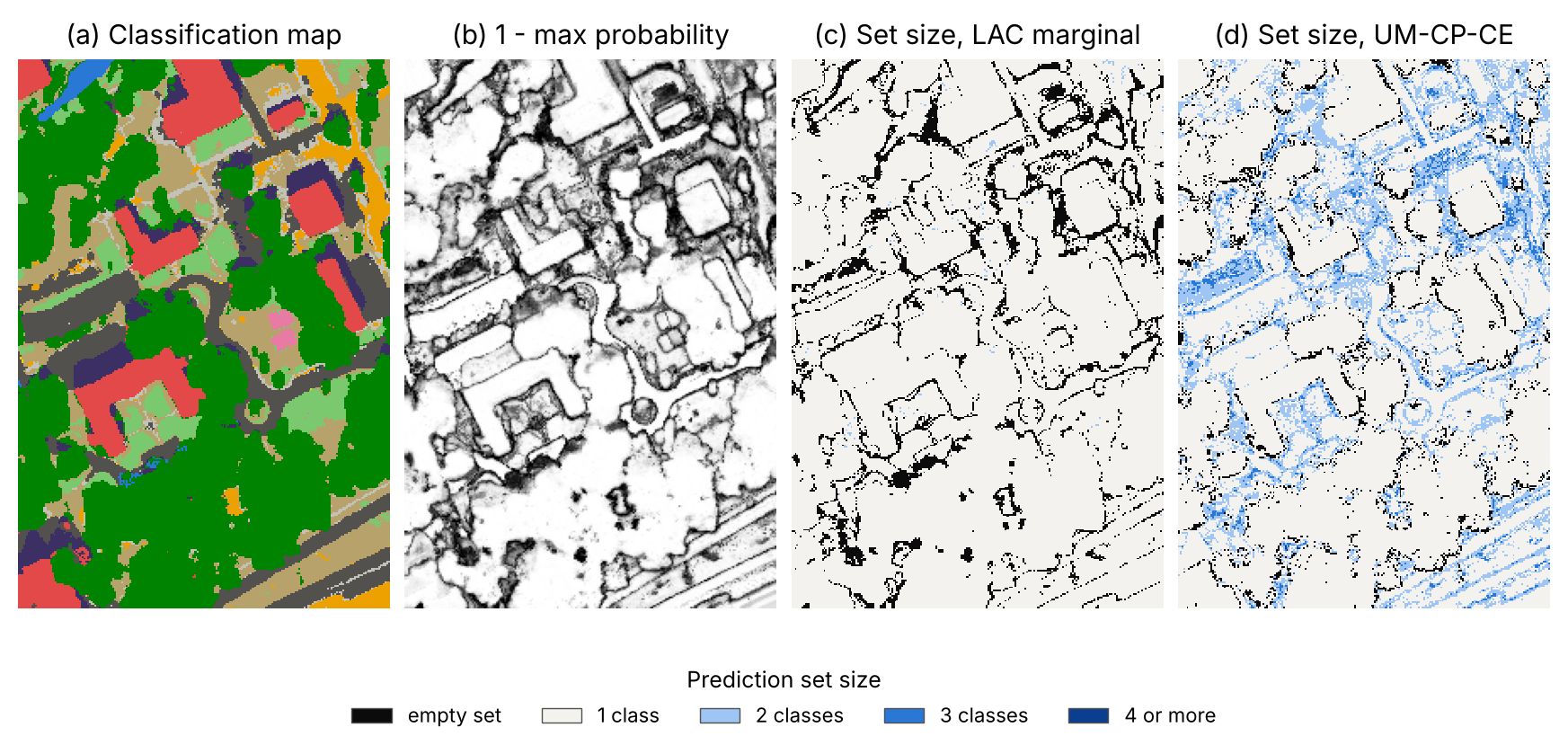}
\caption{Maps of MUUFL Gulfport for one split at $\alpha = 0.10$. (a) Classification map. (b) One minus the maximum class probability. (c) Size of the prediction sets with marginal LAC. (d) Size of the prediction sets with \umcm.}
\label{S-fig:maps}
\end{figure*}

\begin{figure}[t]
\centering
\includegraphics[width=\columnwidth]{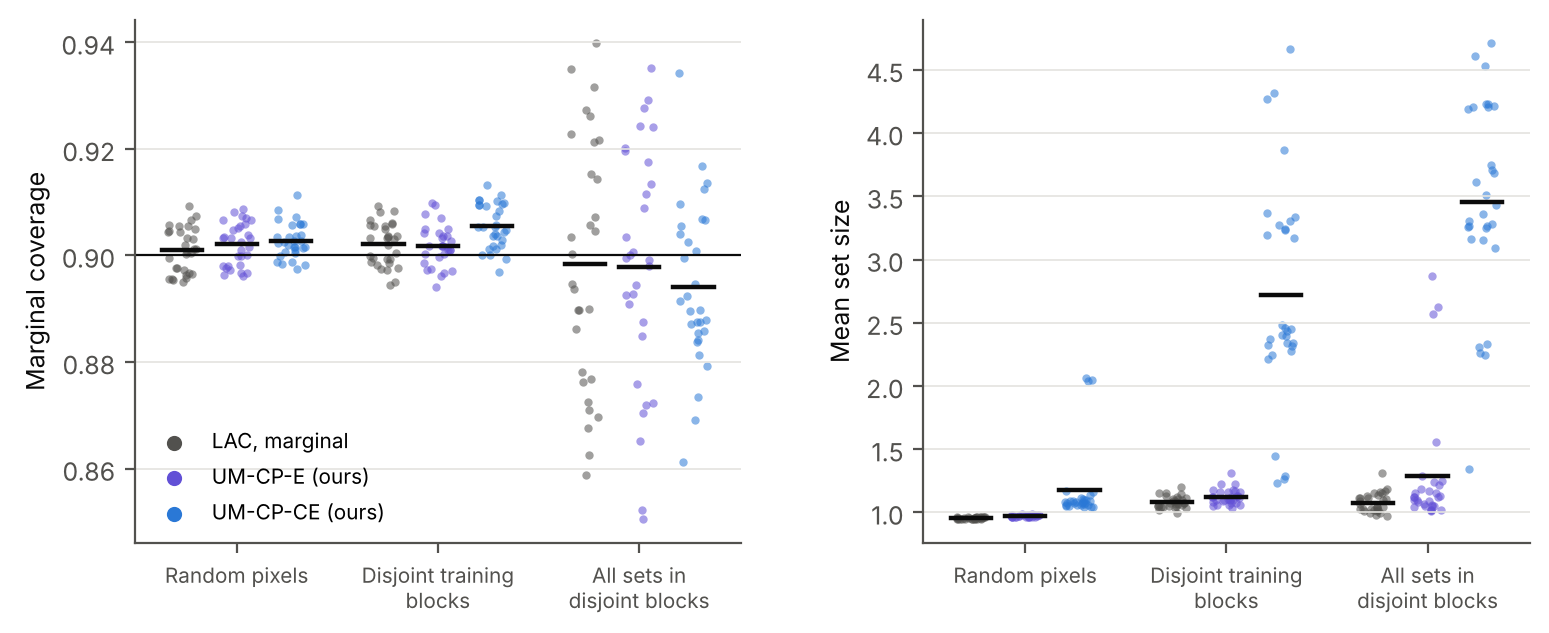}
\caption{Marginal coverage and mean set size on MUUFL Gulfport at $\alpha = 0.10$ under three sampling schemes (30 splits, one point per split, horizontal bars are means).}
\label{S-fig:spatial}
\end{figure}

This subsection gathers the results that are referred to in the main text but not shown there, namely the set sizes of the feature sets (Table~\ref{S-tab:fusion}), the trade-off between set size and balance for adaptive and spatial scores (Fig.~\ref{S-fig:scorecal}), the maps of set sizes on MUUFL Gulfport (Fig.~\ref{S-fig:maps}), the reliable pixels obtained with the three calibrations (Table~\ref{S-tab:benefit}), and the coverage under the three sampling schemes (Fig.~\ref{S-fig:spatial}).

\begin{table}[t]
\centering
\caption{Overall Accuracy and Mean Set Size for Three Feature Sets}
\label{S-tab:fusion}
\footnotesize
\setlength{\tabcolsep}{2.5pt}
\begin{tabular}{llcccc}
\toprule
Scene & Features & OA (\%) & LAC marg. & \umm & \umcm \\
\midrule
\multirow{3}{*}{MUUFL} & HSI & 86.88 & 1.084 & 1.134 & 1.807 \\
 & HSI+LID & 90.80 & 0.983 & 1.012 & 1.367 \\
 & ABU+LID (ours) & 92.43 & 0.955 & 0.972 & 1.179 \\
\midrule
\multirow{3}{*}{Trento} & HSI & 96.59 & 0.912 & 0.919 & 0.942 \\
 & HSI+LID & 98.51 & 0.904 & 0.906 & 0.915 \\
 & ABU+LID (ours) & 99.37 & 0.902 & 0.904 & 0.908 \\
\midrule
\multirow{3}{*}{H.~2013} & HSI & 89.20 & 1.028 & 1.069 & 1.264 \\
 & HSI+LID & 94.11 & 0.933 & 0.945 & 1.038 \\
 & ABU+LID (ours) & 96.59 & 0.914 & 0.918 & 0.927 \\
\midrule
\multirow{3}{*}{H.~2018} & HSI & 76.76 & 1.603 & 1.629 & 6.335$^\dagger$ \\
 & HSI+LID & 83.79 & 1.224 & 1.248 & 5.406$^\dagger$ \\
 & ABU+LID (ours) & 85.56 & 1.148 & 1.167 & 5.247$^\dagger$ \\
\bottomrule
\end{tabular}
\tabnote{Random forest, $\alpha = 0.10$, 30 splits (10 on Houston 2018). $^\dagger$Includes classes with an infinite threshold (Section~\ref{S-sec:other}).}
\end{table}

\begin{table}[t]
\centering
\caption{Benefit for the Classification at 90\% Target Coverage}
\label{S-tab:benefit}
\footnotesize
\setlength{\tabcolsep}{3pt}
\begin{tabular}{llccccc}
\toprule
 & & & & & \multicolumn{2}{c}{Silent} \\
\cmidrule(lr){6-7}
Scene (map error) & Method & Rel. & Err. & Flagged & Mixed & Class \\
\midrule
\multirow{3}{*}{\shortstack[l]{MUUFL Gulfport\\(7.6)}} & Standard & 94.6 & 5.2 & 35 & 5.1 & 36.0 \\
 & \umm & 92.5 & 5.0 & 39 & 6.3 & 58.4 \\
 & \umcm & 72.4 & 2.9 & 78 & 2.2 & 6.2 \\
\midrule
\multirow{3}{*}{\shortstack[l]{Trento\\(0.6)}} & Standard & 90.2 & 0.1 & 92 & 0.1 & 0.3 \\
 & \umm & 90.4 & 0.1 & 86 & 0.5 & 0.5 \\
 & \umcm & 90.8 & 0.1 & 82 & 0.4 & 0.8 \\
\midrule
\multirow{3}{*}{\shortstack[l]{Houston 2013\\(3.4)}} & Standard & 91.4 & 1.3 & 66 & 1.0 & 4.9 \\
 & \umm & 91.7 & 1.5 & 60 & 1.0 & 5.6 \\
 & \umcm & 90.4 & 1.2 & 68 & 0.9 & 4.6 \\
\midrule
\multirow{3}{*}{\shortstack[l]{Houston 2018\\(14.4)}} & Standard & 82.6 & 8.8 & 49 & 12.8 & 69.3 \\
 & \umm & 80.2 & 7.8 & 56 & 4.7 & 52.7 \\
 & \umcm & 0.0 & -- & 100 & 0.0 & 0.0 \\
\bottomrule
\end{tabular}
\tabnote{RF on ABU+LID, LAC score. A pixel is reliable when its set contains only the class of the map, and flagged otherwise. Rel.: share of reliable pixels. Err.: error rate among them. Flagged: share of misclassified pixels that are flagged. Silent: share of the pixels of the subset that are reliable and misclassified, that is, whose prediction set contains the mapped class alone while that class differs from the reference, which is the event bounded by Corollary~\ref{cor:silent} of the article. Reported for the most mixed tenth of the pixels and for the worst class. In percent, means over 30 splits (10 on Houston 2018).}
\end{table}

\end{document}